\documentclass{nmeauth}

\usepackage[utf8]{inputenc}
\usepackage{amsmath,amssymb}
\usepackage{graphicx,color}
\usepackage{booktabs}
\usepackage{pgfplots}
\usetikzlibrary{calc}
\pgfplotsset{compat=1.15}
\usepackage{refcount}

\renewcommand{\vec}[1]{\boldsymbol{#1}}
\newcommand{\x}{\vec{x}}
\newcommand{\reals}{\mathbb{R}}
\DeclareRobustCommand{\code}[1]{{\def\{{\char`\{}\def\}{\char`\}}\texttt{#1}}}

\runningheads{C. Geuzaine, J.-F. Remacle}{Gmsh 5}

\makeatletter
\renewcommand{\@seccntformat}[1]{{\csname the#1\endcsname.}\hspace{0.5em}}
\renewcommand{\section}{\def\@afterheading{\global\@nobreaktrue
      \everypar{\if@nobreak
                   \global\@nobreakfalse
                   \clubpenalty \@M
                   \if@afterindent \else {\setbox\z@\lastbox}\fi
                 \else \clubpenalty \@clubpenalty
                    \everypar{}\fi}}%
  \@startsection{section}{1}{\z@}{-24pt plus -4pt minus -2pt}%
  {12pt plus 3pt minus 1pt}{\centering\normalsize}}
\renewcommand{\subsection}{\@startsection{subsection}{2}{\z@}%
  {-12pt plus -2pt minus -1pt}{6pt plus 1pt minus 1pt}{\normalsize\itshape}}
\makeatother

\usepackage{algorithm}
\usepackage{algpseudocode}
\usepackage[hidelinks]{hyperref}
\makeatletter
\def\ps@myplain{\let\@mkboth\@gobbletwo
  \def\@oddhead{\@mymainhead}\def\@evenhead{}%
  \def\@oddfoot{}\def\@evenfoot{}}
\def\ps@nme{\let\@mkboth\@gobbletwo
  \def\@evenhead{\normalsize\thepage\hfill\footnotesize{\leftmark}\hfill\normalsize\phantom{\thepage}}%
  \def\@oddhead{\normalsize\phantom{\thepage}\hfill\footnotesize{\rightmark}\hfill\normalsize\thepage}%
  \def\@evenfoot{\footnotesize\textit{Preprint, December 2026}\hfill}\def\@oddfoot{\@evenfoot}}
\def\endsummary{\endlist}
\makeatother
\begin{document}
\NME{1}{\getpagerefnumber{paper:last}}{0}{0}{26}
\makeatletter
\gdef\@mymainhead{\footnotesize\textit{Preprint, December 2026}\hfill}
\makeatother

\title{Gmsh 5: fast, parallel and robust mesh generation on exact and
  discrete geometries}

\author{Christophe Geuzaine\affil{1}, Jean-Fran{\c c}ois Remacle\affil{2}\corrauth}

\address{\affilnum{1}\ \small Universit\'e de Li\`ege, Department of
  Electrical Engineering and Computer Science, Montefiore Institute,
  Li\`ege, Belgium.\\ ~\\ \affilnum{2}\ \small Universit\'e catholique de
  Louvain, Institute of Mechanics, Materials and Civil Engineering,
  Louvain-la-Neuve, Belgium}

\corraddr{Prof. J.-F. Remacle, Universit\'e catholique de Louvain, Avenue
  Georges Lema\^itre 4, B-1348 Louvain-la-Neuve, Belgium. Email:
  jean-francois.remacle@uclouvain.be}
\received{}
\revised{}
\noaccepted{}

\begin{abstract}
  Gmsh is an open-source three-dimensional finite element mesh generator
  with built-in pre- and post-processing facilities. This paper describes
  how the software has changed between the version presented
  in 2009 and Gmsh~5. On the geometry side, a full CAD kernel is
  driven through a programming interface available in six languages, and a
  new modeler for triangulated solids combines Boolean operations with the
  recognition of analytic surfaces. On the meshing side, the Delaunay
  kernels have been rewritten, and a parallel Delaunay algorithm is now the
  default tetrahedral mesher: it generates volume meshes of a billion
  tetrahedra in a few minutes on a single compute node.
  Quadrilateral surface meshes are obtained by
  packing points along a cross field, recombining the resulting triangles
  and improving the mesh locally; guided by a frame field, the same
  approach gives hexahedron-dominant meshes in volumes. We also present
  high-order meshing, the automatic extrusion of swept volumes, and
  polygonal and polyhedral elements with their use in dual meshes and local
  refinement. Further developments include mesh partitioning, homology
  computation, the MSH4 file format, and the post-processing and rendering
  of large high-order data sets. A comparison on the same computer relates
  these developments to the Gmsh of 2009.
\end{abstract}


\section{Introduction}

In the original paper describing the Gmsh software~\cite{gmsh2009}, then at
version 2, Gmsh was introduced as ``an open-source three-dimensional finite
element grid generator with a built-in CAD engine and post-processor'', whose
``design goal is to provide a fast, light and user-friendly meshing tool with
parametric input and advanced visualization capabilities''. The design goal has
not changed. Almost everything else has. The article has since received
\href{https://scholar.google.be/citations?view_op=view_citation&user=G6FECu8AAAAJ&citation_for_view=G6FECu8AAAAJ:HfY9tUF4VgMC}{12\,121
  citations} according to Google Scholar (14 December 2026).

Gmsh itself, then primarily an academic tool for finite element research, is now
widely used in industry, education and
research~\cite{qtcadgmsh,ethnpde,dolfinxgmsh}.  This growth has shaped the
developments of the last seventeen years. Users bring larger and less clean CAD
models, with thousands of surfaces, and often no CAD model at all, only
triangulations from imaging or from other meshers. They expect the mesh
generator not to fail on them. They want meshes of $10^8$ elements and more on a
workstation, curvilinear, quadrilateral and hybrid hex--tet--pyramid meshes, and
they want to drive all of this from their own programs in addition to our
scripting language.

Table~\ref{tab:history} traces the size
of the core and the contributed code across the 17\,764 commits between
Gmsh~2.4.2 and the release candidate of Gmsh~5 used in this paper (see below).
Of the lines in the 2009 core, 36.4\% can still be traced in the RC1 core.
Counting each surviving copy, these lines account for
14.9\% of the RC1 core and include parts of the geometric predicates,
the geometry kernel and the sequential surface and volume mesh generators.
The smaller \code{contrib/} of 2026 comes from removing libraries that
were no longer used (ALGLIB, ANN, kbipack, Revoropt, untangle) and keeping
only the parts of Eigen and Netgen that Gmsh uses.

\begin{table}
  \centering\small
  \definecolor{coreink}{gray}{0.23}
  \definecolor{contribink}{gray}{0.69}
  \newcommand{\histrow}[4]{#1 & #2 &
    \pgfmathprintnumber[fixed,1000 sep={\,}]{#3} &
    \pgfmathprintnumber[fixed,1000 sep={\,}]{#4} &
    {\color{coreink}\rule{\dimexpr 4sp*#3\relax}{1ex}}%
    {\color{contribink}\rule{\dimexpr 4sp*#4\relax}{1ex}}\\}
  \begin{tabular}{@{}llrrl@{}}
    \toprule
    Date & Version & Core & \code{contrib/} & Combined size \\
    \midrule
    \histrow{Sep 2009}{2.4.2}{153333}{263638}
    \histrow{Jul 2013}{2.8.0}{265955}{656872}
    \histrow{Apr 2017}{3.0.0}{342064}{681901}
    \histrow{Aug 2018}{4.0.0}{355142}{625219}
    \histrow{Dec 2019}{4.5.0}{329078}{656538}
    \histrow{Nov 2022}{4.11.0}{360886}{946881}
    \histrow{Mar 2026}{4.15.2}{367588}{986507}
    \histrow{Dec 2026}{5.0.0 rc1}{395803}{699574}
    \bottomrule
  \end{tabular}
  \caption{Physical lines of C and C++ source and headers in eight public
    snapshots, including comments and blank lines. Bars show the core (dark)
    and code distributed in \code{contrib/} (light) on the same scale.
    \label{tab:history}}
\end{table}

Gmsh 5 marks a major milestone: its standard meshing algorithms are now
faster and more robust. In this paper, we present these advances. We refer to the
intervening publications where they describe the algorithms, and examine in
more detail those that are new. Unless stated otherwise, the algorithm
names, defaults and results refer to the
\href{https://gitlab.onelab.info/gmsh/gmsh/-/tree/gmsh_5_0_0_rc1}{release candidate \code{gmsh\_5\_0\_0\_rc1}}
of 13 December 2026; the revision used for each example is recorded with it
in the supplementary material.

The paper is organized as follows. Section~\ref{sec:geom} deals with
geometry: the CAD kernel, and a new modeler that performs Boolean
operations on triangulated solids and recognizes the analytic surfaces
their patches lie on. Section~\ref{sec:meshing} covers mesh size fields
and the meshing of curves and surfaces, including the quadrilateral
meshes obtained by directional point placement and recombination
(Section~\ref{sec:quad}), boundary layers and high-order meshes.
Section~\ref{sec:tetrahedral} is devoted to tetrahedral meshing: the
rewritten serial Delaunay kernels (Section~\ref{sec:serial}) and the
parallel algorithms, including the new default tetrahedral mesher
(Section~\ref{sec:acceleration}). Section~\ref{sec:polytopes-hex-topology}
goes beyond tetrahedra, with polygons and polyhedra
(Section~\ref{sec:polytopes}), the automatic extrusion of swept volumes,
hexahedron-dominant meshes (Section~\ref{sec:hexdom}), partitioning and
homology. Section~\ref{sec:api} describes the programming interface, the
MSH4 file format and the graphical interfaces, and Section~\ref{sec:post}
the post-processing and rendering of large and high-order data sets.
Section~\ref{sec:verification} explains how the changes are verified and
how the software is distributed. Section~\ref{sec:2009} then returns to
the performance question of 2009 by running the two generations of Gmsh on
the same computer, before the conclusions of Section~\ref{sec:conclusions}.

\section{Geometry}
\label{sec:geom}

A geometrical model in Gmsh is a \emph{boundary representation} (BRep): a volume
is bounded by surfaces, a surface by curves, and a curve by two points. Model
entities are topological objects; the geometry of each is provided by concrete
classes that call a CAD kernel directly, without translation into a common
format~\cite{gmsh2009}. A model entity of dimension $d$ knows the entities of
dimension $d+1$ it bounds and those of dimension $d-1$ that bound it. This
design was introduced in Gmsh~2 as a read-only interface. Three developments
have extended it since.

\paragraph{Constructive solid geometry on several kernels.}
The built-in kernel
constructs points, curves, surfaces and volumes from their boundaries.
The OpenCASCADE kernel~\cite{occt} also provides solid
primitives, Boolean operations, fillets and chamfers, and STEP, IGES and
BREP import and export. Its full constructive solid geometry interface
in \code{.geo} was introduced in Gmsh~3.0.0~\cite{gmsh300}.
A script that modifies a model refers to its entities by their tags, and
these must survive the operations of the kernel, which rebuilds the shapes
it changes. In Gmsh~5, transformations, fillets, chamfers and defeaturing
keep the tags of the modified entities and of the entities on their
boundary. Boolean operations keep by default the tags of the arguments that
are left unchanged or modified into a single entity
(\code{Geometry.OCCBooleanPreserveNumbering = 1}); on request (\code{= 2})
they also keep those of the entities on their boundary, and give the
physical groups and the periodicity constraints of a split entity to its
pieces. Imported models that are not valid solids can be repaired on input
(degenerate and small edges and faces, tolerances, sewing of faces into
shells and solids).

\paragraph{Embedded entities.}
The boundary representation supports non-manifold models: an entity can hold a
list of \emph{embedded} entities of lower dimension, which are not on its
boundary but which its mesh must conform to. Points and curves can be embedded
in surfaces; points, curves and surfaces in volumes. In three dimensions the
Delaunay, parallel Delaunay and HXT algorithms accept embedded entities. Typical
uses are cracks, wires, sensors and material interfaces that do not split a
volume. Boolean operations produce embedded entities when a tool ends inside an
object.

\paragraph{Discrete surfaces and their parametrization.}
In geophysics and the biosciences, geometry often comes as a triangulation
produced by segmentation. A parametrization $\x(u,v)$ lets Gmsh reuse its
CAD surface meshers on these discrete surfaces. Harmonic maps of surfaces
grouped in \emph{compounds} were introduced in
Gmsh~2.5~\cite{remacle2010,marchandise2011,marchandise2012}.
Since Gmsh~4.4, an automatic procedure classifies triangles by the angle
between adjacent facets~\cite{beaufort2020}. When requested for remeshing,
the patches are further subdivided until each admits a single parameter
map. The discrete surfaces and their maps constitute a CAD model that can
be stored in MSH and used for remeshing like any other CAD model.
A new mesher, \emph{grazer}, instead applies essentially the same
triangular and quadrilateral meshing algorithms directly to the input
triangulation, without first constructing a global
parametrization~\cite{scaffold2026} (Section~\ref{sec:surf}).

\medskip

Gmsh~5 introduces a new capability that goes beyond using several kernels
independently, allowing their geometries to be combined in a single model
and in the same Boolean operations.

\paragraph{A discrete CAD modeler.}

Gmsh~5 brings constructive solid geometry and meshing of exact and discrete
surfaces together in a new \emph{discrete CAD modeler}, distributed as
experimental in Gmsh~5.
It can build standard primitives
such as boxes and cylinders, accept a CAD model
triangulated after import through OpenCASCADE, or read a surface
triangulation directly. Solids from all three sources can enter the same
union, intersection or difference, and the result can be remeshed with
the same triangular and quadrilateral algorithms used on CAD models.
The Boolean operations act on the
facets. A free-form B-spline face is represented to the accuracy of its
triangulation, while recognized analytic surfaces remain available to the
mesh generator in exact form.
Earlier modelers illustrate several uses of faceted geometry. In MODEL,
Flaquer and Rodil evaluated Boolean operations on polyhedral approximations
of curved solids~\cite{flaquer1988}. CUBIT reconstructs a faceted boundary
representation from an existing mesh for remeshing~\cite{cubitfacet}.
Parasolid can cut a hole in a faceted body with an analytic cylinder,
retaining a cylindrical face in the result~\cite{parasolidconvergent}.
The discrete CAD modeler of Gmsh combines these three ideas with a
different aim, which is to produce a model for mesh generation rather than
a geometry for design. As in MODEL, the Boolean operations are
polyhedral, but they are evaluated with exact arithmetic instead of
tolerances. As in CUBIT, a boundary representation is reconstructed from a
triangulation, but the planes, spheres, cylinders, cones and tori it lies
on are recognized as well. And as in Parasolid, analytic faces survive the
operations, here whatever their origin: a primitive, a CAD face or a
surface recognized in a triangulation. The facets thus only carry the
topology and the domain of the parameters wherever an analytic surface is
known, so that the result of an operation can be meshed at any size and
order with nodes on the true geometry.

The critical step in a discrete Boolean operation is the exact intersection of two
triangulated surfaces. Following Bruno L\'evy's approach~\cite{levy2025},
we split both meshes along their intersection curves, a procedure known
as \emph{corefinement} in CGAL~\cite{cgalcorefinement}. For closed,
outward-oriented surfaces without self-intersections, exact
predicates~\cite{shewchuk1997} resolve even coplanar overlaps. We then
select the patches bounding the union, intersection or
difference~\cite{zhou2016,cherchi2022}. Intersection points are rounded
to double precision only at the end. Each output facet retains its source
parametrization and any associated analytic surface.
If a trimmed cylindrical patch crosses the original seam without wrapping
around the axis, we align the two sides by a rigid motion in the parameter
plane, giving the mesher a single continuous chart.

The triangulations that are used in the discrete CAD modeler are of three kinds.

\medskip
\noindent\textbf{Primitives.} The modeler represents boxes, spheres, cylinders,
cones, tori, rectangles and disks by triangulating their surfaces. The triangles are
situated within a relative distance $\varepsilon$ of the exact surface.
Each surface is given a parametrization
suited to meshing: plane coordinates; the stereographic projections of two
hemispheres for a sphere; the isometric development of cylinders and cones;
conformal maps onto annuli for the two halves of a torus.
When a surface
lies on a plane, a sphere, a cylinder, a cone or a torus, the
modeler also attaches this \emph{exact geometry} to it: the point, the first
and second derivatives and the closest point are then evaluated on the
analytic surface, and the triangulation only describes the domain of the
parameters. Curves between two such surfaces meeting at an angle are placed
on their exact intersection. Meshes of any size and order can therefore be
generated on a coarse discrete model, with nodes on the true geometry.
In the near term, we plan to add pipes swept along a path, B-spline
surfaces and patches fitted to boundary curves by plating. Ruled surfaces
can also be triangulated by joining points on adjacent rulings, and
surfaces of revolution by joining rotated copies of a sampled profile.

\medskip
\noindent\textbf{CAD models.} A CAD kernel can tessellate its faces to a
prescribed geometric tolerance. Gmsh can import a CAD model through
OpenCASCADE and pass its surface triangulation to the discrete modeler.
Exchanging the mesh through MSH preserves the classification of the
triangles on the original CAD faces.
If the triangles are exchanged through STL, the CAD topology must be
reconstructed. Tangential joins, such as a plane
meeting a fillet, have no sharp crease. The importer separates these
patches by region growing followed by variational shape
approximation with analytic proxies~\cite{cohensteiner2004,wu2005}, using a
tolerance derived from the precision of the input coordinates.

\medskip
\noindent\textbf{Arbitrary triangulations.} For an unclassified triangulation,
the importer merges coincident nodes and detects creases by fitting a
quadric to each side of an edge, over the nodes of the triangles within
three steps of that side that are not separated from it by a sharper edge.
The angle between the fitted normals distinguishes a crease from the
turn between facets of a coarsely sampled cylinder. Kobbelt et
al.~\cite{kobbelt2001} use the opening angle of a cone of normals to detect
sharp features in volume data.
A hysteresis threshold
retains weaker edges that continue a sharp chain. Sharp, boundary and
non-manifold edges define curves, the patches between them define surfaces,
and closed shells bound volumes. The importer fits planes by principal
axes and spheres by an algebraic fit followed by a geometric fit. For
cylinders and cones it estimates the axis from the direction of least
variation of the normals, and for tori from the line that best intersects
the normal lines. Among fits within tolerance at every node, it takes
the simplest whose error is at most twice the best error. Recognized
patches use the exact geometry and parametrizations of the corresponding
primitives. The remaining patches use the discrete parametrization
described above.

\begin{figure}[!htbp]
  \centering
  \resizebox{\linewidth}{!}{\(\displaystyle
    \Bigl(\vcenter{\hbox{\includegraphics[width=.335\linewidth]{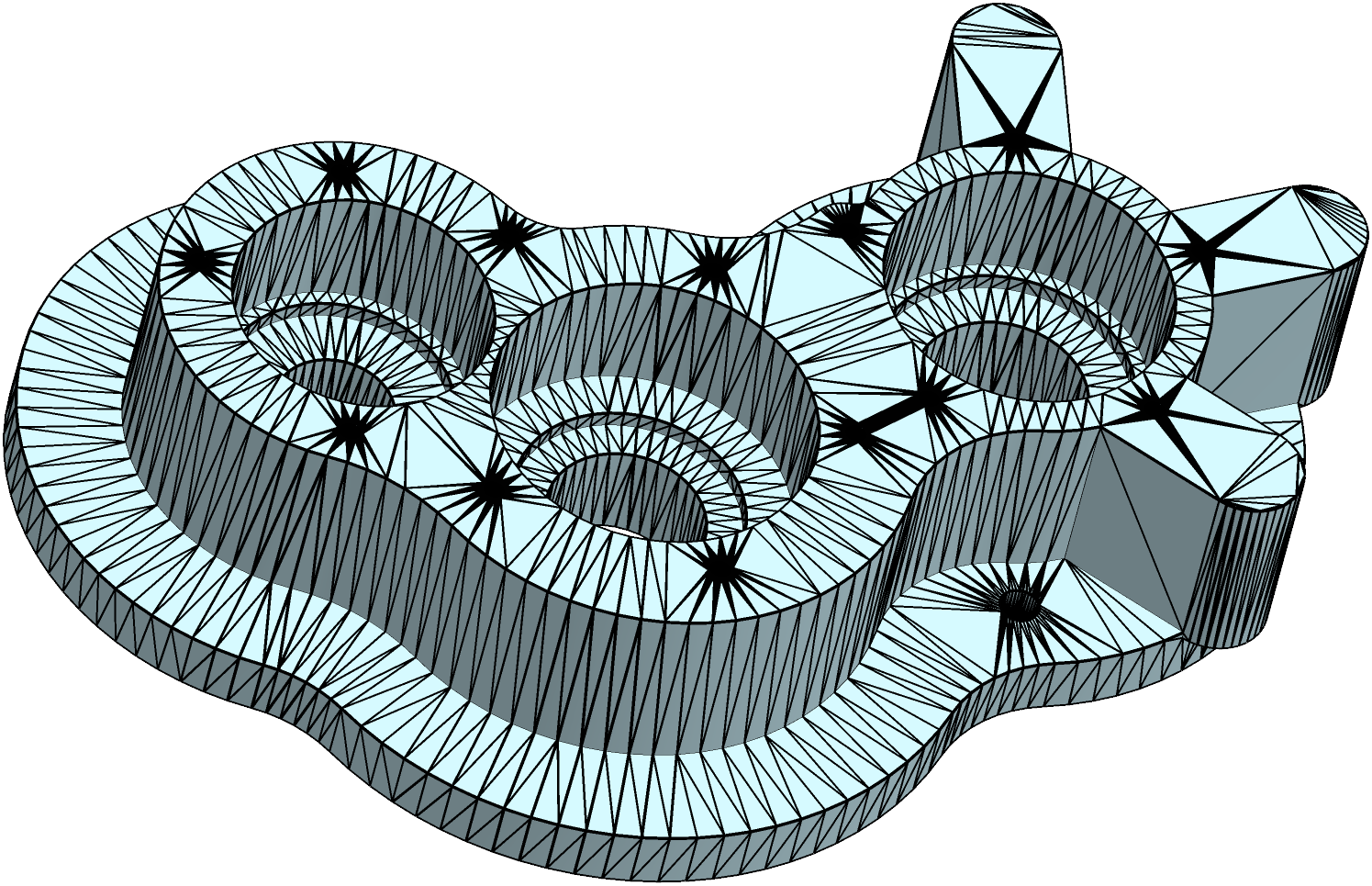}}}
    \cup \vcenter{\hbox{\includegraphics[width=.115\linewidth]{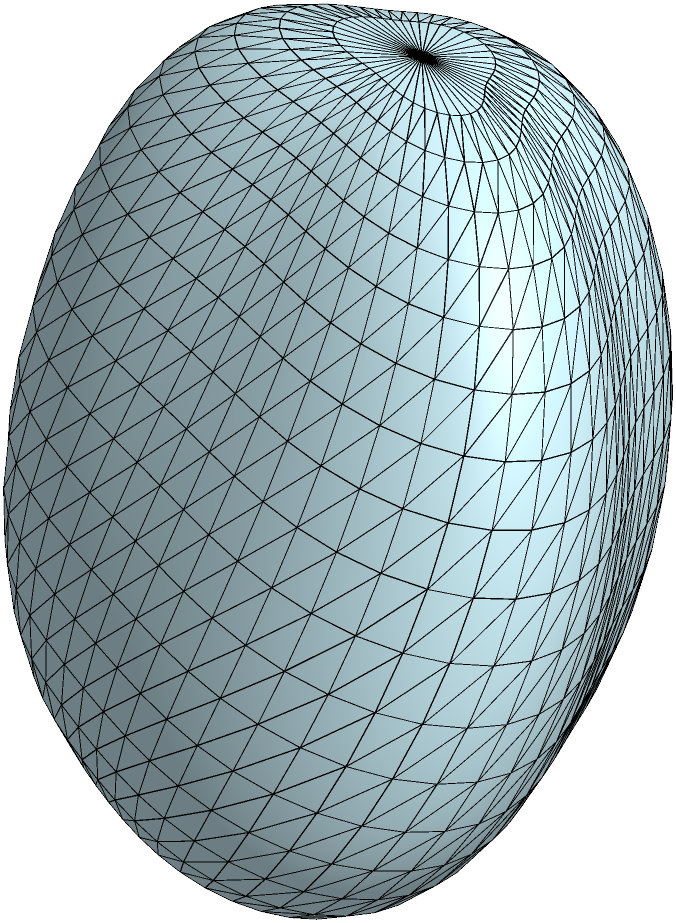}}}\Bigr)
    \setminus \vcenter{\hbox{\includegraphics[width=.105\linewidth]{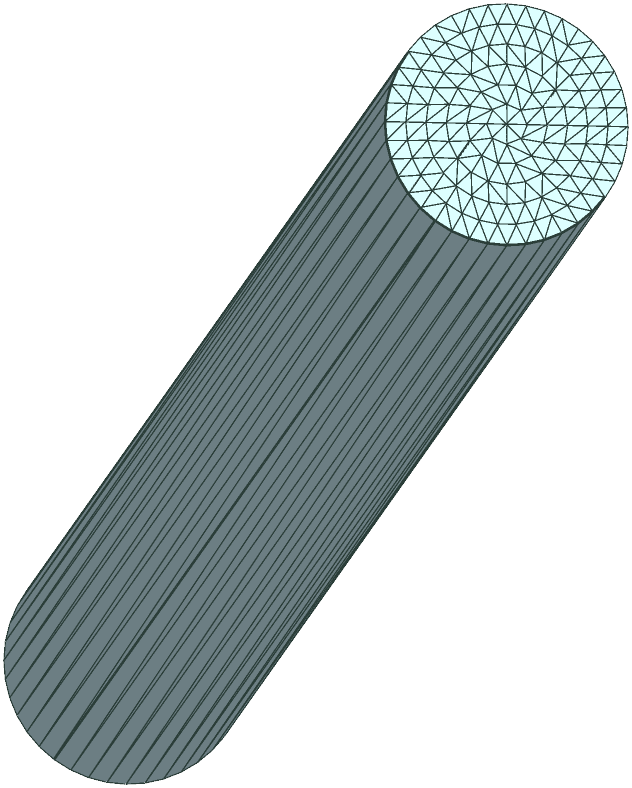}}}
    = \vcenter{\hbox{\includegraphics[width=.36\linewidth]{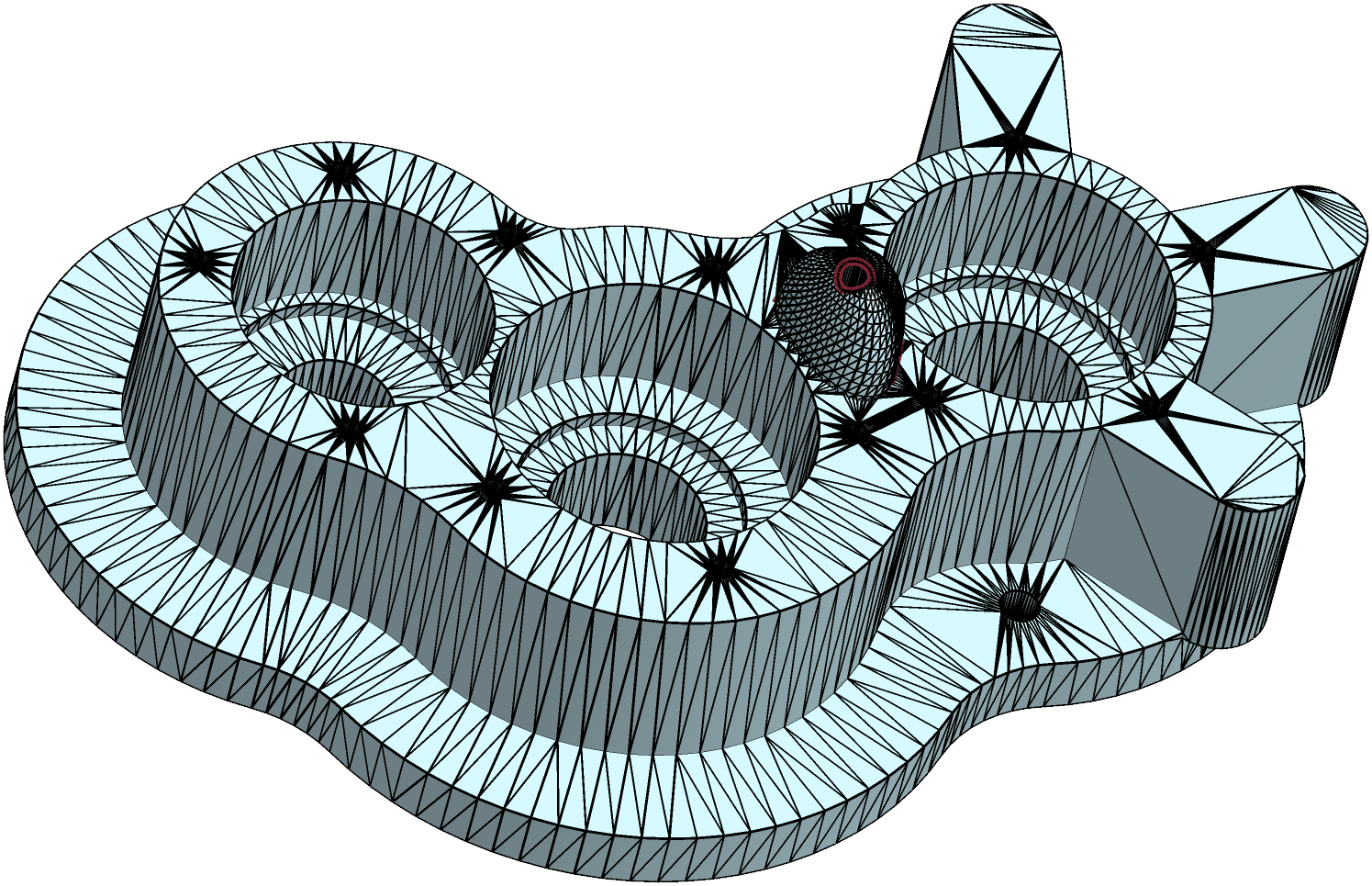}}}
  \)}
  \par\smallskip
  \begin{tabular}{@{}c@{\hspace{.018\linewidth}}c@{\hspace{.018\linewidth}}c@{}}
    \raisebox{-.5\height}{\includegraphics[width=.31\linewidth,height=.21\linewidth,keepaspectratio]{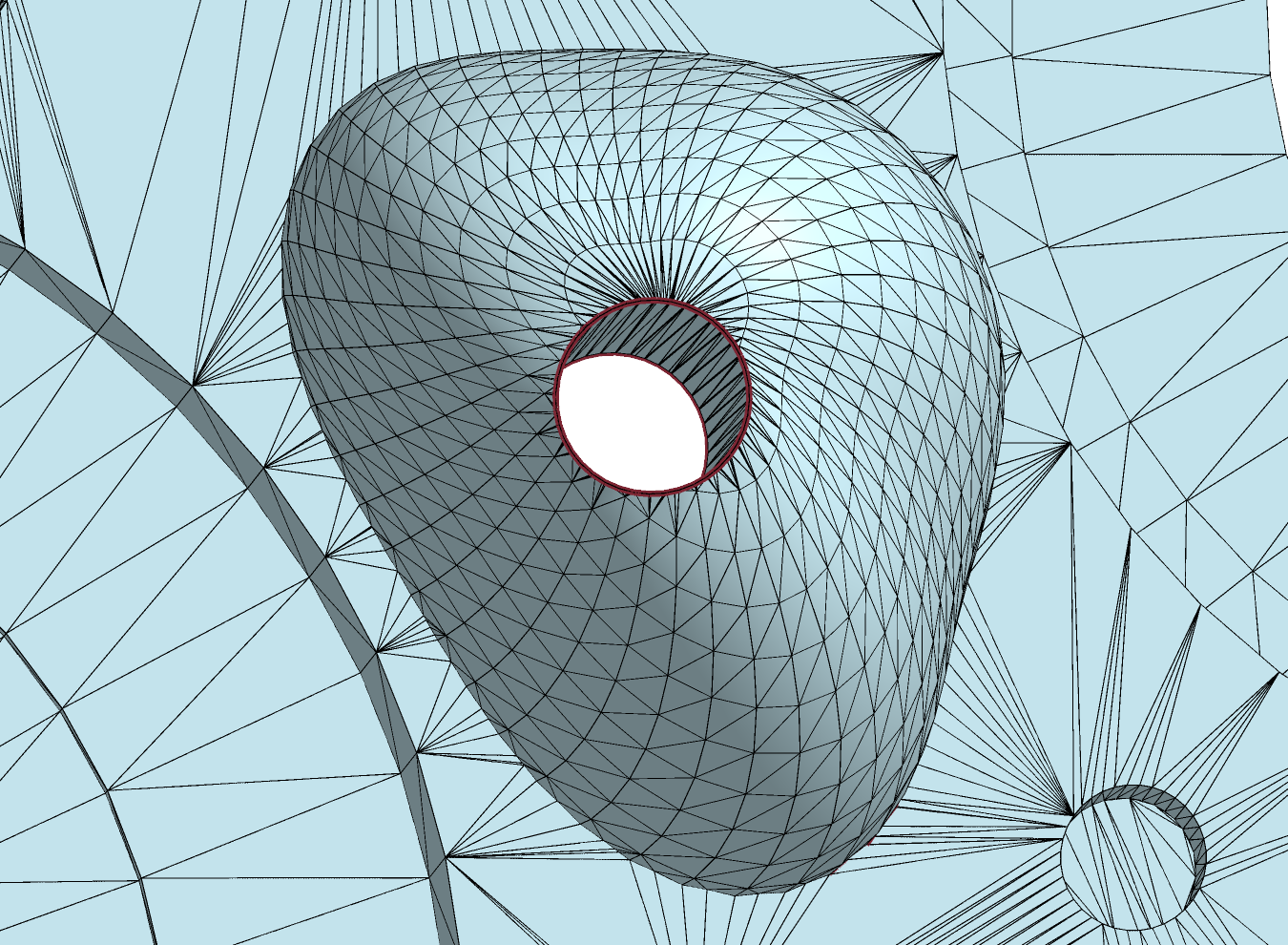}} & \raisebox{-.5\height}{\includegraphics[width=.31\linewidth,height=.21\linewidth,keepaspectratio]{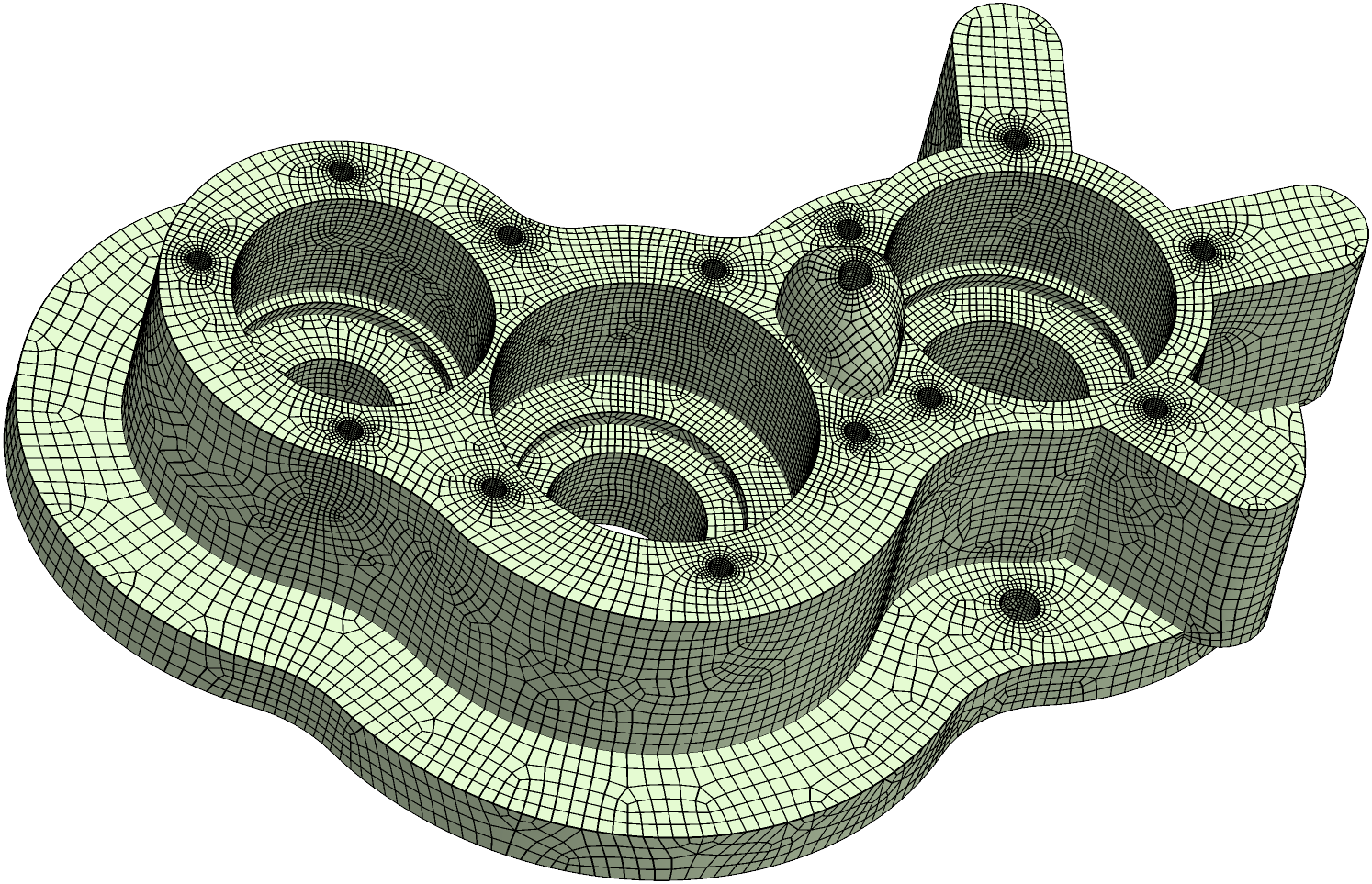}} & \raisebox{-.5\height}{\includegraphics[width=.31\linewidth,height=.21\linewidth,keepaspectratio]{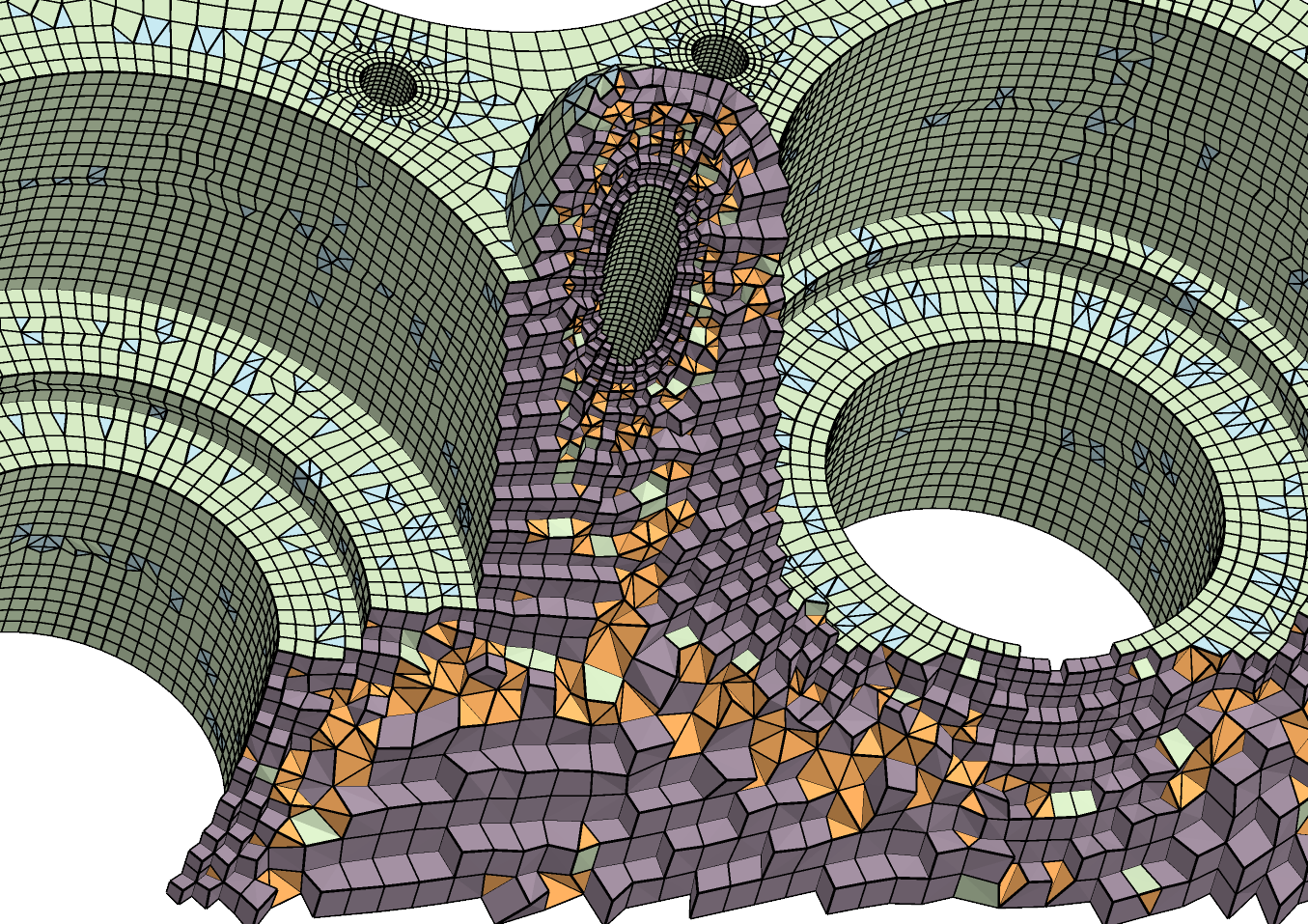}} \\
    \small Intersections & \small Quadrilateral surface mesh & \small Hex-dominant cutaway
  \end{tabular}
  \caption{Top, the triangulated casing is united with the boss and cut by
    the cylinder. Dark red lines mark the intersections around the boss
    and bore, enlarged below. The two meshes use a finer input tessellation
    of the same casing. In both meshes, boundary triangles are pale blue
    and boundary quadrilaterals are sage green. The cut exposes interior
    hexahedral faces in muted mauve and interior triangular faces in ochre.}
  \label{fig:dcad-mixed}
\end{figure}

Figure~\ref{fig:dcad-mixed} combines all three sources of geometry.  OpenCASCADE
tessellates the 119 faces of the STEP casing into $6\,044$ triangles. The
free-form boss is defined directly by 914 vertices and $1\,824$ triangles. We
unite the casing and boss, then bore both with a cylindrical primitive of radius
4.5~mm. The intersection curves split the incident facets, giving 121 geometric
faces.
For the final meshes, we apply the same operations to a finer tessellation of
the STEP casing, yielding a solid with 121 boundary faces. The prescribed mesh
size increases from 0.76~mm at the smallest holes to 4.5~mm away from the bores.
The surface mesh contains $51\,575$ quadrilaterals.  A separate volume mesh,
generated with the hex-dominant algorithm of Section~\ref{sec:hexdom}, contains
$122\,736$ hexahedra, accounting for about 81\% of its volume.

\section{Mesh generation}
\label{sec:meshing}

Mesh generation is the core of Gmsh. In this section, we present several
advances available in Gmsh~5, including mesh size fields that account for
curvature and proximity, the triangulation of parametric surfaces and the
remeshing of discrete surfaces. We also cover quadrilateral surface
meshing, prismatic boundary layers and the generation and validation of
high-order meshes. Given the major advances in tetrahedral meshing in
Gmsh~5, we discuss this topic separately in Section~\ref{sec:tetrahedral}.

\subsection{Mesh size fields}
\label{sec:msf}

A mesh size field $h : \reals^3 \to \reals_{>0}$ prescribes the size of
the elements at every point. Gmsh~2 already composed \emph{fields} like
functions~\cite{gmsh2009}: the distance to a set of entities, fed into a
threshold, combined with a mathematical expression by a minimum, restricted
to some volumes, and so on. Since then, fields can be anisotropic, can be
given as a callback through the programming interface, and are evaluated
concurrently by the parallel meshers. A field can also be a post-processing view
(\code{PostView}): a size computed by a solver from an error estimate on
one mesh prescribes the next one, which is how adaptation loops are written
with the programming interface. The automatic size field of Bawin, Henrotte and
Remacle~\cite{bawin2021} computes a size from the geometry alone
(curvature, thickness of narrow regions and a
bound on the gradation), stored on an octree, from a few parameters with
physical meaning: the number of points per circle and per gap, the minimum,
maximum and bulk sizes, and the gradation. For a chordal tolerance $d$
(\code{Mesh.MeshSizeFromCurvatureDeviation}), Gmsh can also estimate a
size directly from the local curvature $\kappa$. For $d\kappa \ll 1$, a
chord of length $\sqrt{8d/\kappa}$ deviates from the osculating circle by
approximately $d$. This optional curvature criterion combines with the
other size constraints.

\begin{figure}[htbp]
  \centering
  \begin{tabular}{@{}c@{\hspace{.035\linewidth}}c@{}}
    \includegraphics[width=.39\linewidth]{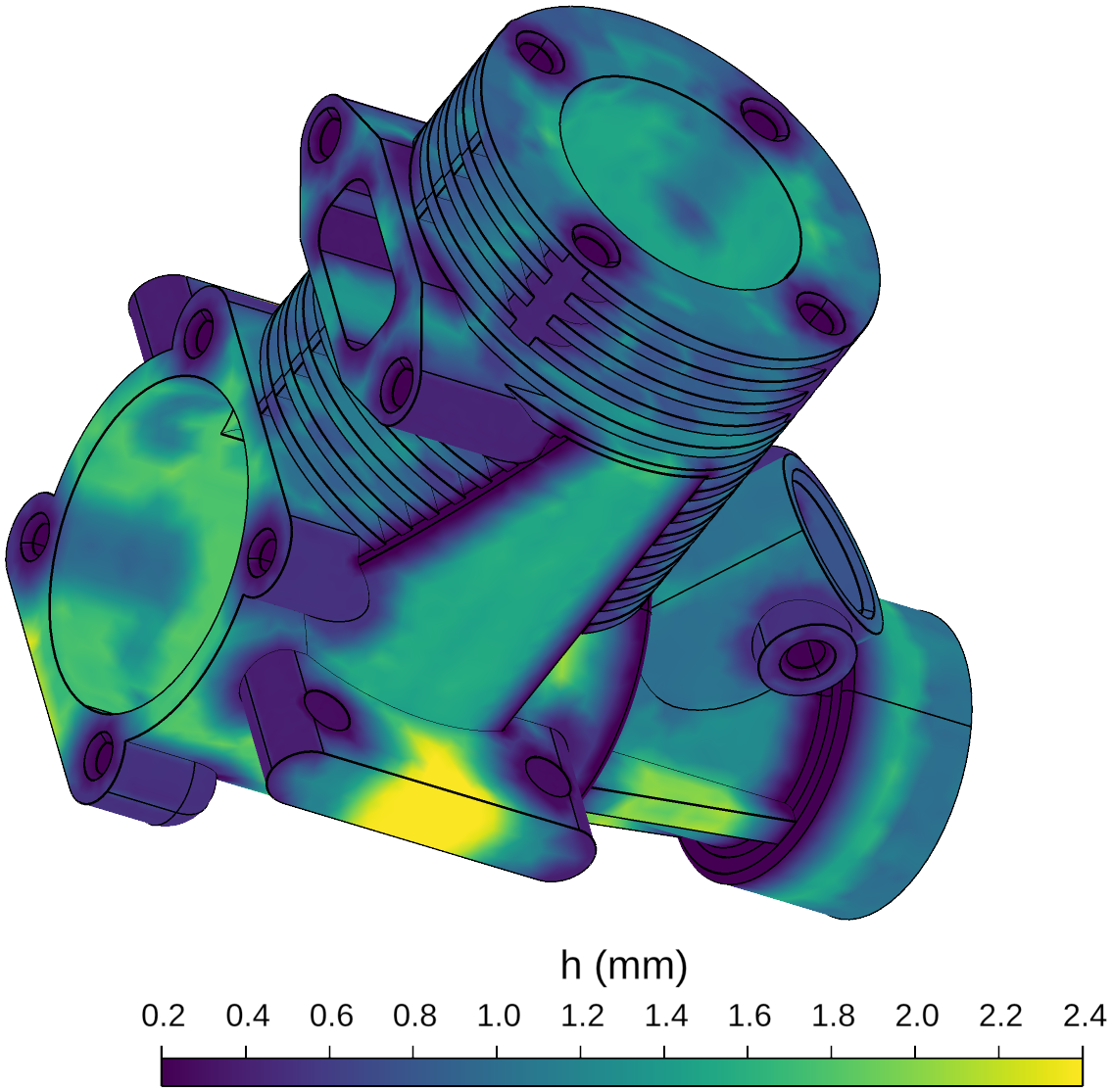} &
    \includegraphics[width=.39\linewidth]{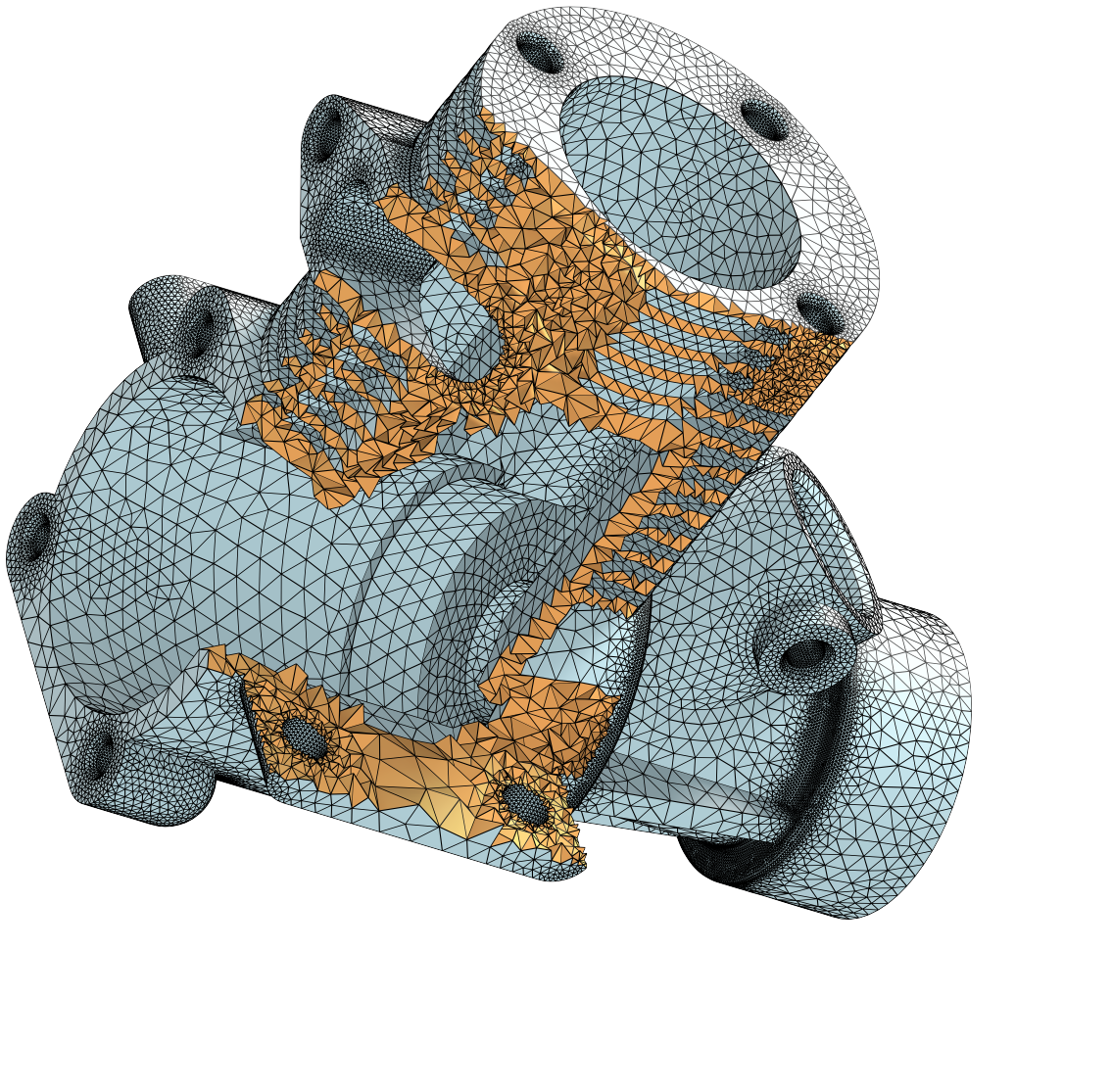} \\
    \small Automatic size field & \small Tetrahedral mesh cutaway
  \end{tabular}
  \caption{Automatic sizing of an engine block measuring approximately
    $54 \times 40 \times 50.7$~mm. Left, target edge length from the field
    of Bawin et al.~\cite{bawin2021}, with 36 points per circle, 1 point
    per gap, gradation 1.4, $h_{\min}=0.20$~mm and
    $h_{\max}=h_{\mathrm{bulk}}=2.40$~mm. Feature detection and smoothing
    are enabled. Right, a cutaway through the $415\,527$-tetrahedron mesh
    generated with Gmsh revision \code{590b72069}. Ochre triangles are
    interior faces exposed by removing whole cells. With the same settings,
    Gmsh~5.0.0-rc1 generated $415\,791$ tetrahedra.}
  \label{fig:automatic-size-field}
\end{figure}

Figure~\ref{fig:automatic-size-field} shows the engine block from the Gmsh
STEP benchmarks (\code{Block.stp}). Its 533 CAD faces bound a single
solid. Gmsh evaluates curvature and proximity on an initial triangulation
of these faces. The field refines the bore rims and the rounded edges
of the cooling fins. At the centre of a 0.80~mm fin, enabling
proximity detection reduces the target from 2.12 to 1.36~mm. In the mounting
foot the target remains 2.40~mm. The size in a thin region is the length
of the edges of the initial triangulation that cross it, divided by the
number of points per gap; with one point per gap, it is therefore never
smaller than the thickness, and grows with the initial triangulation, whose
edges join points of the two faces that do not face each other exactly:
with edges of at most 0.80, 1.10 and 1.40~mm, the target in the fin is
1.05, 1.36 and 1.47~mm.

\subsection{Surface meshing}
\label{sec:surf}

Parametric surfaces are meshed in their parameter plane with an anisotropic
metric~\cite{borouchaki2000}. This choice lets one mesher serve all surfaces,
but its difficulty lies in the parametrizations met in practice. Many are
singular: a sphere represented by longitude and latitude has two poles where
$\partial_u \x \times \partial_v \x = \vec{0}$. Close to such points a valid
triangle of the parameter plane need not give a valid triangle in space. The
modification of the planar algorithms described in~\cite{remacle2022} handles
parametrizations with isolated singularities, a frequent cause of the surface
meshing failures reported by users. Since Gmsh~4.5 the default algorithm is the
frontal-Delaunay one~\cite{rebay1993}, and since Gmsh~4.9 the initial mesh of a
surface is built by a new algorithm on a half-edge data structure.

\begin{figure}[htbp]
  \centering
  \small
  \begin{tabular}{@{}c@{\hspace{.016\linewidth}}c@{\hspace{.016\linewidth}}c@{}}
    \includegraphics[width=.315\linewidth,height=.22\linewidth,keepaspectratio]{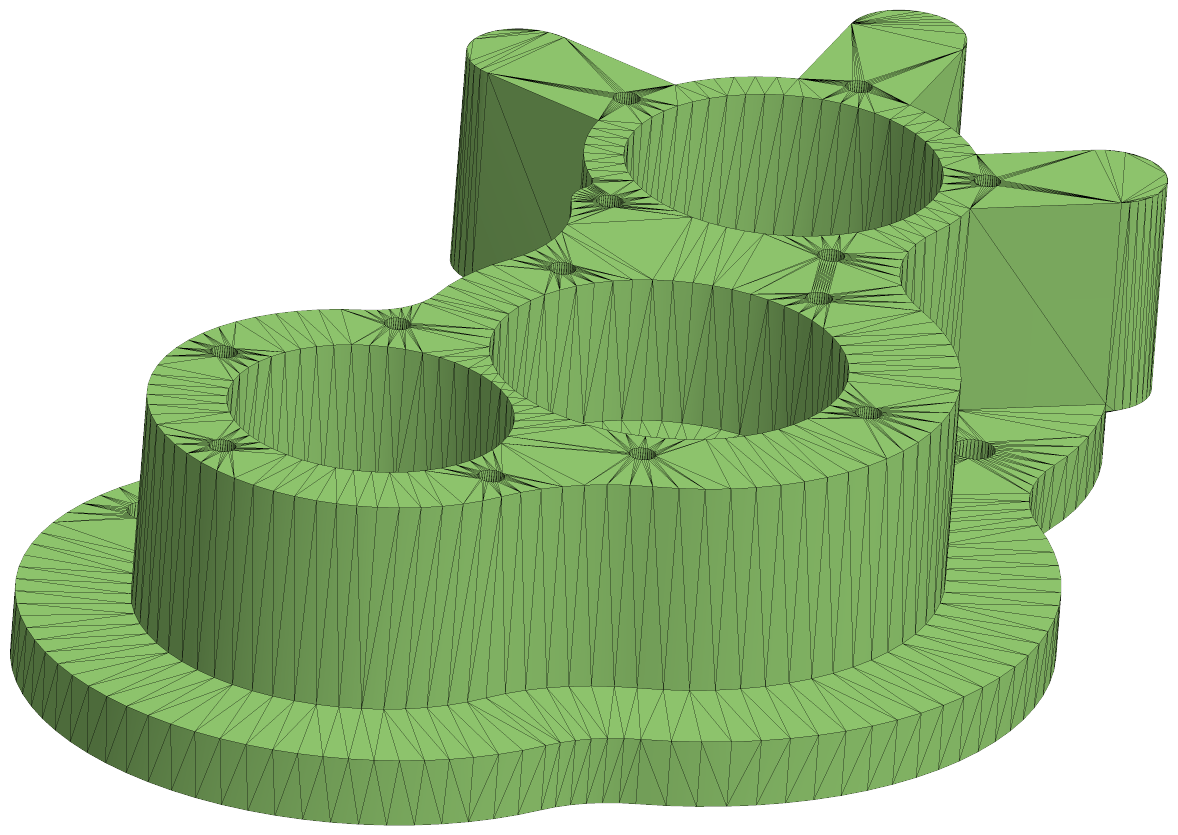} & \includegraphics[width=.315\linewidth,height=.22\linewidth,keepaspectratio]{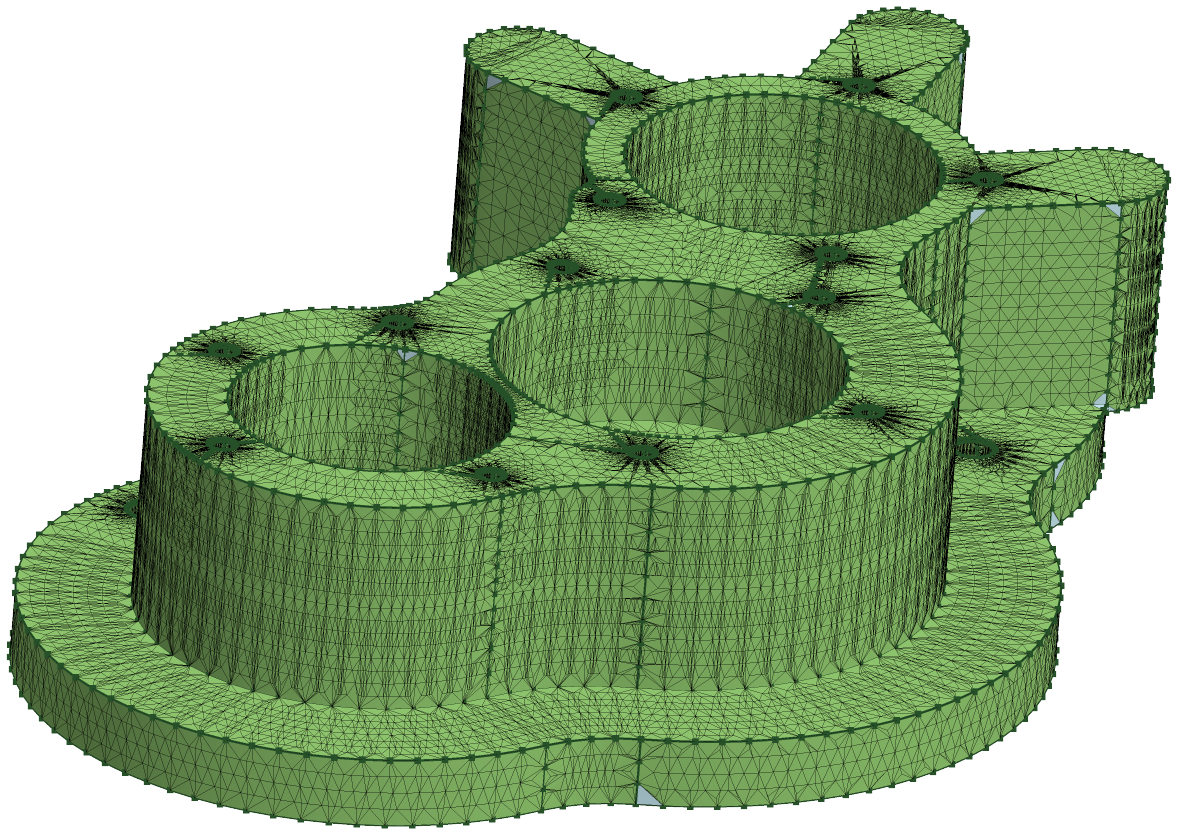} & \includegraphics[width=.315\linewidth,height=.22\linewidth,keepaspectratio]{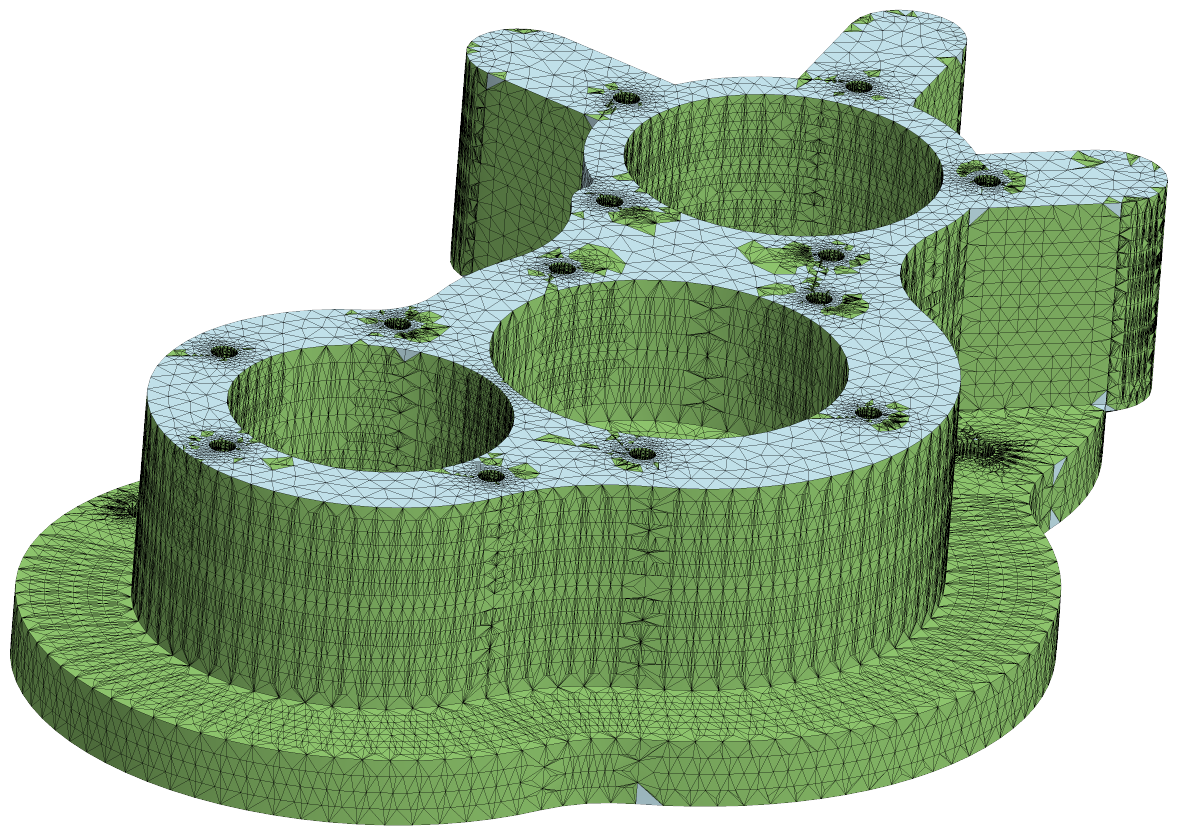} \\
    Input triangulation & With 1D curve mesh & 10\% grazed \\[.6ex]
    \includegraphics[width=.315\linewidth,height=.22\linewidth,keepaspectratio]{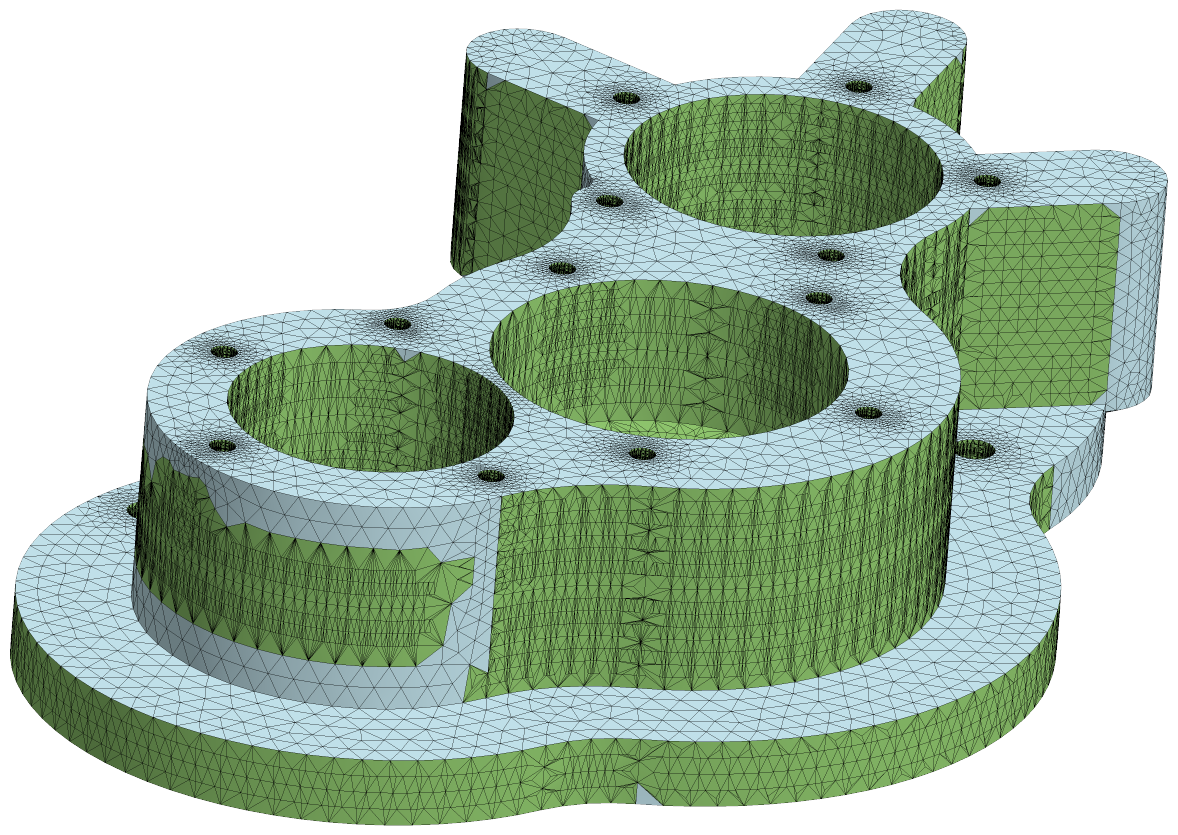} & \includegraphics[width=.315\linewidth,height=.22\linewidth,keepaspectratio]{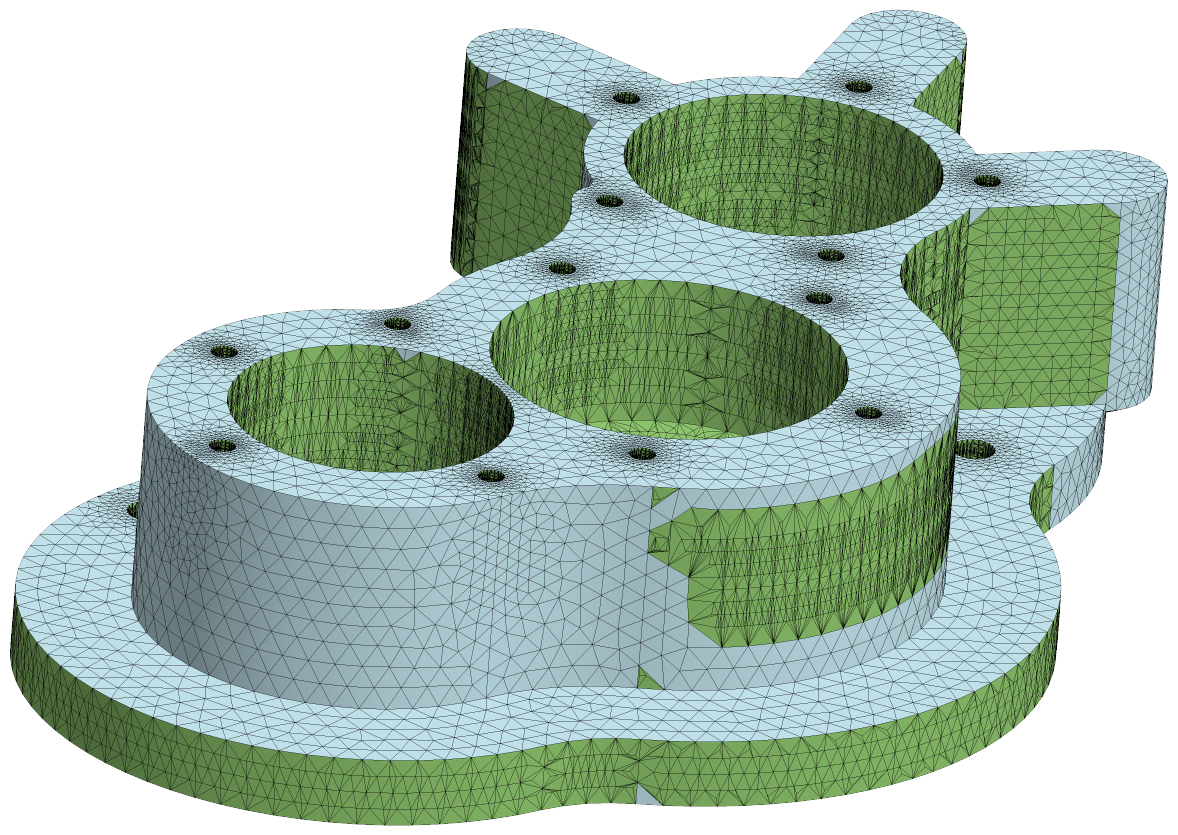} & \includegraphics[width=.315\linewidth,height=.22\linewidth,keepaspectratio]{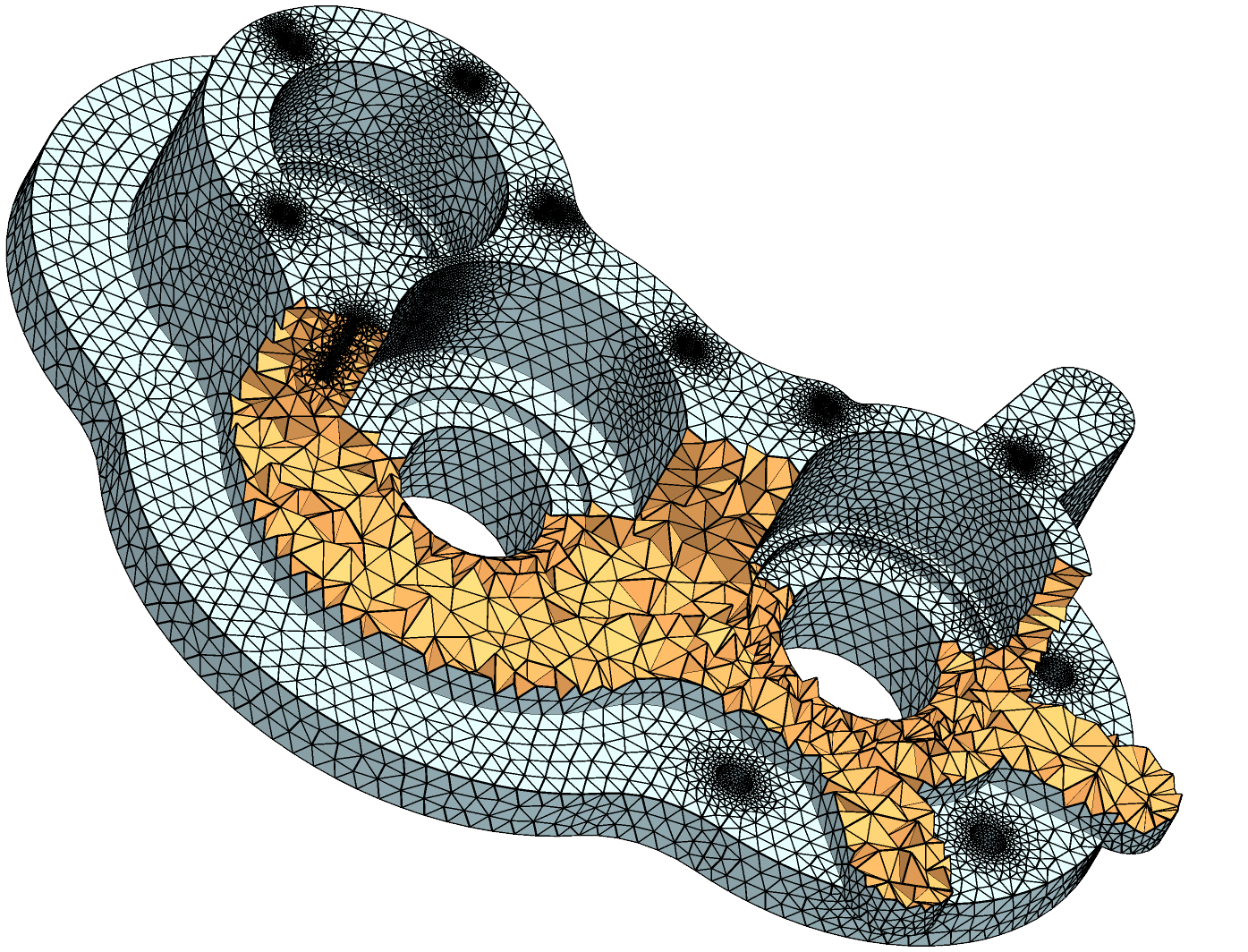} \\
    20.5\% grazed & 22\% grazed & Final volume cutaway
  \end{tabular}
  \caption{Remeshing a pump casing with the grazer mesher. The pasture
    (the working copy of the input triangulation that the advancing front
    progressively replaces) is shown in green. In the second panel, dark green marks the 1D curve
    mesh. A triangle appears in pale blue once all three of its vertices
    belong to the new mesh. The percentages give the fraction of the
    $24\,411$ front insertions completed.
    At 20.5\% and 22\% the front crosses the left and right outer walls,
    respectively. In the final mesh of $156\,462$ tetrahedra, pale blue marks
    the exterior and ochre marks the interior faces exposed by the cut.}
  \label{fig:stl-remeshing}
\end{figure}

The grazer mesher (see Section~\ref{sec:geom}) generates surface meshes directly
from triangulations~\cite{scaffold2026}. The input triangles define the
reference surface. Grazer works on a copy of this triangulation, which we call
the \emph{pasture}. On each face, it first splits the long edges of the input
facets according to the size field, then inserts the vertices of the 1D curve
mesh, so that adjacent faces share the same mesh edges along their common
curves, and flips edges. The advancing front then places vertices on the
reference surface. Weighted Bowyer--Watson cavity updates retriangulate the
working mesh in local planar charts. As the front advances, it replaces the
pasture with the new surface mesh, patch by patch.
Figure~\ref{fig:stl-remeshing} illustrates this process on a pump casing.  Its
triangulation, tessellated by OpenCASCADE from the STEP file, has $6\,044$
triangles on 119 faces.  Grazer remeshes these faces in turn, using the
curvature and proximity size field of Section~\ref{sec:msf}. The resulting
$56\,678$ triangles form the boundary of the tetrahedral mesh.

Periodic meshes are obtained by copying the mesh of a source entity to its
image under an affine transformation; the correspondence between the nodes
is kept and exported. Gmsh~5 also computes these correspondences for transfinite, extruded
and subdivided meshes.

\subsection{Quadrilateral meshes}
\label{sec:quad}

Gmsh can recombine a surface triangulation by pairing adjacent triangles.
Blossom-Quad formulates the pairing as a minimum-cost perfect matching
problem on the dual graph~\cite{blossom}. The triangle mesh largely
determines what this pairing can achieve. For instance, the frontal-Delaunay
algorithm for quadrilaterals (\code{Mesh.Algorithm = "delquad"}) uses the
$L^\infty$ norm to favour right triangles~\cite{delquad}. Bipartite
topological labelling provides a separate route to
quadrangulation~\cite{georgiadis2022}.

In Gmsh~5, the packing of parallelograms, the two-dimensional counterpart
of the frontal point insertion of~\cite{baudouin2014}, replaces the former
quasi-structured mesher~\cite{reberol2021}. To obtain a recombined
packed mesh, select the packing algorithm and enable recombination
(\code{-quad} on the command line does both, and also requests the
full-quadrilateral recombination described below). A scaled cross field on a
background triangulation, computed as in the quasi-structured mesher by
diffusion at decreasing length scales~\cite{viertel2019,beaufort2017},
gives two orthogonal tangent directions and a
target spacing. Starting at the curve nodes, a front proposes neighbours
one local spacing away in each of the four signed tangent directions.
It projects the candidates back onto the surface and rejects points
that fall in the exclusion neighbourhood of an accepted point. The
surviving points are inserted in a surface triangulation. Packing can be
selected globally (\code{Mesh.Algorithm = "pack"}) or face by face. The
\code{Recombine Surface} constraint requests quadrilaterals on selected
faces, and \code{Mesh.RecombineAll = 1} enables recombination throughout.
Blossom (\code{Mesh.RecombinationAlgorithm = "blossom"}) is the default
matching method in builds that include it. Without an
explicit choice of surface algorithm or recombination, Gmsh generates
frontal-Delaunay triangles.

On a recombined packed face, a local optimizer then changes the mesh
connectivity and moves interior nodes on the CAD surface. It scores
small patches by cell shape, the number of triangles and the valence of
their vertices. It accepts a replacement when its elements are valid
and its energy decreases. This step (\code{Mesh.PackOptimize}, on by
default) preserves the mesh of the curves, including seams and embedded
curves. It precedes the construction of periodic copies and extruded
meshes. Simple faces can also be filled with a quadrilateral pattern~\cite{bunin2006}.
This option (\code{Mesh.PackPatterns}) is off by default because such
patterns need not follow the prescribed sizes inside the face.

Ordinary recombination can leave triangles. To request quadrilaterals
throughout, \code{Mesh.RecombinationAlgorithm = "blossom-full-quad"} first
meshes the face at twice the target spacing, using alternate nodes of each
bounding curve. After recombination and optimization, each coarse quadrilateral
is split into four and each remaining triangle into three quadrilaterals.  The
original curve nodes are restored, so an adjacent face can use a different
algorithm. This requires an even number of segments on each nondegenerate
bounding or embedded curve. An imposed odd count triggers ordinary recombination
on that face. A final validity check can also split very poor quadrilaterals
into triangles.

\begin{figure}[htbp]
  \centering
  \includegraphics[width=\linewidth]{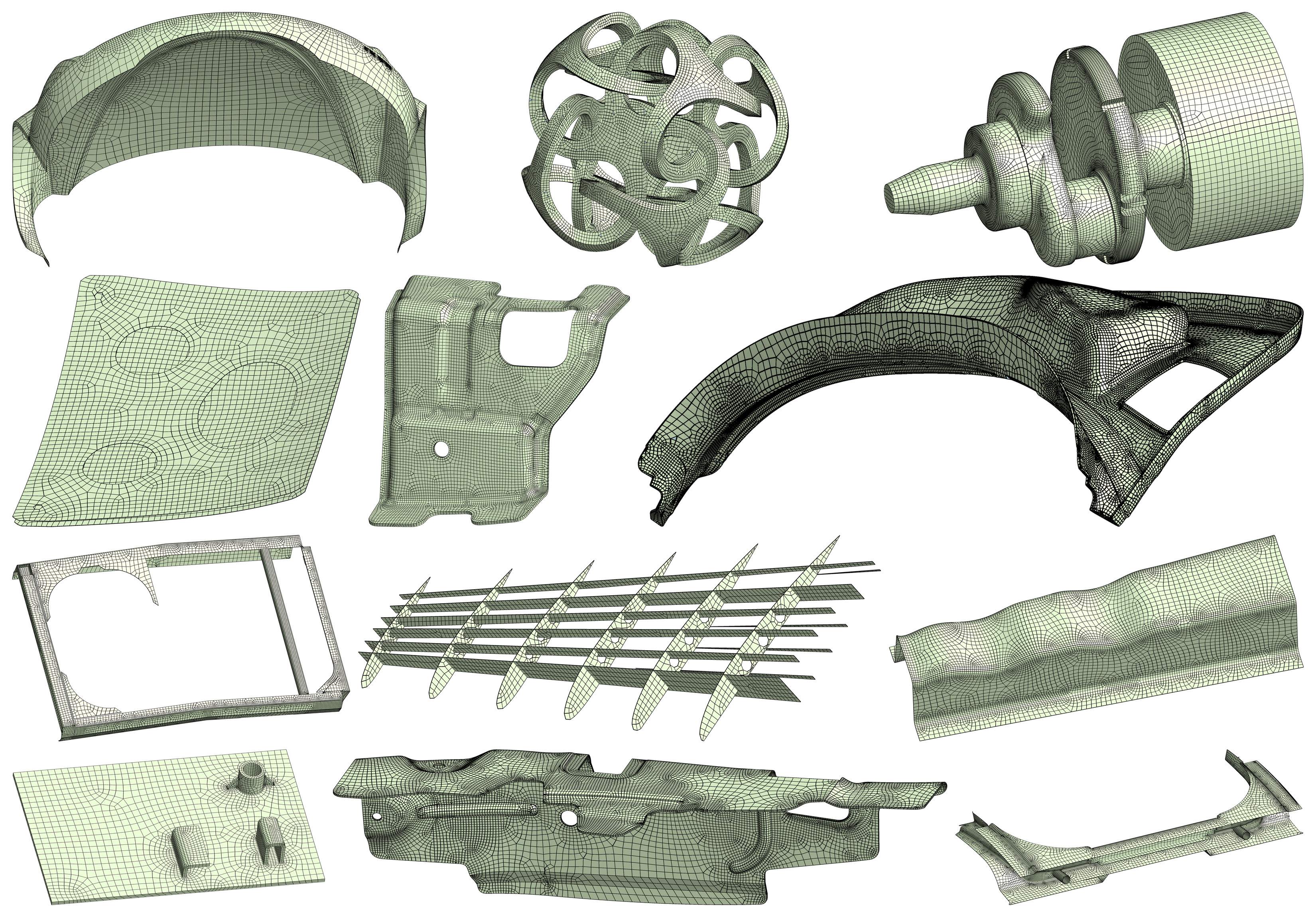}
  \caption{Quadrilateral-dominant surface meshes with automatic sizing
    based on curvature and proximity (24 points per circle, 1 point per
    gap, gradation 1.4). The perforated cage from MATTopo is shown at
    the centre of the top row.
    The meshes shown, generated with Gmsh revision \code{590b72069}, contain
    $238\,738$ quadrilaterals (sage green) and $3\,242$ triangles (pale blue).
    With the same settings, Gmsh~5.0.0-rc1 generated $238\,480$
    quadrilaterals ($98.65\%$ of the surface elements) and $3\,266$ triangles.
    The automatic size field is sampled on a pilot triangulation and passed
    to the packing as a post-processing view.
    Models are shown at independent scales.}
  \label{fig:quad-gallery}
\end{figure}

Figure~\ref{fig:quad-gallery} illustrates the method on eleven industrial
CAD models from the Gmsh benchmark collection and a perforated cage
from MATTopo~\cite{wang2024mattopo}. For each model, Gmsh
evaluates the automatic size field of Section~\ref{sec:msf} on a pilot
triangulation and interpolates its target lengths during point packing.
Ten models use the full-quadrilateral recombination, the cage and one
trim panel ordinary Blossom recombination. In the Gmsh~5.0.0-rc1 runs,
all $2\,850$ model faces are meshed, with positive signed inverse condition
numbers for every element. Of the $3\,266$ remaining triangles, $2\,908$ are on the two
models recombined without the full-quadrilateral option; the others are on
faces with an odd number of curve segments or were split by the final
validity check.

\subsection{Boundary-layer meshes}
\label{sec:boundary-layers}

Gmsh has long built boundary layers while meshing, by extruding the mesh of the
walls in layers or through the \code{BoundaryLayer} field in two dimensions. The
new \code{BoundaryLayer} plugin, distributed as experimental in Gmsh~5, works
instead on an existing mesh, in two and three dimensions. In three dimensions,
it duplicates the vertices on the selected wall triangles and inserts a single
layer of zero-thickness prisms between the wall and the tetrahedra. Keeping the
wall fixed, it pushes the duplicated vertices into the fluid domain and adjusts
the surrounding tetrahedra.  The target thickness is reduced in narrow gaps. The
plugin then splits each inflated prism into layers graded according to the
requested first-layer height and growth ratio. Making room for the layers by
moving an existing mesh away from the walls goes back to Bottasso and
Detomi~\cite{bottasso2002}, who deflated a tetrahedral mesh with a spring
analogy before inserting the layers. Closed advancing-layer
methods~\cite{alauzet2015closed} push the layers into a volume mesh moved and
reconnected as they advance, PostBL~\cite{jain2014postbl} adds layers to an
existing mesh, and code\_saturne~\cite{archambeau2004} and the snappyHexMesh
tool of OpenFOAM~\cite{openfoamshm} shrink the mesh away from the walls before
extruding the wall faces.

\begin{figure}[htbp]
  \centering
  \includegraphics[width=.90\linewidth]{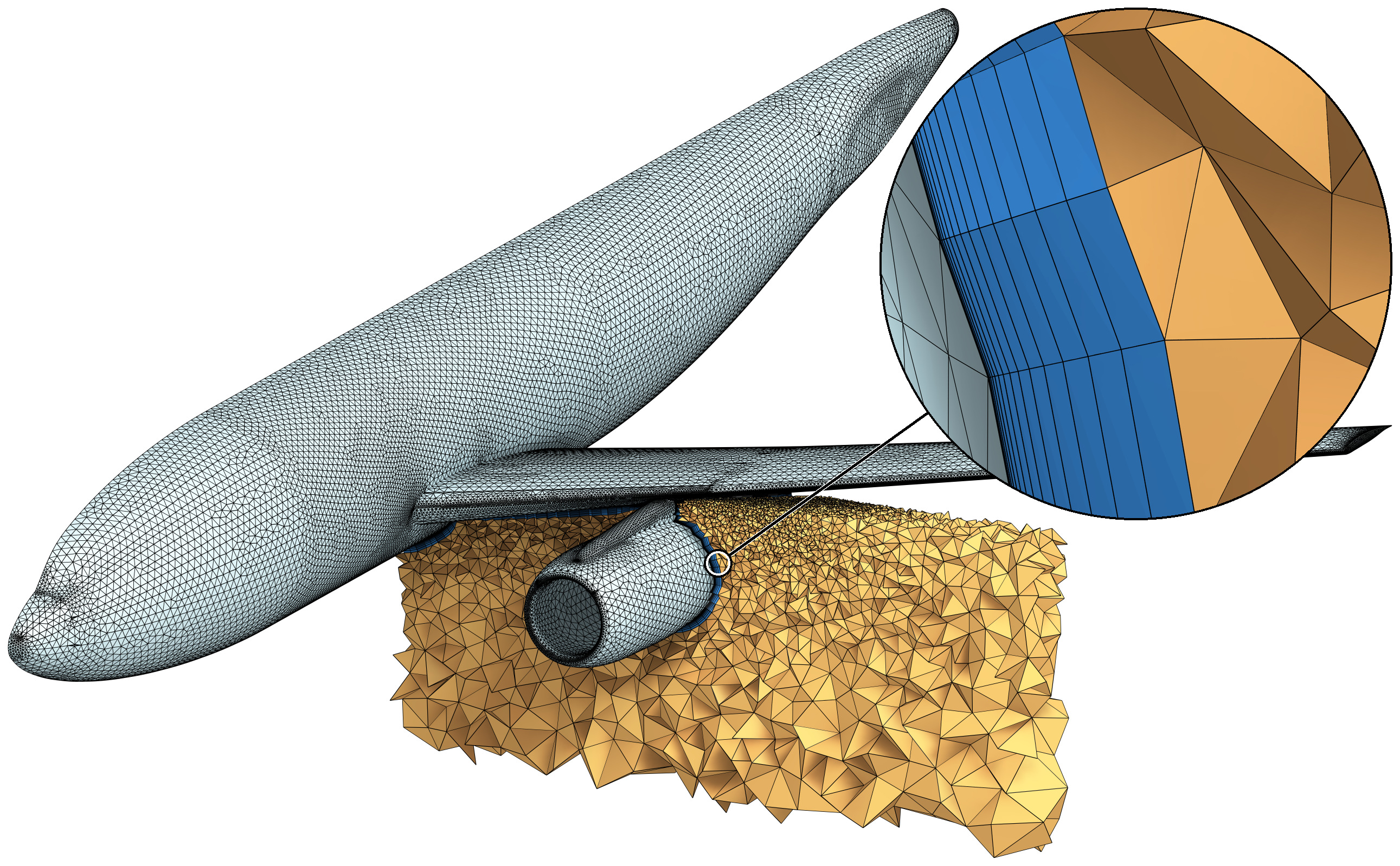}
  \caption{Hybrid mesh around the DLR-F6 half-model. A transverse cut
    just aft of the leading edge of the wing--pylon junction extends from the
    fuselage to beyond the nacelle. Surface triangles are pale blue and
    exposed tetrahedral faces are ochre. The inset shows the fifteen blue
    prism layers meeting the tetrahedral core on the outboard side of the
    nacelle. The complete fluid mesh contains $861\,090$ prisms and
    $2\,272\,962$ tetrahedra.}
  \label{fig:boundary-layers}
\end{figure}

Figure~\ref{fig:boundary-layers} shows the DLR-F6 half-model. Each of the
$57\,406$ wall triangles supports a column of fifteen prisms whose outer
triangular face matches a tetrahedron. The prescribed first-layer height
is 0.02 in model units, the growth ratio is 1.4 and the target thickness
is 6. The tetrahedral mesh is generated with the size at each wall node
taken from its smallest wall edge (\code{Mesh.MeshSizeExtendFromBoundary =
2}), so that the tetrahedra next to the layers are about as large as the
wall triangles.

\subsection{High-order meshing}
\label{sec:ho}

Gmsh~5 builds high-order meshes indirectly by curving a straight-sided mesh.

To raise the order, Gmsh first adds interpolation nodes throughout the
straight-sided mesh, on edges, on faces and inside elements as required
by the polynomial degree. It then moves the added nodes classified on
CAD curves and surfaces onto those entities. Gmsh can adjust their positions
along each entity. The aim is for the curved edges and faces to converge
to the underlying geometry at the optimal rate for their polynomial degree
as the mesh is refined~\cite{toulorge2016}. In Gmsh~5 this node
generation is multithreaded, the threads sharing the nodes created on the
edges and faces common to adjacent elements, and it is also faster on a
single thread: for 9.0 million tetrahedra, the second-order nodes are
generated in 10.1~s, down from 131~s in Gmsh~4.15
(Table~\ref{tab:serial}).

Since our 2009 paper on Gmsh~2, we have worked extensively on high-order
meshing, and here we summarize the methods available in Gmsh~5.

\paragraph{Validity.} In 2013, Johnen, Remacle and Geuzaine showed how to
certify that the Jacobian determinant $J$ of the element map is positive
throughout the reference element~\cite{johnen2013}. They express $J$ in the
Bernstein--B\'ezier basis, $J(\vec{\xi}) = \sum_i b_i B_i(\vec{\xi})$.
The basis functions are nonnegative and sum to one. At each corner, $J$
equals the corresponding coefficient. These properties give
\begin{equation}
  \min_i b_i \;\le\; \min_{\vec{\xi}} J(\vec{\xi}) \;\le\;
  \min_{i\,\in\,\mathrm{corners}} b_i .
\end{equation}
A positive lower bound certifies validity over the whole element.
A nonpositive value of $J$ at any point proves invalidity. When the bounds
straddle zero, subdivision tightens them. Gmsh's
\texttt{AnalyseMeshQuality} plugin uses this test to certify validity
element by element. The analysis was also applied to
triangles~\cite{johnen2014}, extended to pyramids~\cite{johnen2015} and
adapted to bound shape-quality measures~\cite{johnen2018}.

\paragraph{Untangling.} Toulorge et al.~\cite{toulorge2013} repaired
invalid elements by moving the nodes in a patch around each fold. Their
optimizer applies a logarithmic barrier to the scaled B\'ezier coefficients.
The barrier starts below the smallest coefficient and is raised between
minimizations until the coefficients are positive. Nodes on CAD curves
and surfaces can slide along their entity. In 2016, Toulorge, Lambrechts
and Remacle added a measure of the distance between the curved mesh and
the CAD boundary to the objective. This lets the optimizer improve the
geometric approximation while it untangles the mesh~\cite{toulorge2016}.
To initialize the optimization, boundary displacements can be propagated
into the volume by a linear elasticity solve~\cite{persson2009} or along
boundary-layer columns by a meta-element mapping~\cite{geuzaine2015}.

More recently, Coiffier, Johnen and Remacle~\cite{coiffier2025} expressed the
Jacobian coefficients of curved simplices as weighted sums of signed areas of
linear triangles or signed volumes of linear tetrahedra formed from the B\'ezier
control points of the curved element. They adapted a regularized Winslow
energy~\cite{garanzha2021} to drive these sums above zero. Taking the
straight-sided elements as the target shapes preserves the anisotropy of thin
boundary-layer triangles. Gmsh also uses a decomposition into linear tetrahedra
to apply Winslow untangling to quadratic prismatic and hexahedral boundary
layers. The Jacobian bounds provide a separate validity check on the resulting
curved elements.

\begin{figure}[htbp]
  \centering
  \begin{tabular}{@{}c@{\hspace{.016\linewidth}}c@{\hspace{.016\linewidth}}c@{}}
    \raisebox{-.5\height}{\includegraphics[width=.312\linewidth,height=.235\linewidth,keepaspectratio]{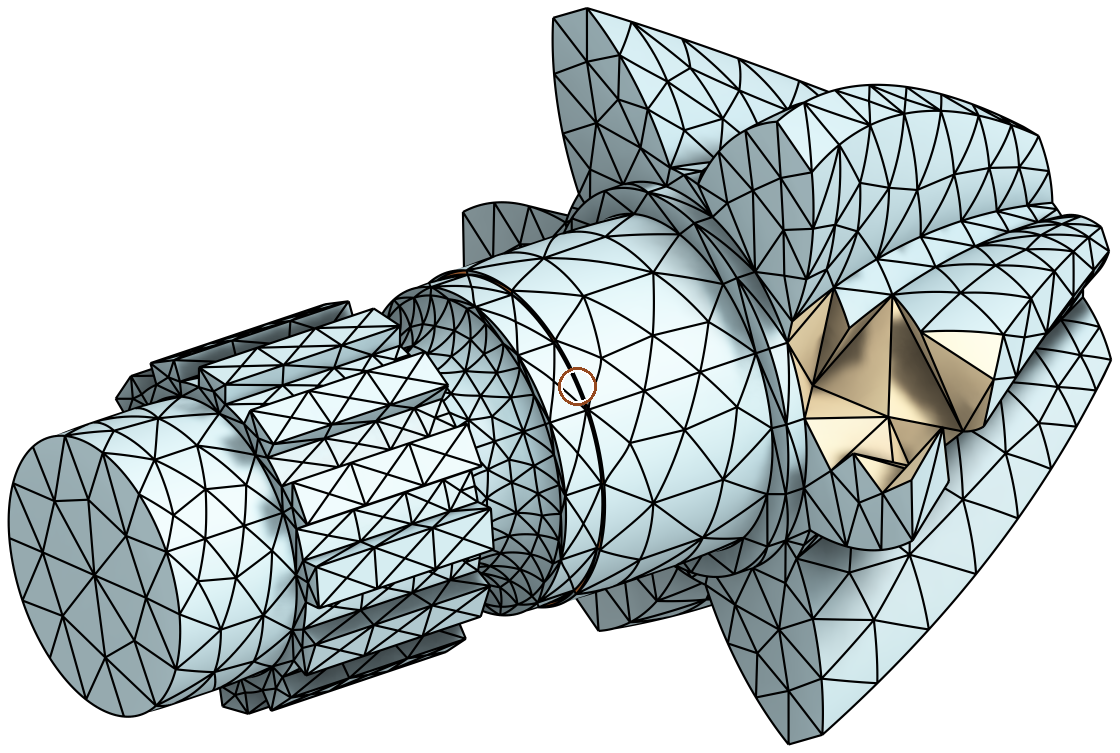}} & \raisebox{-.5\height}{\includegraphics[width=.312\linewidth,height=.235\linewidth,keepaspectratio]{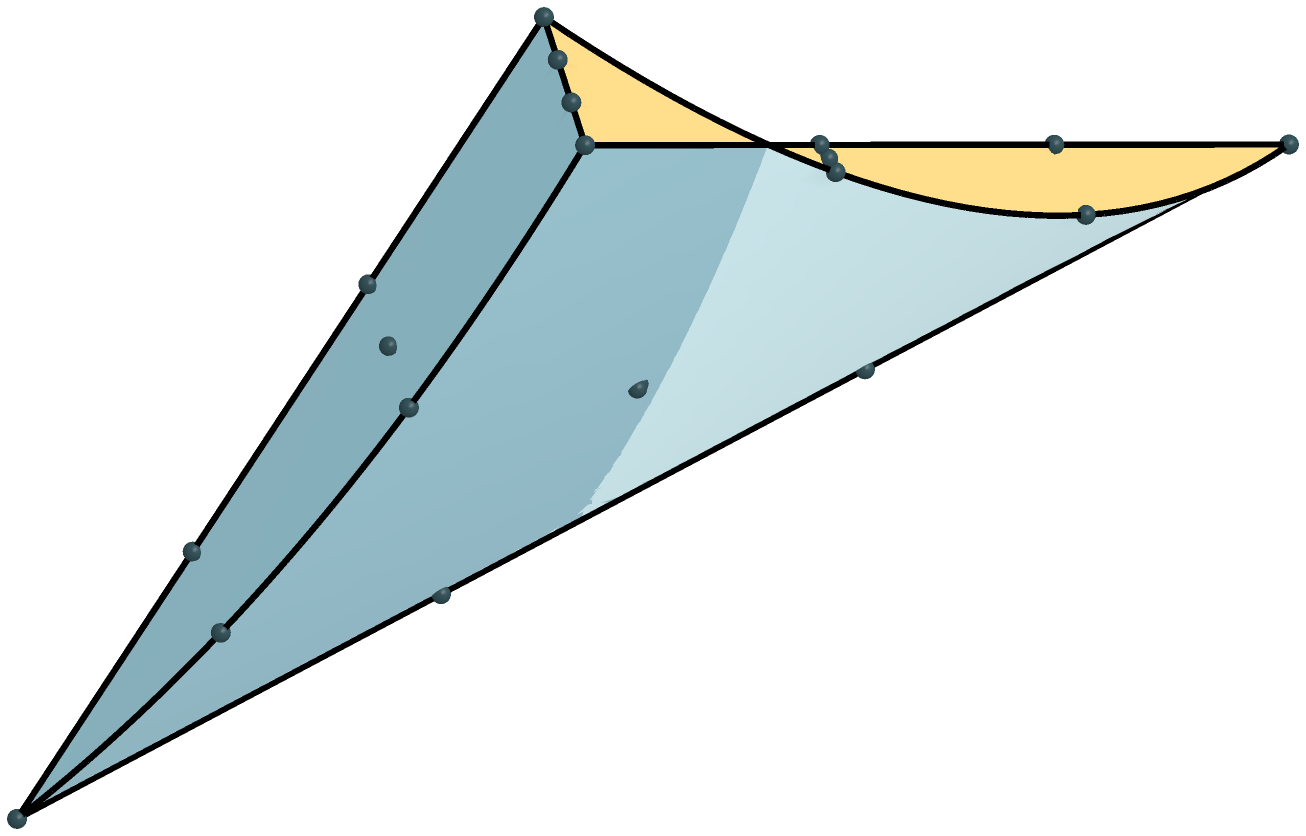}} & \raisebox{-.5\height}{\includegraphics[width=.312\linewidth,height=.235\linewidth,keepaspectratio]{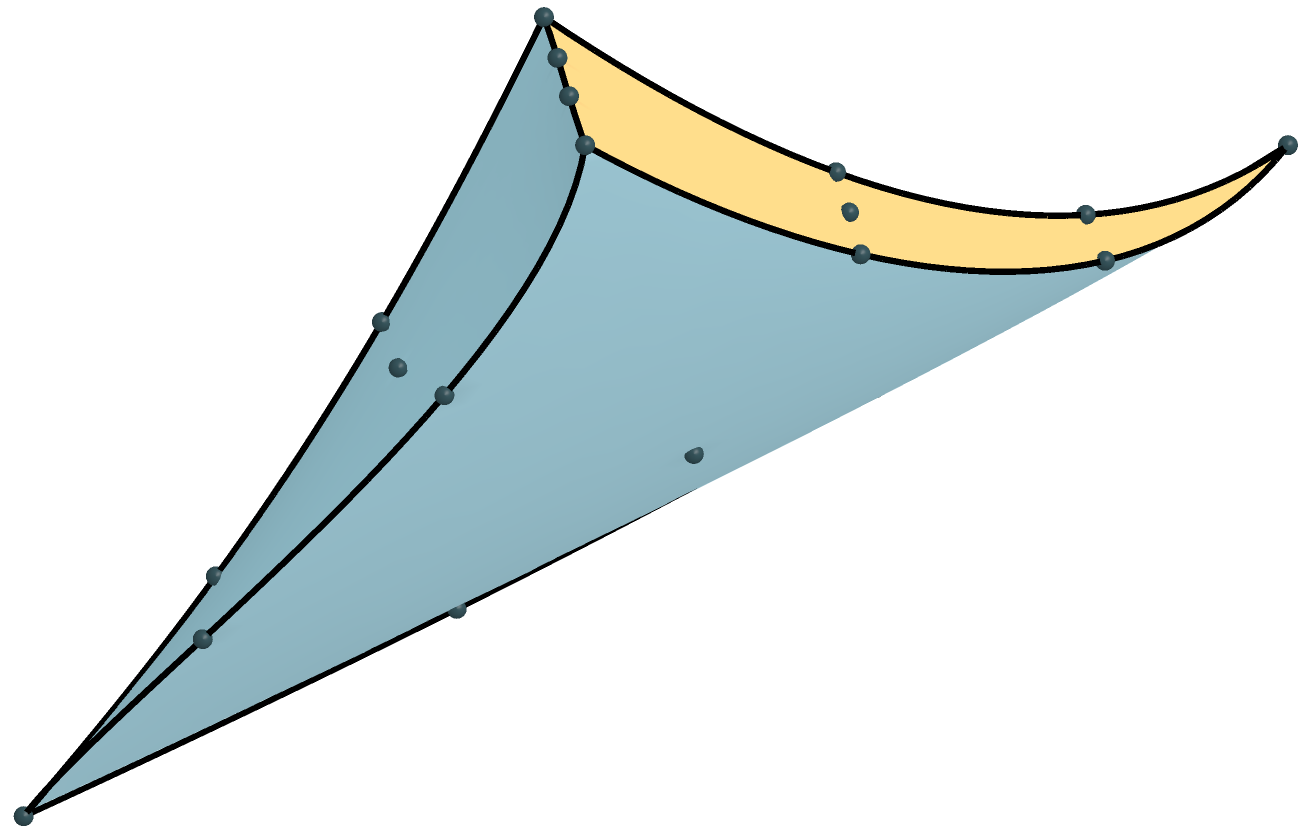}} \\
    \small Volume cutaway & \small After CAD projection & \small After optimization
  \end{tabular}
  \caption{Cubic tetrahedra in a helical gear. The ring marks the shaft
    fillet. The two enlarged views show the same 20-node tetrahedron
    at the same scale and orientation. Dots mark its interpolation nodes.
    The orange face lies on the CAD boundary. Projecting the nodes onto
    the fillet folds the element. After optimization its Jacobian
    determinant is positive throughout.}
  \label{fig:ho-gear}
\end{figure}

Figure~\ref{fig:ho-gear} illustrates both steps on a helical gear meshed
with $3\,845$ cubic tetrahedra. Moving the boundary nodes onto the CAD
surfaces inverts 14 tetrahedra at the shaft fillet. Gmsh's
\texttt{HighOrder} optimizer repairs them with the moving logarithmic
barrier~\cite{toulorge2013}, keeping the connectivity fixed. After
optimization, the Bernstein--B\'ezier bounds certify a positive Jacobian
determinant throughout every tetrahedron.

Finally, a direct construction that dispenses with the intermediate
straight-sided mesh was explored with Gabriel~\cite{gabriel2026}: geodesic
edges are traced on a closed surface and a polynomial triangle is fitted to
each patch they enclose. It remains a research prototype outside Gmsh~5.

\section{Tetrahedral meshing}
\label{sec:tetrahedral}

In 2009, our target for a ``fast'' mesh generator was one million
tetrahedra in under a minute on a personal computer~\cite{gmsh2009}.
In our unit-cube benchmark, Gmsh generated 1.1 million tetrahedra in
49~s on a 2.0~GHz MacBook Pro, with a further 36~s for mesh optimization.
With far more computing power at our disposal and larger problems to
simulate, we now aim to generate 100 million tetrahedra in under a minute.

Gmsh~5 meets that target with Parallel Delaunay (\texttt{pdel3d}), its new default
tetrahedral mesh generator and perhaps the most important change in this
release. On the six-volume example of Table~\ref{tab:t5}, Gmsh generated
125 million tetrahedra in 25.3~s on 16 threads of an AMD EPYC~9655,
including curve and surface meshing. On the jet nozzle shown in
Figure~\ref{fig:nozzle}, the volume phase took 201~s on
48 threads for a mesh of one billion tetrahedra (Table~\ref{tab:pdel3d}).

To measure the gains from changes to the software, we ran the 2009 and
current versions of Gmsh on the same Apple M2 Max (Section~\ref{sec:2009}).
On the large cube, the one-thread rate rose from 97\,000 tetrahedra per
second with Gmsh~2.4.2 to 746\,000 with Gmsh~5. On eight threads,
Parallel Delaunay reached 5.2 million tetrahedra per second, 54 times
the rate of the 2009 code.

Gmsh triangulates the surfaces before filling the volumes. Where two
volumes meet, each triangle on their common surface must become a face
of a tetrahedron on each side. The initial tetrahedra use the surface
vertices, but their faces can connect those vertices differently.
Parallel Delaunay tries to restore each missing triangle by rearranging
nearby tetrahedra, then by remeshing small cavities around those that
remain. Only if some triangles are still missing does it switch to a
method that fits the tetrahedra to the entire surface mesh.

\subsection{Tetrahedral meshing before Gmsh 5}
\label{sec:tets}

Gmsh's legacy Delaunay algorithm for tetrahedral meshing (``del3d'' in
what follows) uses a classical three-step scheme~\cite{frey2008,cheng2012}. It first
builds the Delaunay tetrahedrization of the surface nodes and then, as a
second step, recovers the missing surface triangles~\cite{george1991,weatherill1994}.
The third step is \emph{Delaunay refinement}, as described by
Shewchuk~\cite{shewchuk1998}. The mesher selects tetrahedra that exceed
the local target size, largest first. It inserts a new vertex at the
circumcentre of each selected tetrahedron and updates the surrounding mesh.
On the large cube in Table~\ref{tab:2009}, the 2009 implementation of
\texttt{del3d} generated 5.8 million tetrahedra per minute on one thread
of an Apple M2 Max.

HXT~\cite{marot2019} was added in 2018 as an alternative: a Delaunay kernel
designed for multi-core machines, in which the tetrahedra are stored in flat
arrays, the points are sorted along a space-filling curve, and each thread
inserts the points of a piece of the curve without locks. With its parallel
refinement and optimization~\cite{marot2020thesis} it generates meshes of $10^9$
tetrahedra on one machine. It does not support all the features of del3d,
which remained the default through Gmsh~4.

Parallel Delaunay meshing has a long history. Distributed-memory methods
decompose the domain and refine the subdomains concurrently, with
guarantees on the quality of the result~\cite{nave2004}; shared-memory
methods insert points concurrently in a single triangulation, protecting
the cavities with locks~\cite{kohout2005,batista2010,foteinos2014} or, as
in HXT, partitioning the mesh so that no lock is needed~\cite{marot2019}.
Blandford et al.\ showed how compact the data of a parallel
three-dimensional Delaunay triangulation can be~\cite{blandford2006}.

\subsection{The serial kernels, rewritten}
\label{sec:serial}

The legacy serial Delaunay volume mesher, ``del3d'', was described in our
2009 paper~\cite{gmsh2009} and remains available as
\texttt{Mesh.Algorithm3D = "del3d"}. In Gmsh~5 its refinement kernel and the
two-dimensional Delaunay and frontal-Delaunay kernels were rewritten on
flat arrays (\code{Mesh.FlatRefine2D} and \code{Mesh.FlatRefine3D}, on by
default). The rewritten kernels produce the same meshes, node for node and
element for element, as the object-based kernels they replace, which remain
available (option value 0): mesh-file checksums of the two were compared
during development on convex and non-convex volumes, models with shared or
embedded entities, and periodic and singular surfaces. Preserving the
insertion order allowed changes in running time to be traced to the data
structures. A third mode (\code{Mesh.FlatRefine2D = 2}) adds
floating-point shortcuts on planar faces, for isotropic metrics and in the
quality test of the smoothing, which give equivalent but not identical
meshes. Compared with Gmsh~4.15, the nodes are numbered differently,
since Gmsh~5 numbers the nodes created by the one- and two-dimensional
passes canonically (Section~\ref{sec:acceleration}), and the final
three-dimensional optimization gives different meshes (see below).

Three kinds of cost were removed.
\begin{enumerate}
\item \emph{Superlinear costs.} The elements to refine were kept in a
  balanced tree ordered by circumradius; a cavity of $k$ elements was
  reconnected in $O(k^2)$; in two dimensions, the swaps that follow the
  insertion of a point on the boundary searched a list at each step. Each of
  these was invisible at $10^5$ elements and dominant at $10^8$: meshing a
  square with 32\,000 nodes on its boundary took 184~s, almost all of it in
  these searches. The queue is now a binary heap in two dimensions and, in
  three, a sequence of buckets on the bits of the circumradius; both give the
  exact order of the tree. Cavities are reconnected in $O(k)$.
\item \emph{Recomputation.} The orientation and the circumsphere of an element
  are computed once and stored. The in-sphere test becomes the comparison of a
  distance to a stored radius, with a conservative bound on the rounding error
  below which the exact predicate~\cite{shewchuk1997} is called. The result is
  the same as that of the exact predicate in all cases.
\item \emph{Memory traffic.} Elements were objects allocated one at a time
  and linked by pointers. The new kernels store what the refinement reads in
  flat arrays (in three dimensions, one block of 64 bytes per tetrahedron:
  the circumsphere, the key of the queue and the four neighbours), and create
  the objects of the Gmsh data model only when the mesh is complete.
\end{enumerate}

\begin{table}
  \begin{center}
    \begin{tabular}{lrrr}
      \toprule
      & Gmsh 4.15 & Gmsh 5 & Ratio\\
      \midrule
      3D Delaunay, cube, $8.6\times 10^6$ tetrahedra & 108 s & 11.6 s & 9.3\\
      3D Delaunay, cube, $35\times 10^6$ tetrahedra & 593 s & 48.8 s & 12.1\\
      3D Delaunay, cube, $102\times 10^6$ tetrahedra & 2181 s & 151 s & 14.4\\
      \quad of which 3D phase & 2170 s & 149 s & 14.5\\
      3D Delaunay, torus, $28\times 10^6$ tetrahedra & 510 s & 67.9 s & 7.5\\
      2D frontal-Delaunay, square, $11.9\times 10^6$ triangles & 268 s & 26.5 s & 10.1\\
      2D Delaunay, square, $13.7\times 10^6$ triangles & 244 s & 32.2 s & 7.6\\
      2D, square with 32\,000 boundary nodes & 114 s & 1.89 s & 61\\
      Second-order nodes, $9.0\times 10^6$ tetrahedra & 131 s & 10.1 s & 13\\
      Reading a binary mesh file, $35\times 10^6$ tetrahedra & 3.08 s & 2.48 s & 1.2\\
      \bottomrule
    \end{tabular}
  \end{center}
  \caption{Serial benchmarks of Gmsh~4.15.2 and Gmsh~5 (tag
    \code{gmsh\_5\_0\_0\_rc1}) on one thread of an Apple M2 Max, one run each,
    with Release builds without graphics, OpenCASCADE or OpenMP and the same
    compiler. The 3D Delaunay rows compare del3d in both versions; the
    tetrahedron counts are those of Gmsh~5. Unless a single phase is specified,
    meshing times sum the 1D, 2D and, for volume meshes, 3D meshing phases,
    excluding final optimization. The second-order row times the generation
    of the second-order nodes only.
    The 2D rows give the same numbers of nodes and triangles in both versions. Inputs,
    commands and logs are in \code{supplementary/serial\_2d}.
    \label{tab:serial}}
\end{table}

Table~\ref{tab:serial} gives the result. The gain grows with the size of the
mesh, as expected when superlinear terms are removed: a factor 9.3 on the cube
at $8.6\times 10^6$ tetrahedra, 12.1 at $3.5\times 10^7$ and 14.4 at $10^8$,
where the peak memory also decreases from 34 to 30~GB. The final optimization of
the tetrahedra (edge and face swaps, node relocation) has been rewritten on
the same arrays; it gives meshes of the same quality, but not the same
meshes.

\subsection{Parallel acceleration of mesh generation}
\label{sec:acceleration}

Curves, then surfaces, are meshed in parallel, each by the serial algorithm:
once their boundaries are meshed they are independent. Since 2015 a dynamic
schedule hands them to the threads, largest first, which requires thread-safe
geometry, background meshes and size fields, including, in Gmsh~5, fields
defined by mathematical expressions. A failed surface (for instance with
boundary curves intersecting in the parameter plane) has its curve meshes
refined and is retried; after three parallel passes Gmsh continues on one
thread. Surfaces reparametrized together (Section~\ref{sec:geom}) are meshed
serially, at the end. Gmsh~5 numbers the nodes and elements of the one- and
two-dimensional passes and of the high-order pass entity by entity, so that
the numbering does not depend on the thread count; that of the volume meshes
of the parallel mesher does (Section~\ref{sec:pdel3d-results}).

The most expensive surface limits the speed-up. On a mechanical part with
133 surfaces and 356 curves, Gmsh generated $2.3\times10^6$ triangles in
18.0, 10.3, 5.4 and 4.8~s on 1, 2, 4 and 8 threads of an Apple M2 Max
(medians of three runs); the twelve meshes were identical.

For tetrahedra, the default in Gmsh~5 is Parallel Delaunay
(\texttt{Mesh.Algorithm3D = "pdel3d"}), whose threads insert points
concurrently into disjoint sets of tetrahedra. Its thread count is
\texttt{Mesh.MaxNumThreads3D} if positive, else \texttt{General.NumThreads}.
It re-implements the ideas of HXT~\cite{marot2019,marot2020thesis}: flat
arrays, a lock-free partition of the mesh, size-weighted candidate points,
the test of Equation~\eqref{eq:close} and the filters built on it, and the
growth of the insertion passes. It differs in the order of the filters,
which spares most evaluations of the size field, in its walks, in the local
boundary recovery, and in supporting the features of del3d: connected
volumes meshed together, embedded points, curves and surfaces, and
quadrangles joined by pyramids (Algorithm~\ref{alg:pdel3d}). Insertion,
volume classification, refinement and the main optimization passes are
parallel.

\begin{algorithm}
  \caption{The parallel mesher. $S$: surface mesh (triangles, and the lines
    and points embedded in the volumes); $h$: size field.
    \label{alg:pdel3d}}
  \begin{algorithmic}[1]
    \State perturb the coordinates of the nodes of $S$
    \State $T \gets$ \Call{Insert}{$\emptyset$, nodes of $S$}
    \Comment{Delaunay tetrahedrization, Algorithm~\ref{alg:insert}}
    \State \Call{Recover}{$T$, $S$}
    \Comment{local boundary recovery, Algorithm~\ref{alg:recover}}
    \State flag the facets and edges of $T$ that are in $S$ as constrained
    \State find connected components across unconstrained facets by
    parallel union--find and assign them to model volumes
    \State \Call{Refine}{$T$, $h$}
    \Comment{Algorithm~\ref{alg:refine}}
    \State \Call{Optimize}{$T$}
    \State restore the coordinates; hand the tetrahedra of each volume to the
    model
  \end{algorithmic}
\end{algorithm}

\paragraph{Data.} A tetrahedron is four 32-bit vertex indices, four 64-bit
neighbour references (the neighbour and the shared facet in it), 16 bits of
flags (constrained facets and edges, deletion) and a volume label stored
apart; a vertex is three coordinates, a size and its position on a
space-filling curve. \emph{Ghost} tetrahedra~\cite{cheng2012} close the
convex hull. The arrays grow by reallocation, which the operating system
does for large blocks by remapping pages: this alone lowered the peak memory
of a billion-tetrahedron development run from 185 to 116~GB.

\begin{figure}
  \begin{center}
    \begin{tabular}{@{}c@{\hspace{.012\textwidth}}c@{\hspace{.012\textwidth}}c@{}}
      \includegraphics[width=.32\textwidth]{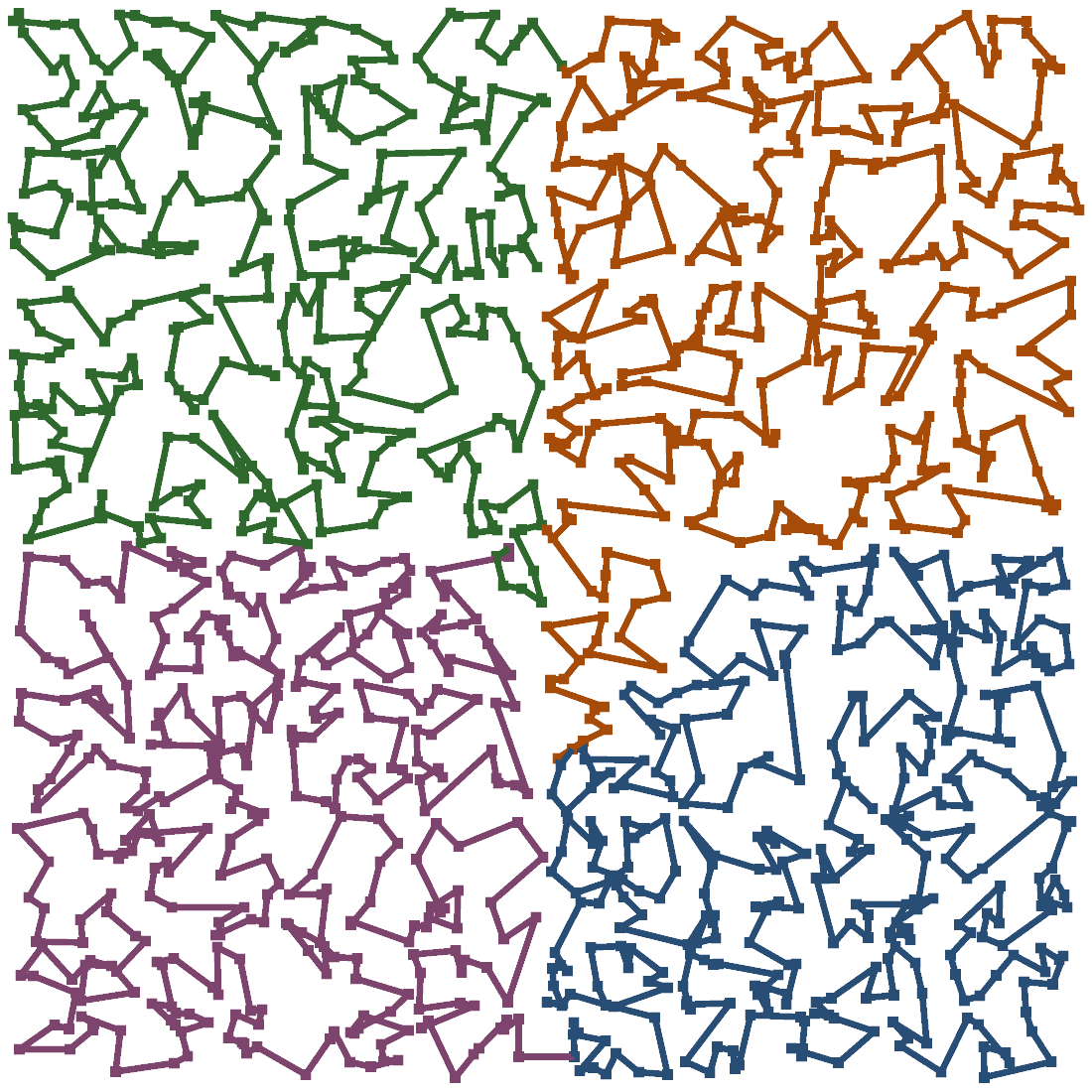} &
      \includegraphics[width=.32\textwidth]{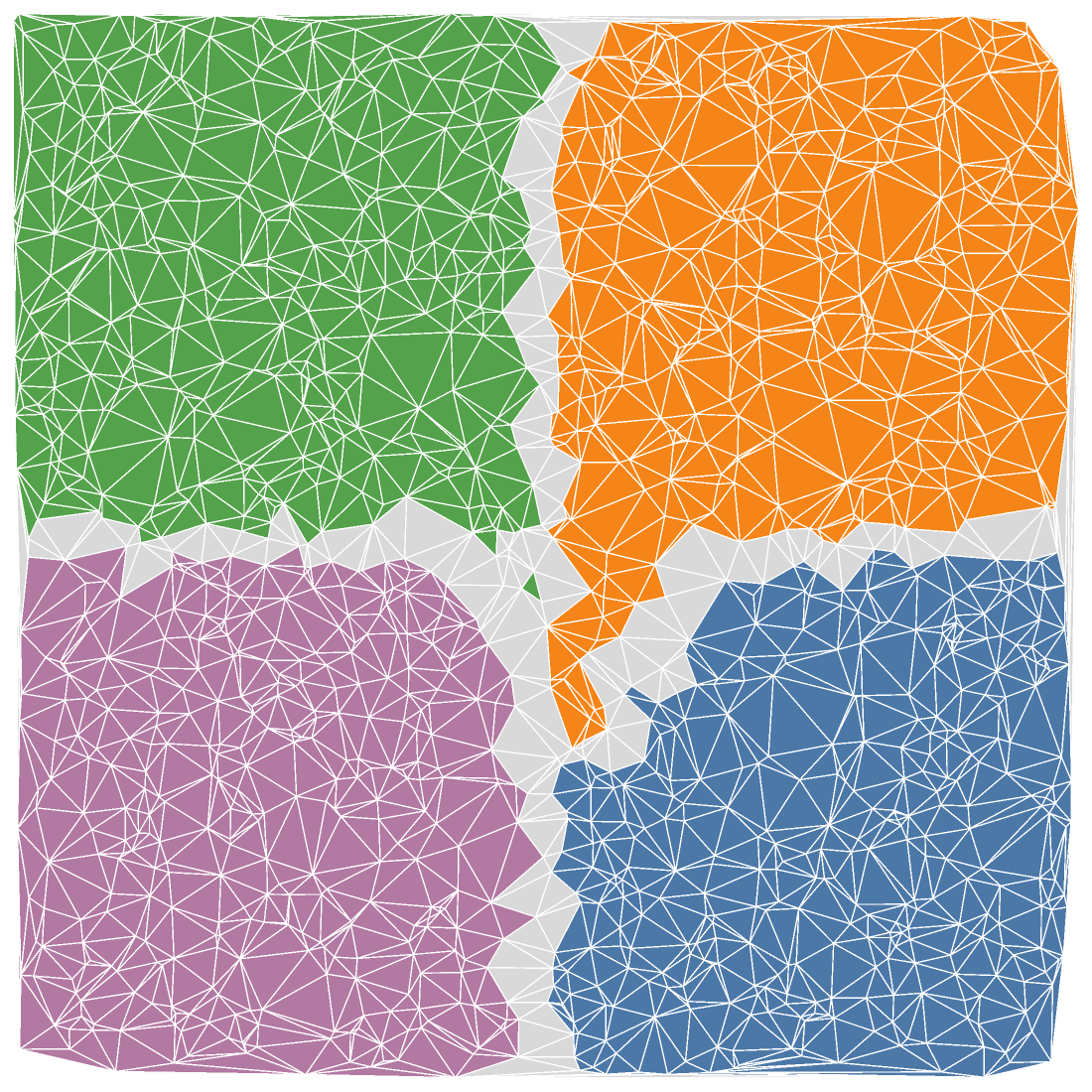} &
      \includegraphics[width=.32\textwidth]{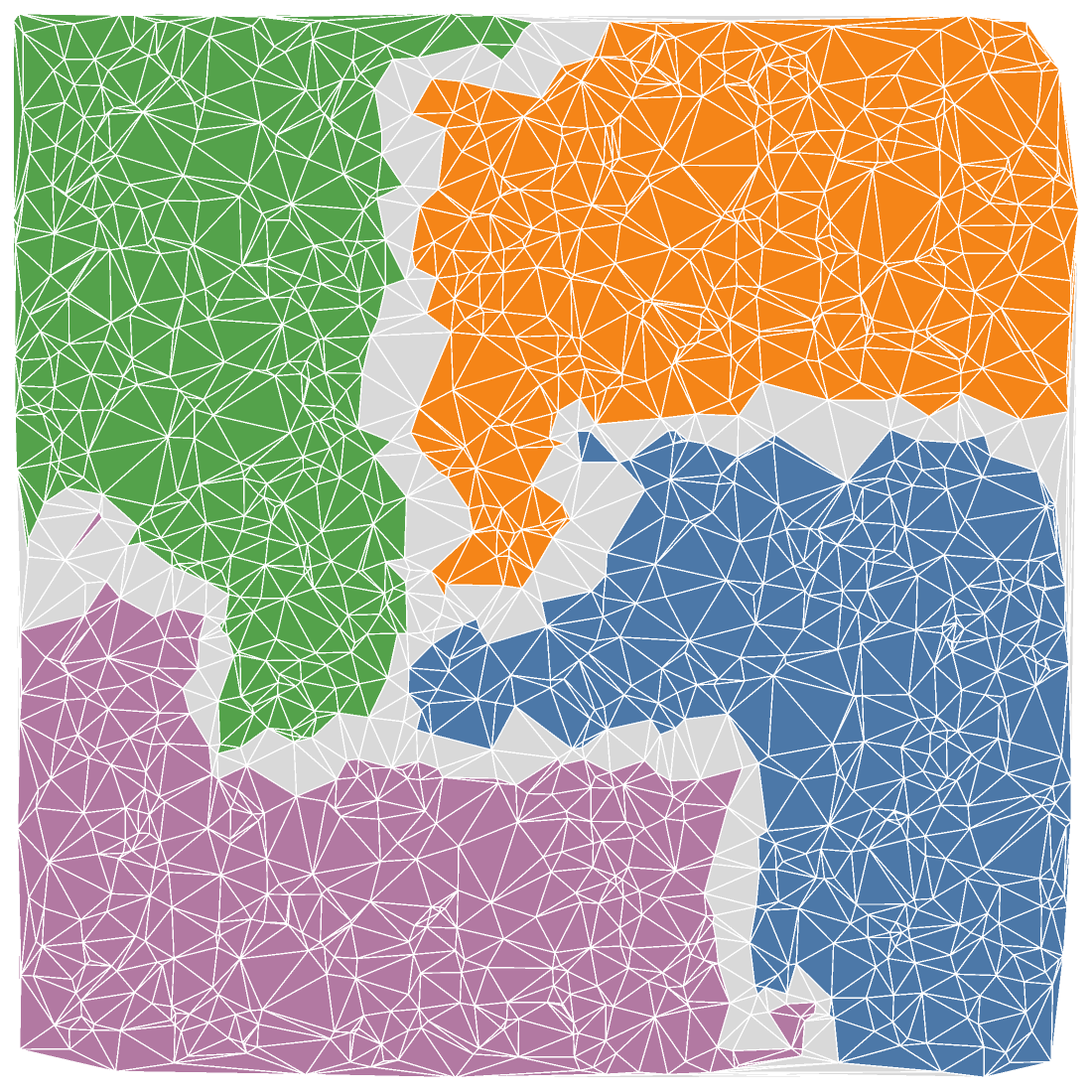} \\
      (a) & (b) & (c)
    \end{tabular}
  \end{center}
  \caption{The parallel scheme, illustrated in two dimensions with four
    threads. (a) The points, sorted along a Moore curve, are cut into four
    pieces. (b) A thread only touches the triangles whose three vertices are
    in its piece; the grey triangles are out of reach of all threads in this
    sweep, and a point whose cavity contains one of them is a conflict. (c)
    The next sweep moves the centre and the origin of the curve: other
    triangles are grey. \label{fig:partition}}
\end{figure}

\paragraph{Parallel insertion.} Algorithm~\ref{alg:insert} sorts the points
along a Moore curve, a closed Hilbert curve~\cite{sagan1994}, and cuts the
sequence into one piece per thread (Figure~\ref{fig:partition}a). Each
thread inserts its points by the Bowyer--Watson
algorithm~\cite{bowyer1981,watson1981} under one rule: \emph{a thread may
only touch a tetrahedron whose vertices all belong to its piece}. The
threads thus work on disjoint tetrahedra without locks
(Figure~\ref{fig:partition}b). A point whose walk or cavity leaves the piece
is a \emph{conflict}: its changes are undone and it waits for the next
\emph{sweep}, in which the centre and origin of the curve are moved at
random, so that the tetrahedra that straddled two pieces fall inside one
(Figure~\ref{fig:partition}c). When a sweep has too many conflicts the number
of threads is halved; on one thread there are none. Points are inserted in
passes about 7.5 times larger than the previous, a biased randomized
order~\cite{amenta2003}: nearly all are inserted in the last passes, when
tetrahedra are small compared with the pieces and conflicts are rare. In the
two-dimensional example of Figure~\ref{fig:partition}, 205 of the 2\,781
triangles (7.37\%) straddle pieces in the first partition and 261 (9.39\%) in
the shifted one.

\begin{algorithm}
  \caption{Parallel insertion of the points $P$ in the tetrahedrization
    $T$. \label{alg:insert}}
  \begin{algorithmic}[1]
    \Function{Insert}{$T$, $P$}
    \State shuffle $P$ and split it into passes $P_1, P_2, \dots$ of
    increasing size
    \For{each pass $P_i$}
    \State $n \gets$ number of threads; $R \gets P_i$
    \While{$R \neq \emptyset$}
    \State sort $P_i$ along the Moore curve $\mathcal{C}$; cut it into $n$
    pieces $\mathcal{C}_1,\dots,\mathcal{C}_n$
    \ForAll{threads $k$ \textbf{in parallel}}
    \For{$p \in R \cap \mathcal{C}_k$, in the order of the curve}
    \State $R \gets R \setminus \{p\}$ \textbf{unless}
    \Call{InsertPoint}{$T$, $p$, $\mathcal{C}_k$} is a conflict
    \EndFor
    \EndFor
    \State \textbf{if} too many conflicts \textbf{then}
    $n \gets \lceil n/2 \rceil$
    \State move the centre and the origin of $\mathcal{C}$ at random
    \EndWhile
    \EndFor
    \EndFunction
    \Statex
    \Function{InsertPoint}{$T$, $p$, $\mathcal{C}_k$}
    \State walk from the last tetrahedron created by the thread to the
    tetrahedron $\tau \ni p$ \label{l:walk}
    \State \textbf{if} $\tau$ is outside the volumes \textbf{or} a vertex
    of $\tau$ is too close to $p$ \textbf{then} \Return rejected
    \State $C \gets \{\tau\}$ \Comment{the cavity, grown breadth-first}
    \For{each facet $f$ of $C$, and the tetrahedron $\tau'$ behind it}
    \If{$f$ is not constrained \textbf{and} $p$ is in the circumsphere of
      $\tau'$}
    \State \textbf{if} a vertex of $\tau'$ is not in $\mathcal{C}_k$
    \textbf{then} \Return conflict \label{l:conflict}
    \State \textbf{if} a vertex of $\tau'$ is too close to $p$ \textbf{then}
    \Return rejected \label{l:close}
    \State $C \gets C \cup \{\tau'\}$
    \EndIf
    \EndFor
    \State add to $C$ the tetrahedra behind the facets of its boundary that
    do not see $p$, until there are none \label{l:grow}
    \State remove tetrahedra from $C$ until every constrained edge is kept and
    $C$ is star-shaped from $p$ \label{l:reshape}
    \State replace $C$ by the tetrahedra joining $p$ to the facets of its
    boundary
    \EndFunction
  \end{algorithmic}
\end{algorithm}

\textsc{InsertPoint} departs from the textbook algorithm~\cite{cheng2012} in
four places. The visibility walk~\cite{devillers2002} (line~\ref{l:walk})
switches to a straight walk after 256 steps, as it can cycle in a
non-Delaunay tetrahedrization. The cavity stops at the facets of the surface
mesh and at the first vertex too close to the point (line~\ref{l:close}).
After boundary recovery, a cavity can have boundary facets that the point
does not see: the tetrahedra behind them are added (line~\ref{l:grow}),
which keeps non-Delaunay tetrahedra from multiplying. Finally, tetrahedra
are given back until the cavity is star-shaped from the point and contains
no embedded edge (line~\ref{l:reshape}), as in~\cite{marot2020thesis}.

\paragraph{Refinement.} Algorithm~\ref{alg:refine} inserts points in rounds,
each one call to the kernel, in which every tetrahedron not yet processed
(all in the first round, then those created by the previous one) proposes
one candidate. With $\x_i$ its vertices, $h_i$ their sizes and
$\ell_{ij} = 2\,\|\x_i - \x_j\| / (h_i + h_j)$ the scaled edge lengths, the
candidate is $\vec{c} = \sum_i \lambda_i \x_i$, with size
$\sum_i \lambda_i h_i$, where $\lambda_i$ are the barycentric coordinates of
the circumcentre of the tetrahedron with edge lengths $\ell_{ij}$: the
circumcentre where the size is constant, moved towards the smaller sizes
where it varies. If $\vec{c}$ is outside the tetrahedron or too close to a
vertex, a point halfway between the centroid and the barycentre weighted by
the inverse facet areas of the scaled tetrahedron is tried instead.

A candidate is accepted if no vertex is \emph{too close} to it, two points
with sizes $h_a$ and $h_b$ being too close when
\begin{equation}
  \|\x_a - \x_b\| < \alpha\,
  \min\!\left(h_{\max},\max\!\left(h_{\min},\frac{h_a+h_b}{2}\right)\right),
  \label{eq:close}
\end{equation}
with $\alpha$ the global size factor (1 by default) and $h_{\min}$,
$h_{\max}$ the prescribed bounds; refinement stops when a round inserts no
point. The test is applied four times, from the cheapest to the most
expensive: against the vertices of the proposing tetrahedron, with the
interpolated size; against the last 16 candidates kept along the curve (HXT
checks only the last one); against the vertices of the tetrahedron reached by
the walk, which starts from the proposing one; and against each vertex of the
cavity (line~\ref{l:close} of Algorithm~\ref{alg:insert}). The size field,
user code that can dominate the cost, is only evaluated on the candidates
that pass the first test, whereas HXT evaluates it on all of them. On the
largest case below, $1.92\times 10^9$ candidates gave
$1.52\times 10^8$ points.

\begin{algorithm}
  \caption{Refinement. \label{alg:refine}}
  \begin{algorithmic}[1]
    \Function{Refine}{$T$, $h$}
    \State $N \gets$ the tetrahedra of $T$ that are in a volume
    \Repeat
    \ForAll{$\tau \in N$ \textbf{in parallel}}
    \State $\vec{c}_\tau \gets$ candidate of $\tau$, with the size
    interpolated from its vertices
    \State discard $\vec{c}_\tau$ if it is too close to a vertex of $\tau$
    \EndFor
    \State evaluate $h$ at the remaining candidates $P$, in parallel
    \State \Call{Insert}{$T$, $P$}, with the test~\eqref{eq:close}, the walk
    to $\vec{c}_\tau$ starting from $\tau$
    \State $N \gets$ the tetrahedra created by the insertion
    \Until{no point was inserted or the refinement limit was reached}
    \EndFunction
  \end{algorithmic}
\end{algorithm}

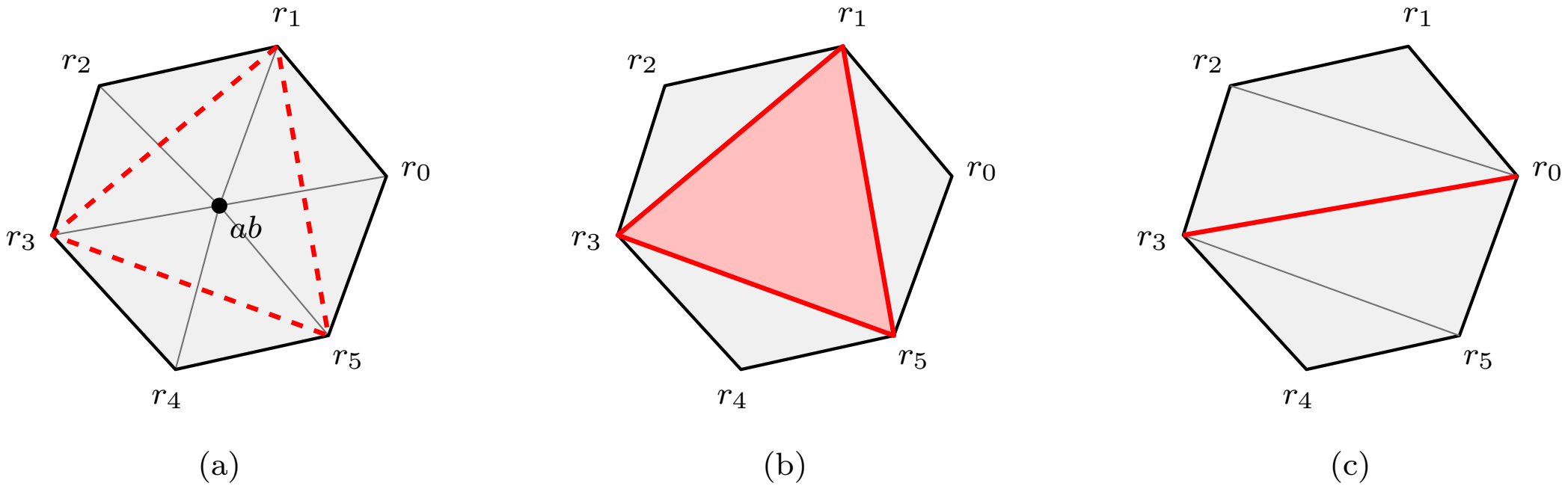
\begin{figure}
  \begin{center}
    \begin{tikzpicture}[scale=1.25, line join=round]
      \foreach \i/\a in {0/10,1/70,2/135,3/190,4/255,5/310}
        \coordinate (r\i) at (\a:1.2);
      \fill[black!6] (r0)--(r1)--(r2)--(r3)--(r4)--(r5)--cycle;
      \foreach \i in {0,...,5} \draw[black!55] (0,0)--(r\i);
      \draw[thick] (r0)--(r1)--(r2)--(r3)--(r4)--(r5)--cycle;
      \draw[red, very thick, dashed] (r1)--(r3)--(r5)--cycle;
      \fill (0,0) circle (1.6pt) node[below right=-1pt] {\footnotesize $ab$};
      \foreach \i/\a in {0/10,1/70,2/135,3/190,4/255,5/310}
        \node at (\a:1.42) {\footnotesize $r_\i$};
      \node at (0,-1.85) {\footnotesize (a)};
      \begin{scope}[xshift=4cm]
        \foreach \i/\a in {0/10,1/70,2/135,3/190,4/255,5/310}
          \coordinate (s\i) at (\a:1.2);
        \fill[black!6] (s0)--(s1)--(s2)--(s3)--(s4)--(s5)--cycle;
        \fill[red!25] (s1)--(s3)--(s5)--cycle;
        \draw[thick] (s0)--(s1)--(s2)--(s3)--(s4)--(s5)--cycle;
        \draw[red, very thick] (s1)--(s3)--(s5)--cycle;
        \foreach \i/\a in {0/10,1/70,2/135,3/190,4/255,5/310}
          \node at (\a:1.42) {\footnotesize $r_\i$};
        \node at (0,-1.85) {\footnotesize (b)};
      \end{scope}
      \begin{scope}[xshift=8cm]
        \foreach \i/\a in {0/10,1/70,2/135,3/190,4/255,5/310}
          \coordinate (t\i) at (\a:1.2);
        \fill[black!6] (t0)--(t1)--(t2)--(t3)--(t4)--(t5)--cycle;
        \draw[thick] (t0)--(t1)--(t2)--(t3)--(t4)--(t5)--cycle;
        \draw[black!55] (t0)--(t2) (t0)--(t3) (t3)--(t5);
        \draw[red, very thick] (t0)--(t3);
        \foreach \i/\a in {0/10,1/70,2/135,3/190,4/255,5/310}
          \node at (\a:1.42) {\footnotesize $r_\i$};
        \node at (0,-1.85) {\footnotesize (c)};
      \end{scope}
    \end{tikzpicture}
  \end{center}
  \caption{Edge removal, seen along the edge. (a) The ring of six tetrahedra
    around the edge $ab$, which crosses the missing triangle $r_1 r_3 r_5$.
    (b) The triangulation of the ring polygon that contains the triangle: its
    four triangles, joined to $a$ and to $b$, give eight tetrahedra, the edge
    $ab$ is gone and the triangle is in the mesh. (c) Recovery of a missing
    edge $r_0 r_3$: a triangulation that has it as a diagonal.
    \label{fig:ring}}
\end{figure}

\paragraph{Local boundary recovery.} The Delaunay tetrahedrization of the
surface nodes misses some surface triangles. Instead of recovering the whole
surface in a serial step~\cite{george1991,weatherill1994,tetgen}, which on
large models costs more than the parallel phases, pdel3d works on the few
missing elements (Algorithm~\ref{alg:recover}), by \emph{edge
removals}~\cite{freitag1997,klingner2007} (Figure~\ref{fig:ring}). The other
vertices $r_0,\dots,r_{n-1}$ of the ring of tetrahedra around an edge $ab$
form a closed polygon, and any triangulation of it, joined to $a$ and $b$,
tetrahedrizes the ring without $ab$; one that has a missing edge as a
diagonal, or contains a missing triangle, recovers it. We take the one whose
worst tetrahedron is the best, by dynamic programming~\cite{klincsek1980}:
with $q(i,k,j)$ the
smaller of the qualities of the two tetrahedra on the triangle $r_i r_k r_j$
($-\infty$ if one is inverted), the best worst quality $Q(i,j)$ of the
sub-polygon $r_i,\dots,r_j$ obeys
\begin{equation}
  Q(i,j) = \max_{i<k<j}\, \min\bigl( Q(i,k),\; Q(k,j),\; q(i,k,j) \bigr),
  \qquad Q(i,i+1) = +\infty ,
\end{equation}
in $O(n^3)$ operations, the required diagonal or triangle being imposed by
restricting $k$. A removal is rejected if no triangulation has positive
tetrahedra filling the ring, or if $ab$ is in the surface mesh.

\begin{algorithm}
  \caption{Local boundary recovery. \label{alg:recover}}
  \begin{algorithmic}[1]
    \Function{Recover}{$T$, $S$}
    \State $M \gets$ the edges and triangles of $S$ that are not in $T$
    \State \textbf{if} at least half the triangles of $S$ are missing
    \textbf{then} go to stage 3
    \Repeat \Comment{stage 1: edge removals}
    \For{each edge $xy \in M$}
    \State remove an edge whose ring polygon has $x$ and $y$ as vertices;
    \State if there is none, first remove edges of the facets crossed by the
    segment $xy$
    \EndFor
    \For{each triangle $xyz \in M$ whose edges are in $T$}
    \State remove an edge whose ring polygon has $x$, $y$ and $z$ as
    vertices;
    \State if there is none, first remove edges that pierce the triangle
    \EndFor
    \Until{$M = \emptyset$ or nothing was recovered}
    \If{$M \neq \emptyset$} \Comment{stage 2: small cavities}
    \State group the tetrahedra crossed by the elements of $M$, with two
    layers around them, into cavities
    \For{each cavity}
    \State recover the elements of $M$ in it as a constrained
    tetrahedrization of a polyhedron~\cite{tetgen}
    \State check that all are present; stitch the result back
    \EndFor
    \EndIf
    \State \textbf{if} an element is still missing \textbf{then} recover the
    whole surface, as in del3d \Comment{stage 3}
    \EndFunction
  \end{algorithmic}
\end{algorithm}

Edge removals recover most missing elements without adding points. The rest,
typically among many coplanar points, is grouped into small cavities, each
handed to TetGen's recovery~\cite{tetgen} with its boundary facets as
constraints, so that Steiner points, if any, stay inside. Failing that, the
whole surface is recovered as in del3d. On the billion-tetrahedron case
below, 1\,058 of the 26\,958\,852 surface
triangles were missing, and edge removals recovered 1\,042 of them.

\paragraph{Optimization.} Slivers and other bad tetrahedra~\cite{cheng2000}
are improved with the operations and the parallel scheme
of~\cite{marot2020thesis}: sorted along the curve and shared between the
threads, each is submitted to edge removal, then node
relocation~\cite{freitag1997}, then, if still bad, a bounded reconnection of
a small polyhedron around it~\cite{liu2009}. Nearly flat tetrahedra that
remain are split by a Steiner point in the ring of an unconstrained edge,
kept only if all the new tetrahedra have a normalized radius ratio
$3r_{\rm in}/r_{\rm circ}$ above $10^{-3}$, and a last cycle of these
operations follows.

\paragraph{Robustness and reproducibility.}
\label{sec:pdel3d-results} The predicates are Shewchuk's~\cite{shewchuk1997}
behind static filters, with a symbolic perturbation for cospherical
points~\cite{edelsbrunner1990,devillers2011}. Since coplanar and cospherical
points abound on CAD surfaces, the coordinates are also perturbed by about
$10^{-12}$ times the largest coordinate during meshing, and restored at the
end: without this, initial insertion was 3 to 5 times slower on some
development benchmarks, and boundary recovery up to 8 times. On one thread
the mesh is reproducible; on several, the partition and the order of nearby
candidates can change the connectivity.

\begin{figure}
  \begin{center}
    \includegraphics[width=\textwidth]{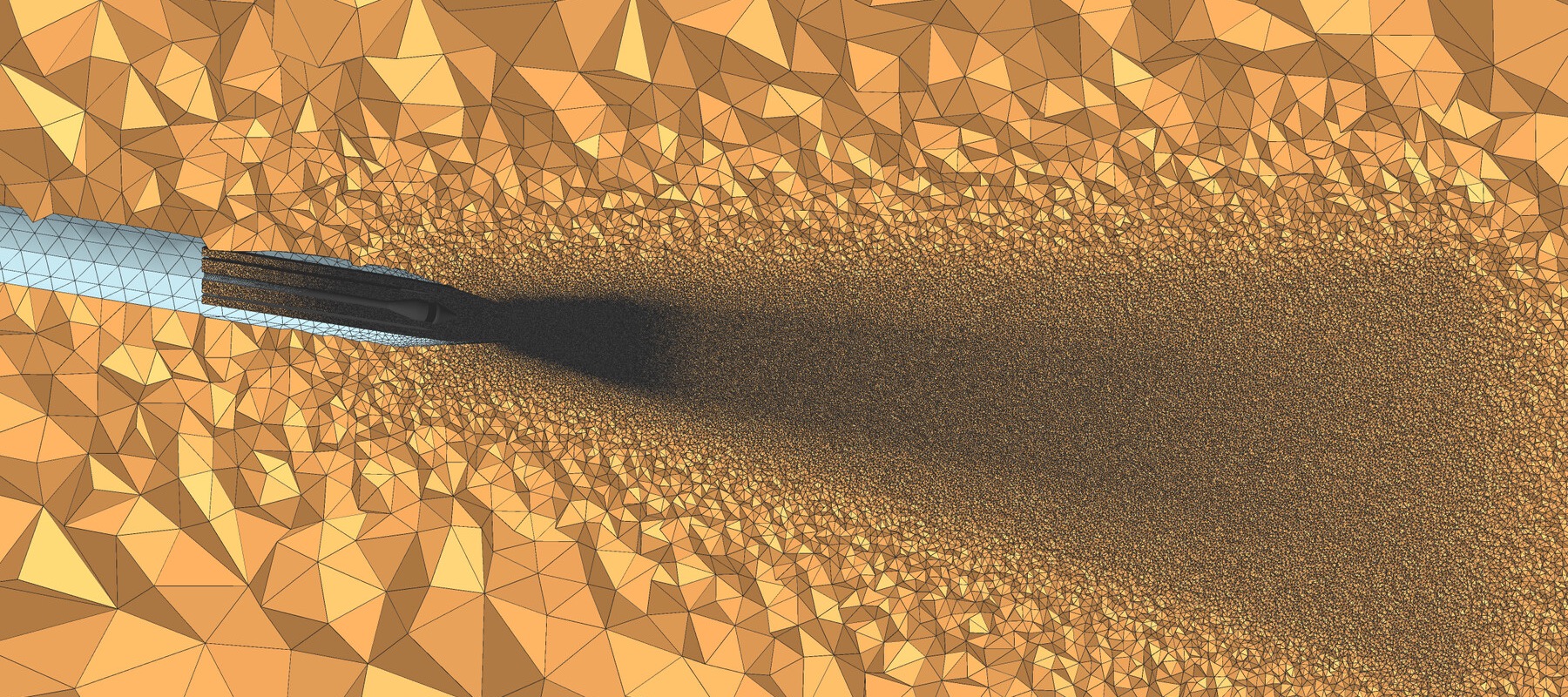}\\[.3em]
    \includegraphics[width=0.495\textwidth]{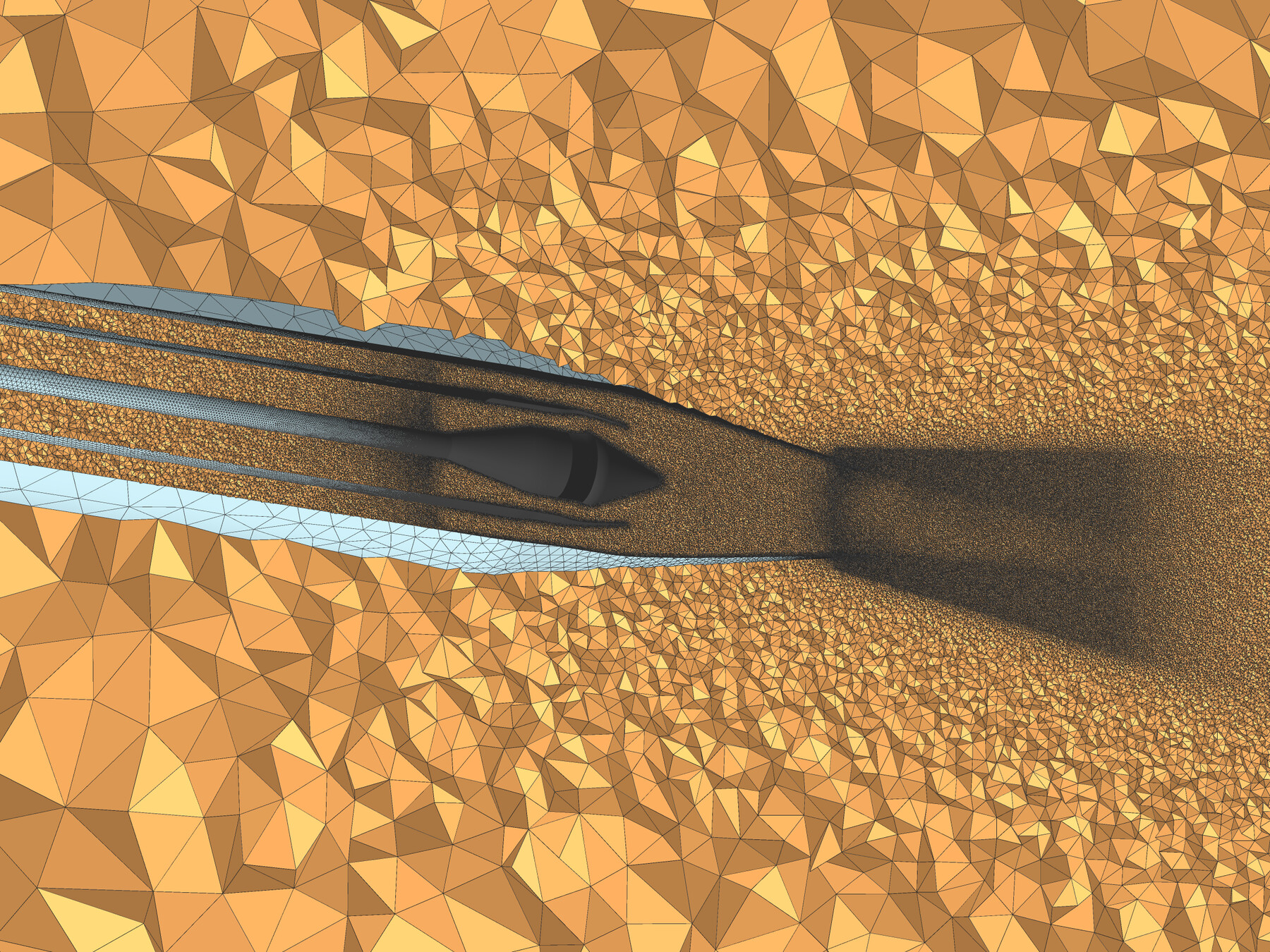}\hfill
    \includegraphics[width=0.495\textwidth]{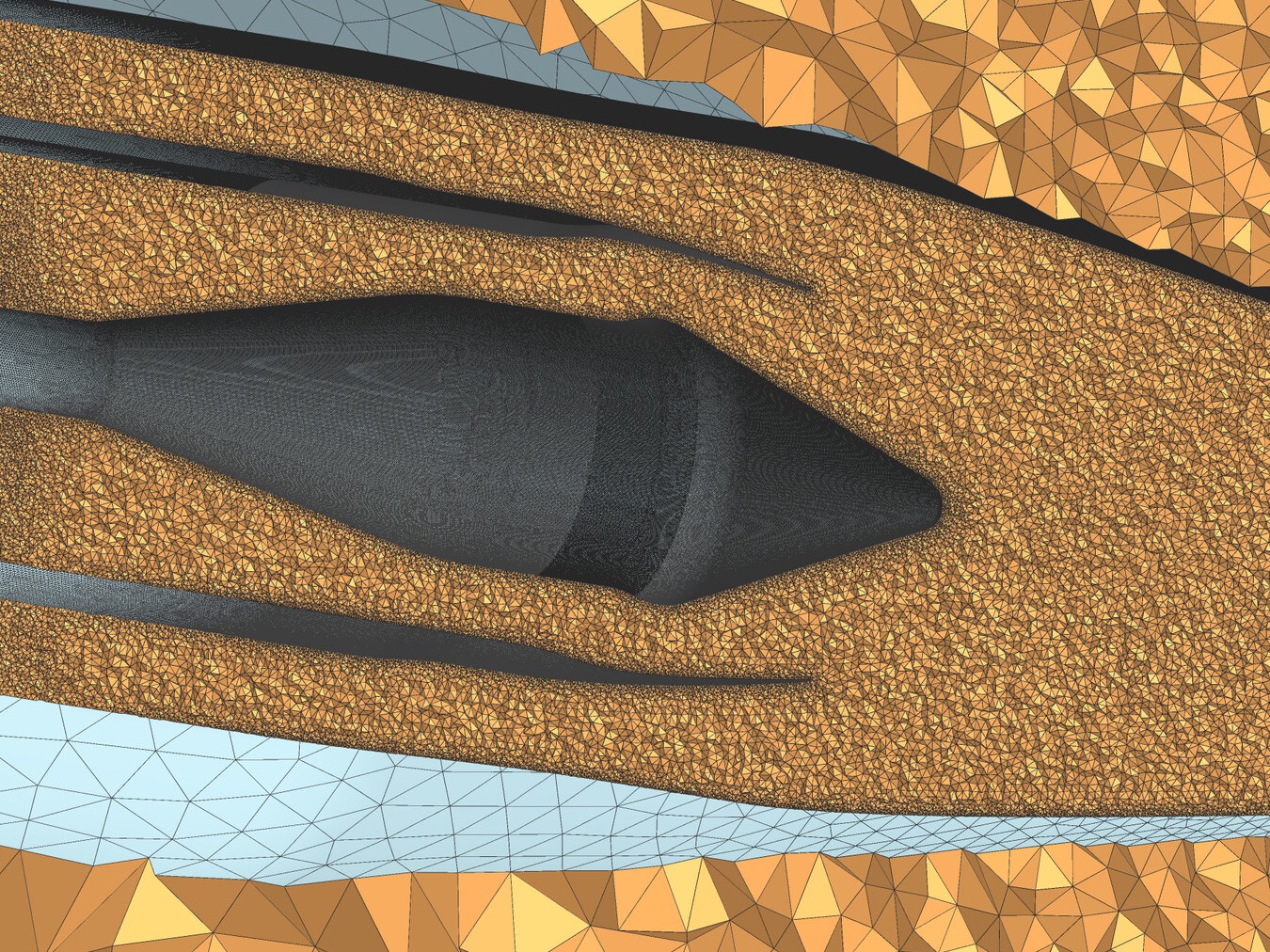}
  \end{center}
  \caption{Jet nozzle used in the development benchmark of
    Table~\ref{tab:pdel3d}: cut through the mesh of 100 million
    tetrahedra (orange), with the triangles of the boundaries in blue.
    Top: the refined jet plume. Bottom: close-ups of the nozzle and of
    its centre plug. The log of the campaign is in
    \code{supplementary/tetrahedral\_benchmarks/nozzle}; the geometry is
    not distributed.
    \label{fig:nozzle}}
\end{figure}

\begin{figure}
  \begin{center}
    \begin{tikzpicture}
      \begin{axis}[width=0.48\textwidth, height=5.2cm, xlabel={Threads},
        ylabel={Wall time (s)}, ymode=log, xmode=log,
        xtick={1,2,4,8}, xticklabels={1,2,4,8},
        ytick={5,10,20,50}, yticklabels={5,10,20,50},
        legend pos=north east, legend style={font=\footnotesize}, grid=major]
        \addplot coordinates {(1,22.90) (2,13.18) (4,7.55) (6,5.85) (8,4.87)};
        \addplot coordinates {(1,71.49) (2,46.69) (4,28.10) (6,22.23) (8,22.87)};
        \legend{pdel3d, HXT}
      \end{axis}
    \end{tikzpicture}
    \begin{tikzpicture}
      \begin{axis}[width=0.48\textwidth, height=5.2cm, xlabel={Tetrahedra},
        ylabel={$10^6$ tetrahedra per second}, xmode=log, ymin=0, ymax=6,
        legend pos=north west, legend style={font=\footnotesize}, grid=major]
        \addplot coordinates {(9997281,3.07) (101003752,3.87) (1007033248,5.02)};
        \addplot coordinates {(9925980,0.72) (99875616,0.69) (997827063,1.42)};
        \legend{pdel3d, HXT}
      \end{axis}
    \end{tikzpicture}
  \end{center}
  \caption{Left: strong scaling of the three-dimensional phase, $10^7$
    tetrahedra, on the 8 performance cores of an Apple M2 Max, medians of
    three runs. Right:
    throughput of the three-dimensional phase against the size of the mesh,
    48 threads, AMD EPYC 9655, jet nozzle of Table~\ref{tab:pdel3d}.
    \label{fig:scaling}}
\end{figure}
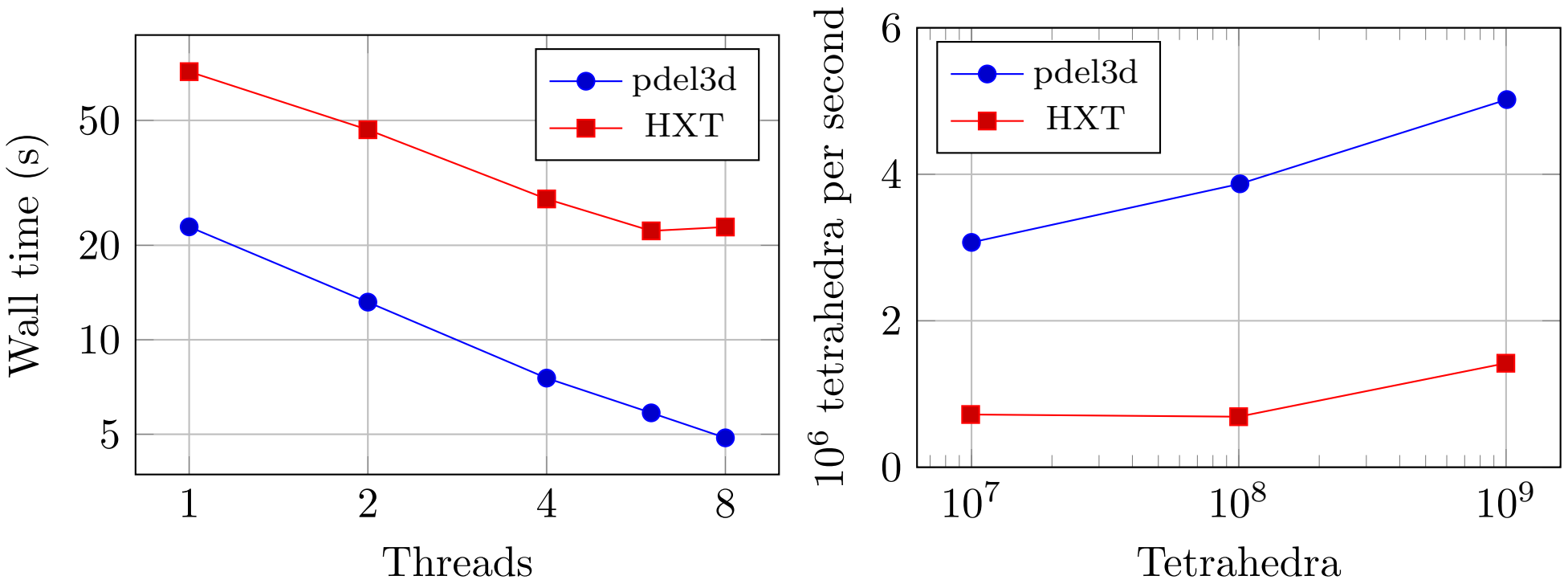

\paragraph{Results.} Table~\ref{tab:pdel3d} gives the times for the flow
domain around a dual-stream jet nozzle (Figure~\ref{fig:nozzle}) at three
mesh sizes, on 48 threads. The largest mesh had 1\,007\,033\,248
tetrahedra, with minimum and mean normalized radius ratios of
0.139 and 0.774. HXT's wall time
varies by up to a factor of two from run to run: nine runs at $10^8$
tetrahedra took between 97 and 209~s, at about 1250~s of CPU time, against
29.9 to 31.4~s for pdel3d. On one thread pdel3d takes 24.9~s at $10^7$
tetrahedra and 232~s at $10^8$, 7.7 times more than on 48 threads and 9.0
times more than on 64, beyond which more threads do not help. On a laptop
(Figure~\ref{fig:scaling}), the speed-up is 4.7 on 8 cores, and the serial
run is 3.1 times faster than HXT's.

\begin{table}
  \begin{center}
    \begin{tabular}{rrrrrrr}
      \toprule
      Tetrahedra & 1D and 2D & Delaunay & Refinement & Optimization &
      \textbf{3D total} & HXT \\
      \midrule
      $10.0\times 10^6$ & 0.8 s & 1.2 s & 1.7 s & 0.1 s & \textbf{3.3 s} & 13.8 s\\
      $101\times 10^6$ & 3.8 s & 5.3 s & 16.8 s & 1.0 s & \textbf{26.1 s} & 144.5 s\\
      $1007\times 10^6$ & 18.5 s & 29.6 s & 129.6 s & 9.0 s & \textbf{200.6 s} & 704.2 s\\
      \bottomrule
    \end{tabular}
  \end{center}
  \caption{Measurements on a jet nozzle with 48 threads of an exclusive
    compute node with two AMD EPYC 9655 ($2\times 96$ cores, eight NUMA
    domains), threads bound close to cores (\code{OMP\_PROC\_BIND=close},
    \code{OMP\_PLACES=cores}), for the size factors 3.5, 1.6 and 0.738
    (GCC~14.3, OpenCASCADE~8.0.1). The
    tetrahedron counts are those of pdel3d.
    ``Delaunay'' includes tetrahedrization of the surface nodes and
    boundary recovery. The 3D total includes transfer to the Gmsh data
    model. The last column gives HXT's 3D time on the same node; at the
    finest size, the faster of two runs (the other took 1088~s).
    \label{tab:pdel3d}}
\end{table}

\paragraph{A reproducible multi-volume case.} The public tutorial
\code{t5.geo} meshes five spherical inclusions and the surrounding solid as
one connected component (Table~\ref{tab:t5}), on the same node. At a size
factor of 0.1, the three one-thread runs produced the same 11\,507\,645
tetrahedra, and the sixteen-thread runs between 11\,423\,513 and
11\,445\,570. Unbound threads were as fast (2.03 against 2.05~s at 0.1), but
threads spread over the two processors slower (2.78~s). At the finest
resolution the volume phase took 172.6~s, after
21.0~s for the curves and surfaces, for 1\,036\,881\,005 tetrahedra with
minimum and mean radius ratios of 0.150 and 0.776.

\begin{table}
  \centering
  \begin{tabular}{@{}rrrr@{}}
    \toprule
    Size factor & Threads & Tetrahedra ($10^6$) & 3D (s) \\
    \midrule
    0.1   &  1 &  11.508 & 10.63 \\
    0.1   &  2 &  11.526 &  6.72 \\
    0.1   &  4 &  11.512 &  4.22 \\
    0.1   &  8 &  11.518 &  2.84 \\
    0.1   & 16 &  11.432 &  2.05 \\
    0.045 & 16 & 124.687 & 20.39 \\
    0.022 & 16 & 1036.881 & 172.56 \\
    \bottomrule
  \end{tabular}
  \caption{Public tutorial 5: tetrahedron counts and 3D wall times. Values
    on one and sixteen threads at size factor 0.1 are medians of three
    runs. The other rows were measured once.
    \label{tab:t5}}
\end{table}

\paragraph{Limits and fallback.} Local recovery is skipped when at least half
the surface triangles are missing, as across gaps thinner than the surface
elements; the global recovery then supplies the initial mesh. If pdel3d meets
an unsupported configuration, such as an interface of quadrangles that would
need pyramids on both sides, or fails on a group of volumes, Gmsh warns and
meshes that group with del3d. Refinement stops after 42 rounds, or after the
round that reaches \texttt{Mesh.MaxIterDelaunay3D} inserted vertices if that
option is positive.

\section{Polytopes, hexahedra and mesh topology}
\label{sec:polytopes-hex-topology}

\subsection{Polygons and polyhedra}
\label{sec:polytopes}

Gmsh~5 supports elements with any number of faces. A polygon is the ordered list
of its boundary nodes; a polyhedron is the list of its faces, each a list of
nodes. Both may also carry a decomposition into simplices, and this
decomposition, when given, \emph{is} the geometry of the element: integration,
interpolation, point location, cuts and iso-surfaces go through the
sub-simplices, with first-order functions on each. A polyhedron with non-planar
faces is thereby defined without ambiguity. When no decomposition is given one
is computed (by ear clipping~\cite{meisters1975} for a polygon; by a fan for a
polyhedron, which must then be star-shaped with respect to its first node).
Polytopes have their own section in the mesh file format
(Section~\ref{sec:msh}), with offsets that allow random and parallel access, and
are created and queried through the programming interface.

\begin{figure}
  \centering
  \includegraphics[width=.495\linewidth]{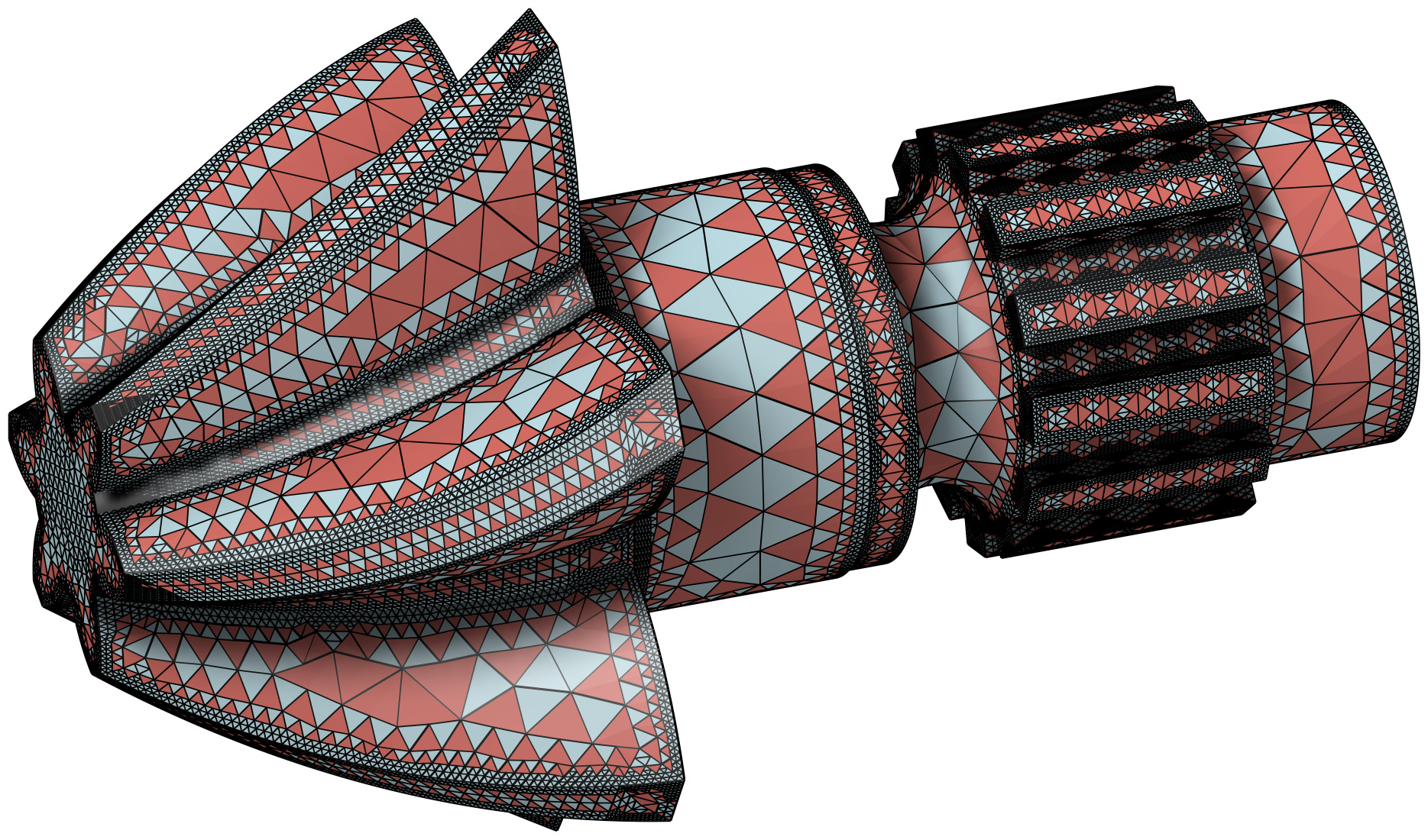}
  \hfill
  \includegraphics[width=.495\linewidth]{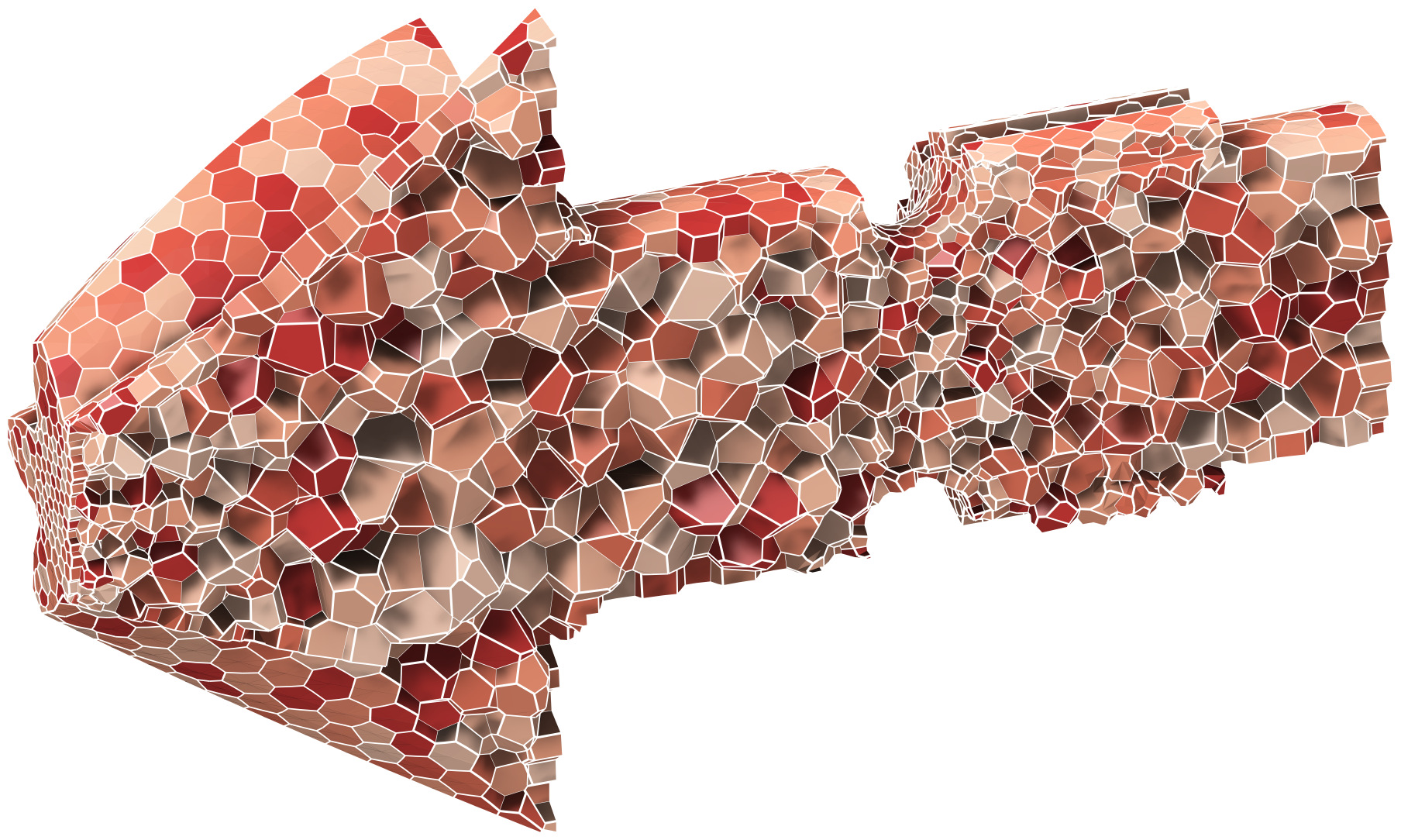}\\[1.5ex]
  \includegraphics[width=.5\linewidth]{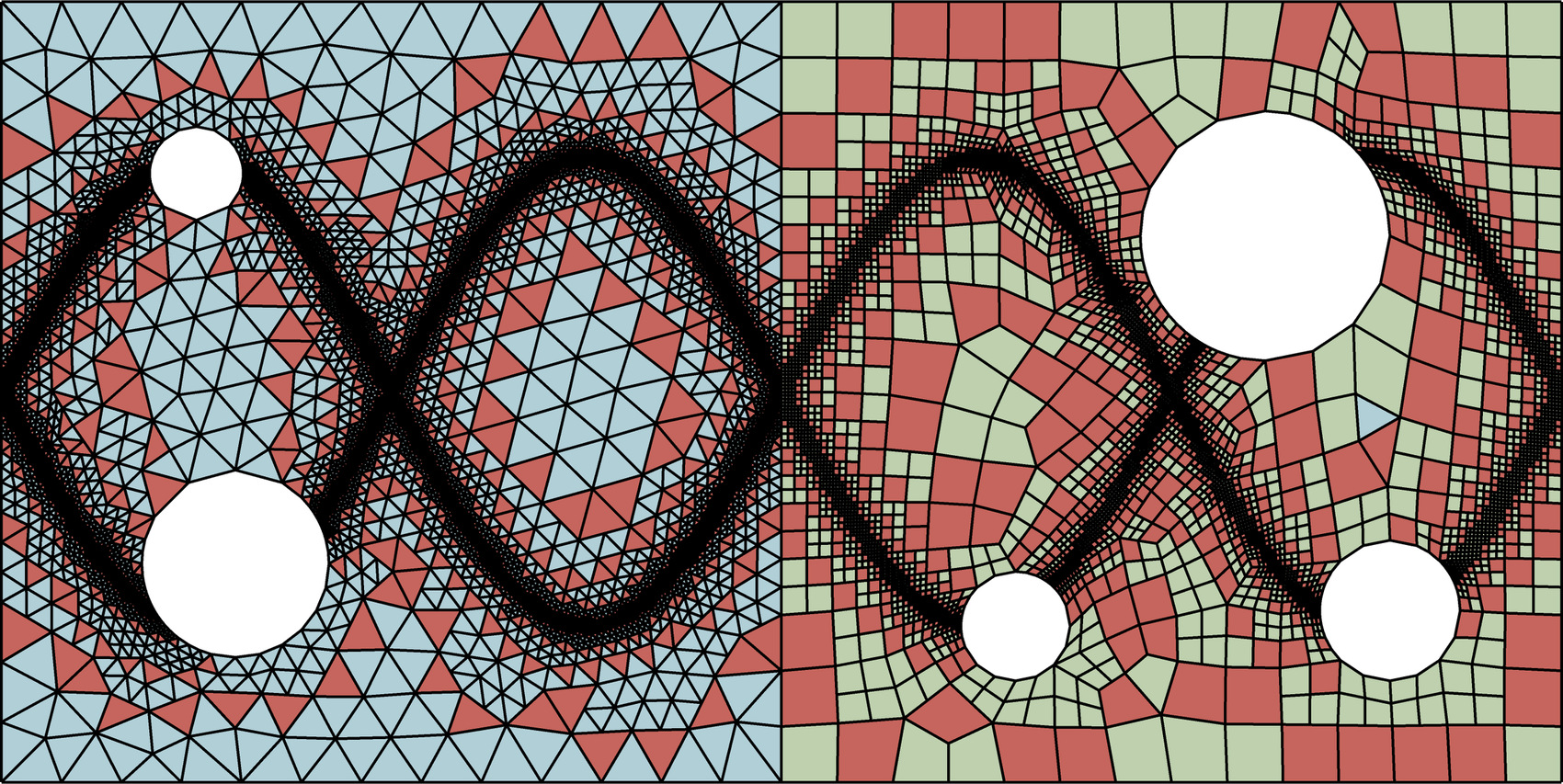}
  \caption{Polytopal meshes. Top left, the 3\,246 triangles of a uniform
    surface mesh of the helical gear of Figure~\ref{fig:ho-gear} are
    refined up to three times towards the edges of the model, with the new
    nodes on the CAD surfaces: 80\,202 triangles (pale blue) and the 8\,364
    polygons (brick red) that connect different refinement levels. Top right,
    a cut through the 4\,527 polyhedra of the Voronoi dual of a Delaunay
    mesh of 19\,175 tetrahedra of the same gear, left unoptimized, in
    shades of red; the cells are cut by the surfaces of the model. Bottom, a plate meshed with 541
    triangles (pale blue) and 208 quadrilaterals (sage green) is refined up to four
    times along two waves given by a size field: 10\,145 triangles, 4\,406
    quadrilaterals and 2\,338 polygons (brick red).
    \label{fig:polytopes}}
\end{figure}

Two algorithms produce such meshes. The first takes the dual of a
first-order mesh. A dual cell surrounds each primal node, with faces
formed from element, face and edge centres. In a surface mesh, model curves
cut the dual cells. In a volume mesh, model surfaces cut them. This preserves
interfaces, including embedded entities of codimension one and periodic
seams, and can give several cells incident on the same primal node. A
circumcentric option gives Voronoi cells in suitable Delaunay regions.
The algorithm substitutes a local centre when a circumcentre would invert
a simplex in the dual subdivision. The second refines a
mesh \emph{non-conformally}: the elements larger than a size field are
subdivided regularly, level by level, under the constraint that two elements
sharing an edge differ by at most a prescribed number of levels; an element
with hanging nodes on its boundary becomes a polygon or a polyhedron, and no
transition element is needed (Figure~\ref{fig:polytopes}). The new nodes are
placed on the geometry. Both are distributed as plugins (\code{DualMesh}
and \code{NonConformalRefinement}).

\subsection{Automatic extrusion of swept volumes}
\label{sec:autoextrude}

Gmsh has two kinds of structured meshes: \emph{transfinite} meshes, which
interpolate between the three or four sides of a surface or the five or six
faces of a volume, and \emph{extruded} meshes, made of layers of prisms or
hexahedra. Both are constraints given by the user, entity by entity, and the
unstructured algorithms mesh the rest; the three-dimensional ones connect
tetrahedra to the quadrilateral faces of a structured volume with
pyramids. Three additions reduce the work of giving the constraints.
Transfinite constraints can be set automatically on the four-sided surfaces and
the six-sided volumes of a model (\code{setTransfiniteAutomatic},
\code{Transfinite \{...\};}).  Extruded meshes, previously limited to
geometries built by extrusion in Gmsh itself, with the layers prescribed at
construction, are now also available for the pipes and the offsets of surfaces
along their normal built with OpenCASCADE. And swept volumes are recognized
without any construction history. A part imported from a CAD system carries no
such history. Yet many mechanical parts, or the pieces they are made of, are
sweeps of one of their faces: plates, profiles, rings, sheet metal. Gmsh~5
recognizes these volumes from the boundary representation alone and meshes them
in layers, whatever the motion: a translation, a rotation, a sweep along a
curved path or through the thickness of a curved wall. The classical sweeping
tools ask the user for the source and the target of each
volume~\cite{staten1999,white2004,roca2010}; here both are found by the mesher,
for all the volumes of a model at once (\code{Extrude \{ Volume\{:\}; Recombine;
  \}} in a script, \code{setExtrudedAutomatic} in the programming interface, or
\code{-autoextrude} on the command line).

\paragraph{Recognition.} The test is topological. A volume is a sweep from
a face $s$, the source, to a face $t$, the target, if each vertex of $s$
starts a chain of curves of the volume that ends at a vertex of $t$, a
\emph{link}, and if each remaining face is \emph{lateral}: it has four
sides, a chain of curves of the source, a chain of curves of the target
and two links (or one link used twice, when the face closes on itself). No
comparison of the shapes of $s$ and $t$ is made. Two features of real CAD
files are accepted. Links can go through intermediate vertices, where
curves cut the lateral faces into sections of the sweep; the layers are
then cut at these \emph{stations}. And a side of a lateral face can have
more curves on the target than on the source, as when a circle is split on
one face only, provided the additional vertices face each other at the
same fraction of the length of the side.

\paragraph{Sweep law.} The source is meshed by any surface mesher. Its
nodes are then carried to the target by a law
$\x(\vec{\xi}, b)$, $b \in [0,1]$, built from the geometry. A vertex
follows its link, by arc length. A node of a curve of the source follows,
on the lateral face, a transfinite interpolation between the four sides in
the parameter plane of the face: it stays on the CAD surface, and its path
depends on that face only, so that two volumes sharing a lateral face
agree on its mesh. For the nodes inside the source we follow the
least-squares approach of~\cite{roca2010}: at each layer, an affine map is
fitted to the displacement of the nodes of the boundary of the source, and
the residuals of the fit are interpolated inside with inverse-distance
weights. For a translation or a rotation the affine map is exact. On the
last layer the nodes are projected on the target. The number of layers
follows from the mesh size field along the links, unless it is prescribed.

\paragraph{Several volumes.} A volume can often be swept in several ways (a
block in three), and the choices made for neighbouring volumes must agree:
a face meshed freely as the source of one volume cannot be the structured
lateral face of the next, and a face cannot be the copy of two others. The
sweeps are chosen one at a time: first those that agree with the most
neighbours already chosen, then those of the volumes with the fewest
possibilities left, then those with the fewest stations and the shortest
links. As the first choice can lock neighbours out, the selection is run
again from other first choices, and the one sweeping the most volumes is
kept. Two situations that would otherwise leave volumes aside are handled.
Sweeps in different directions can share a face when both give it the same
structured mesh, their numbers of layers being then tied. And a ring cut in
pieces swept round its axis forms a cycle of copies, which is closed by
making the last target keep the mesh of the first source. A volume that is
not a sweep is left to the unstructured meshers, and conforms to its
neighbours. The swept volumes are made of hexahedra when their sources are
meshed with quadrilaterals only (Section~\ref{sec:quad}), and of prisms
otherwise.

\begin{figure}[htbp]
  \centering
  \begin{minipage}[c]{.60\linewidth}
    \centering
    \includegraphics[width=\linewidth]{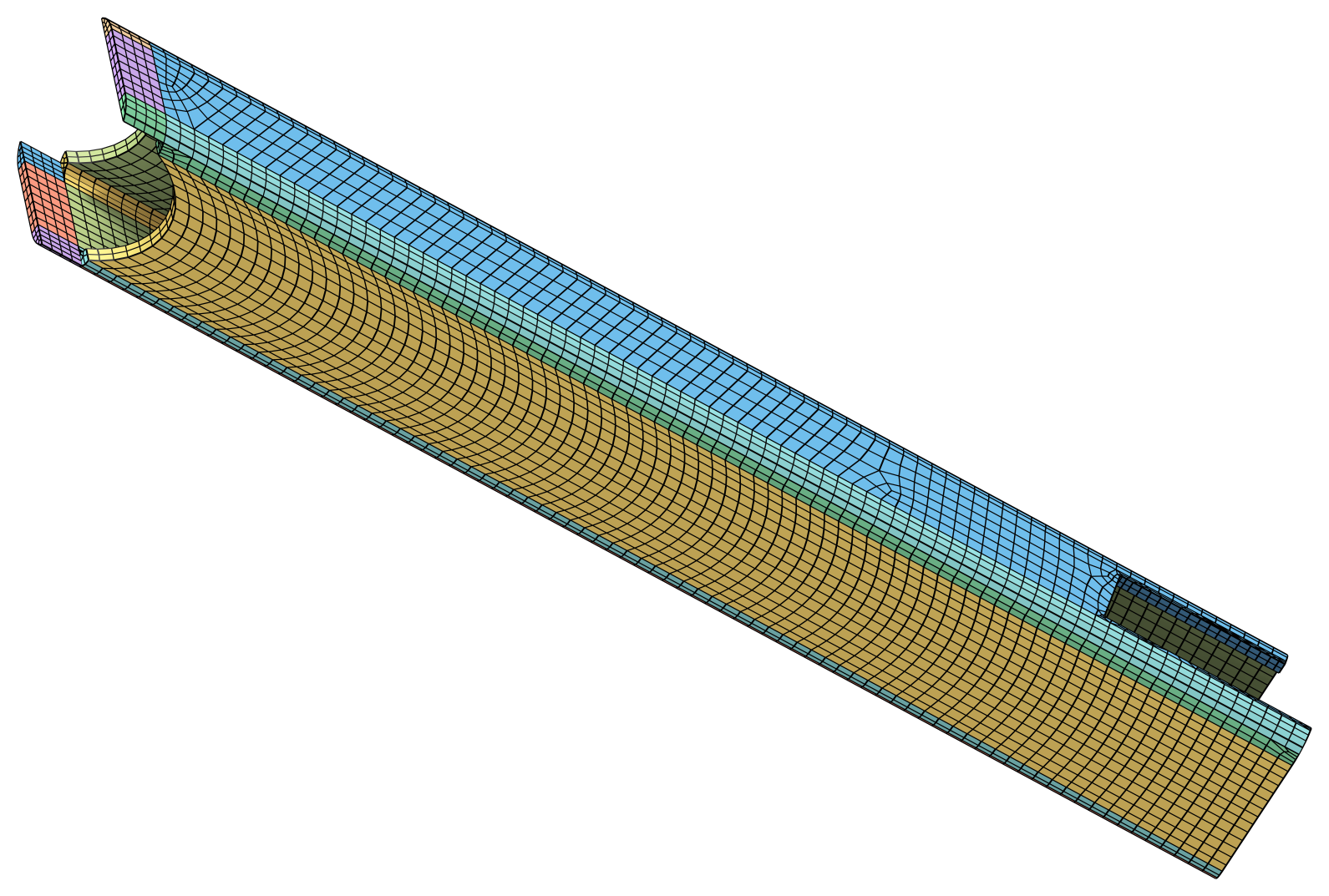}
    \par\medskip
    \includegraphics[width=.40\linewidth]{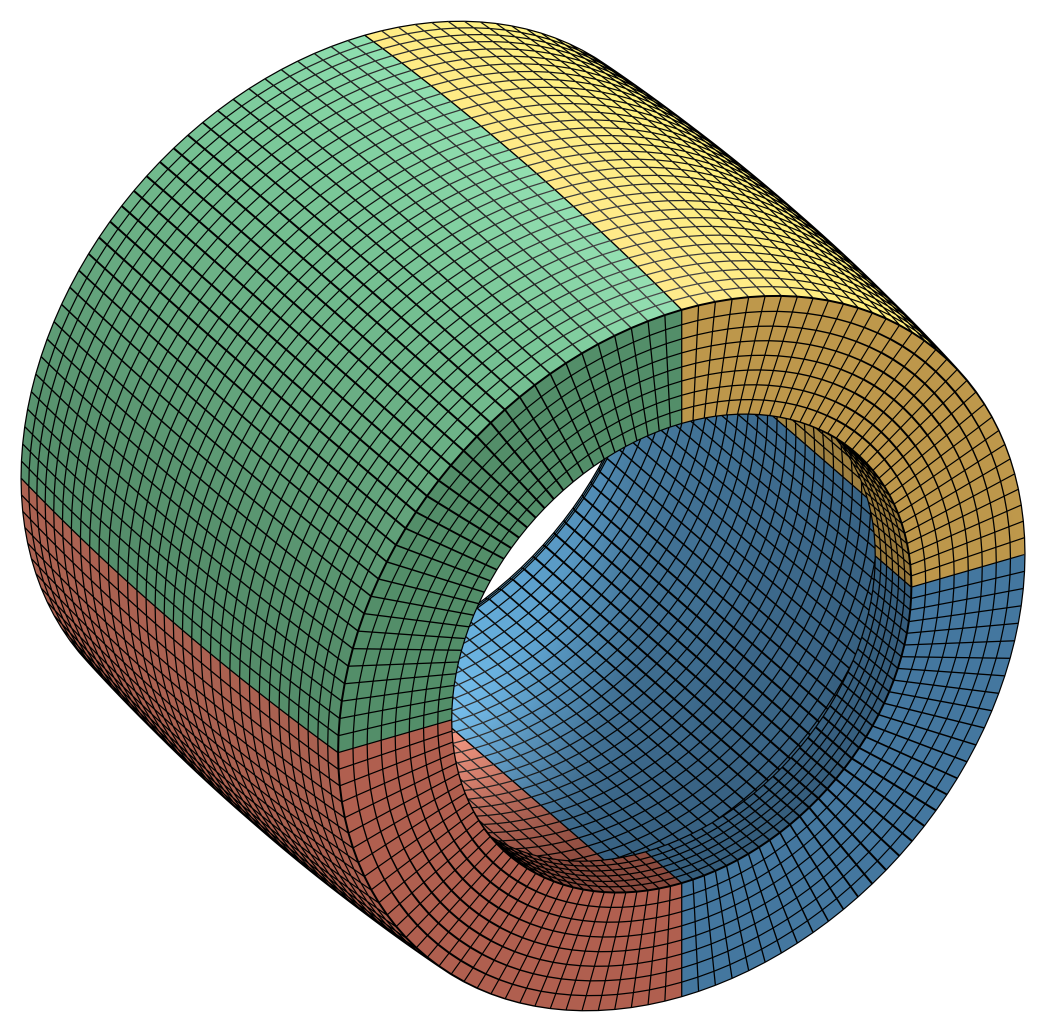}
    \hfill
    \includegraphics[width=.56\linewidth]{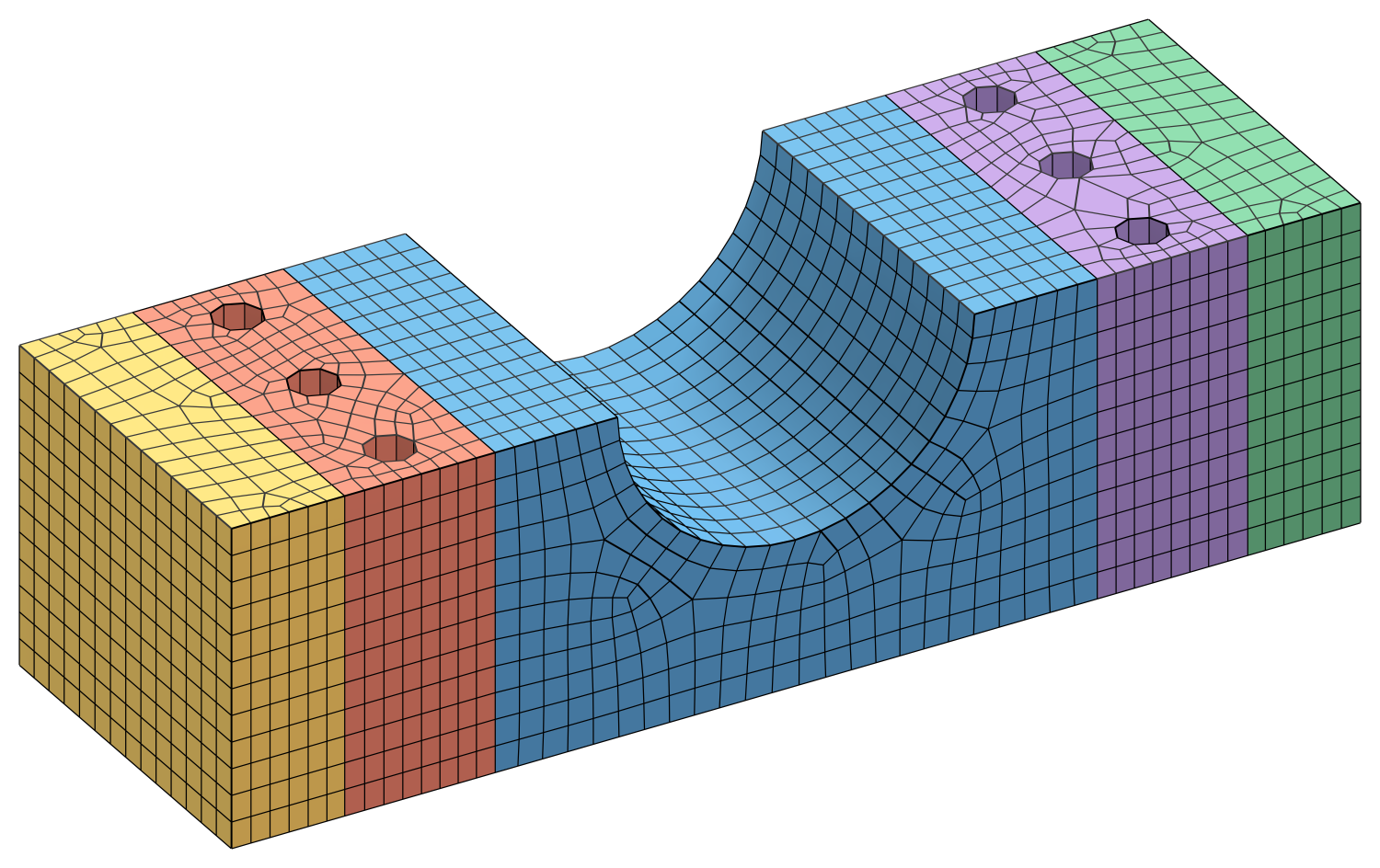}
  \end{minipage}
  \hfill
  \begin{minipage}[c]{.36\linewidth}
    \centering
    \includegraphics[width=\linewidth]{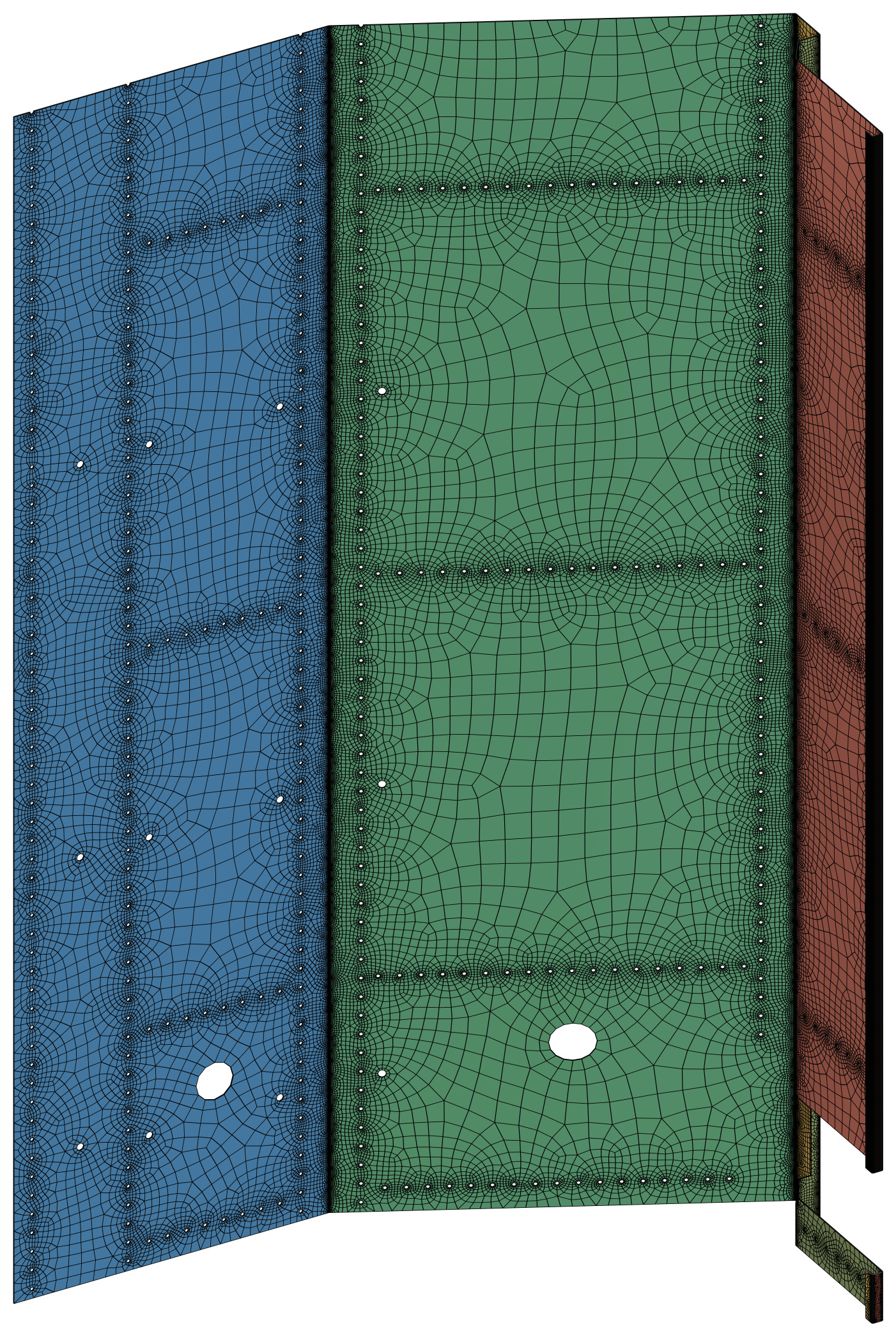}
  \end{minipage}
  \caption{Hexahedral meshes obtained by automatic extrusion of STEP
    parts, one colour per swept volume. Top left, a rocker arm in 18
    volumes, whose curved walls are swept through their thickness. Bottom
    left, a hub in four quarters swept round its axis, and a saddle
    swept across the direction of the two blocks it joins. Right, a sheet
    metal hood in 22 volumes, with several hundred holes.}
  \label{fig:autoextrude}
\end{figure}

\begin{table}[htbp]
  \begin{center}
    \begin{tabular}{lrrrrrr}
      \toprule
      & Volumes & Surfaces & Hexahedra & Min. & Mean & Time \\
      \midrule
      Rocker arm & 18 & 90 & 10\,748 & 0.01 & 0.61 & 0.7 s \\
      Hub & 4 & 36 & 22\,528 & 0.59 & 0.95 & 0.2 s \\
      Saddle & 5 & 34 & 7\,398 & 0.50 & 0.93 & 0.3 s \\
      Sheet metal hood & 22 & 695 & 338\,772 & 0.03 & 0.52 & 110 s \\
      \bottomrule
    \end{tabular}
  \end{center}
  \caption{The meshes of Figure~\ref{fig:autoextrude}: minimum and mean
    quality of the hexahedra (minimum of the signed inverse condition
    number) and total meshing time on 8 threads of an Apple M2 Max
    (OpenCASCADE~8.0.1).
    \label{tab:autoextrude}}
\end{table}

\paragraph{Examples.} Figure~\ref{fig:autoextrude} and
Table~\ref{tab:autoextrude} show four parts, read from STEP files and
meshed without any other input than a mesh size; they are supplied in
\code{supplementary/automatic\_extrusion}. All their volumes are swept, and
all the elements are valid hexahedra. The time is that of the whole mesh
generation, dominated by the surfaces: on the hood, the quadrilateral meshes
of the sources take 86 of the 110~s and the volumes 6~s. Of the 28 parts of
this kind distributed with Gmsh (\code{benchmarks/autoextrude}) and the
hood (too large for the source tree, and supplied only with this paper),
26 are meshed with hexahedra only and the three others contain a volume
that is not a sweep.
The method has two limits. A volume whose source must be split to reach
several targets, or the converse, is not recognized as a sweep. And the
law fits thin curved walls swept through their thickness poorly, which
gives the low minimum qualities of the rocker arm and the hood.

\subsection{Hexahedron-dominant meshes}
\label{sec:hexdom}

For unstructured volumes, Gmsh can grow a mesh from the boundary
without requiring a decomposition of the geometry into blocks.
The option \code{-hybrid} selects an indirect hex-dominant
method~\cite{meshkat2000,yamakawa2003,baudouin2014,bernard2016,pellerin2018}.
It places points along local frames, tetrahedrizes the points and
combines groups of tetrahedra into hexahedra. Prisms, pyramids and
tetrahedra fill the regions where the point arrangement or the boundary
does not admit a suitable hexahedron.

\paragraph{Frames and surfaces.} The packing of parallelograms uses the
scaled surface cross field of Section~\ref{sec:quad}. Recombination gives
priority to mutually preferred triangle pairs and applies Blossom to the
remaining triangles. The local surface optimizer is skipped in this
mode to preserve the point arrangement that seeds the volume. At a
boundary node, two tangent directions and their cross product define a
three-dimensional frame. An interior query takes the frame of the
nearest boundary sample. If the two nearest samples are equidistant
within tolerance, the surface tag resolves the tie.

\paragraph{Points in the volume.} A front starts from the surface nodes.
Each point proposes six neighbours, one local mesh size away along
the signed axes of its frame. For a candidate with target size $h$,
a spatial hash finds nearby accepted points. The exclusion distance is
$0.61h$ in the $L^\infty$ norm of the candidate's frame. To test clearance
from the boundary, the mesher also checks six points at distance $h/2$
along the positive and negative Cartesian axes. A grid classifies interior
and exterior cells. In cells cut by the boundary, the parity of crossings
along a short segment determines on which side a point lies. In a region
of uniform size and orientation, these rules favour a cubic lattice.
The parallel Delaunay mesher of Section~\ref{sec:acceleration} tetrahedrizes
the boundary and interior points and improves connectivity with fixed
point positions. The legacy Delaunay routine provides a fallback if this
step fails.

\paragraph{Combination.} From each vertex of the tetrahedral mesh, a search
along the local frame proposes neighbouring vertices as corners of a
hexahedron. The candidate must pass geometric quality tests and correspond
to a valid subdivision into tetrahedra~\cite{pellerin2018,pellerin2018b}.
An initial pass uses the nearest neighbour of each predicted corner along
the axes. A second pass tries additional neighbours around vertices still
incident on unused tetrahedra. Selecting a large compatible subset is a
set packing problem. Gmsh first selects cells in decreasing order of
quality, subject to tetrahedron ownership and face compatibility. Local
exchanges then replace one or more selected cells when a larger compatible
set can occupy their place.

For a fixed set of candidates, the parallel greedy selection preserves the
sequential priority order. A candidate is decided when all earlier
candidates sharing any of its vertices have been decided. Independent
candidates can therefore be processed together. The local exchanges use
\emph{deterministic reservations}~\cite{blelloch2012} on the vertices each
trial reads or changes. Conflicting trials are deferred to a later round.

\paragraph{Closing the mesh.} Prisms are sought among the remaining
tetrahedra. Where two tetrahedra meet the triangular halves of an
unmatched hexahedron or prism face and share an apex, they can be
merged into a pyramid if its quality is sufficient. The interior vertices
are then relocated to improve the poorest adjacent elements, using a
condition-number measure for hexahedra, prisms and pyramids~\cite{knupp2001}.
A quadrilateral face still meeting two triangles is closed by a
trihedron~\cite{baudouin2014}, a transition element with one quadrilateral
face, two triangular faces and zero assigned volume.

\begin{figure}[tbp]
  \centering
  \begin{tabular}{@{}c@{\hspace{.016\linewidth}}c@{\hspace{.016\linewidth}}c@{}}
    \parbox[b]{.316\linewidth}{\centering
      \parbox[c][.56\linewidth][c]{\linewidth}{\centering
        \includegraphics[width=\linewidth,height=.56\linewidth,keepaspectratio]%
          {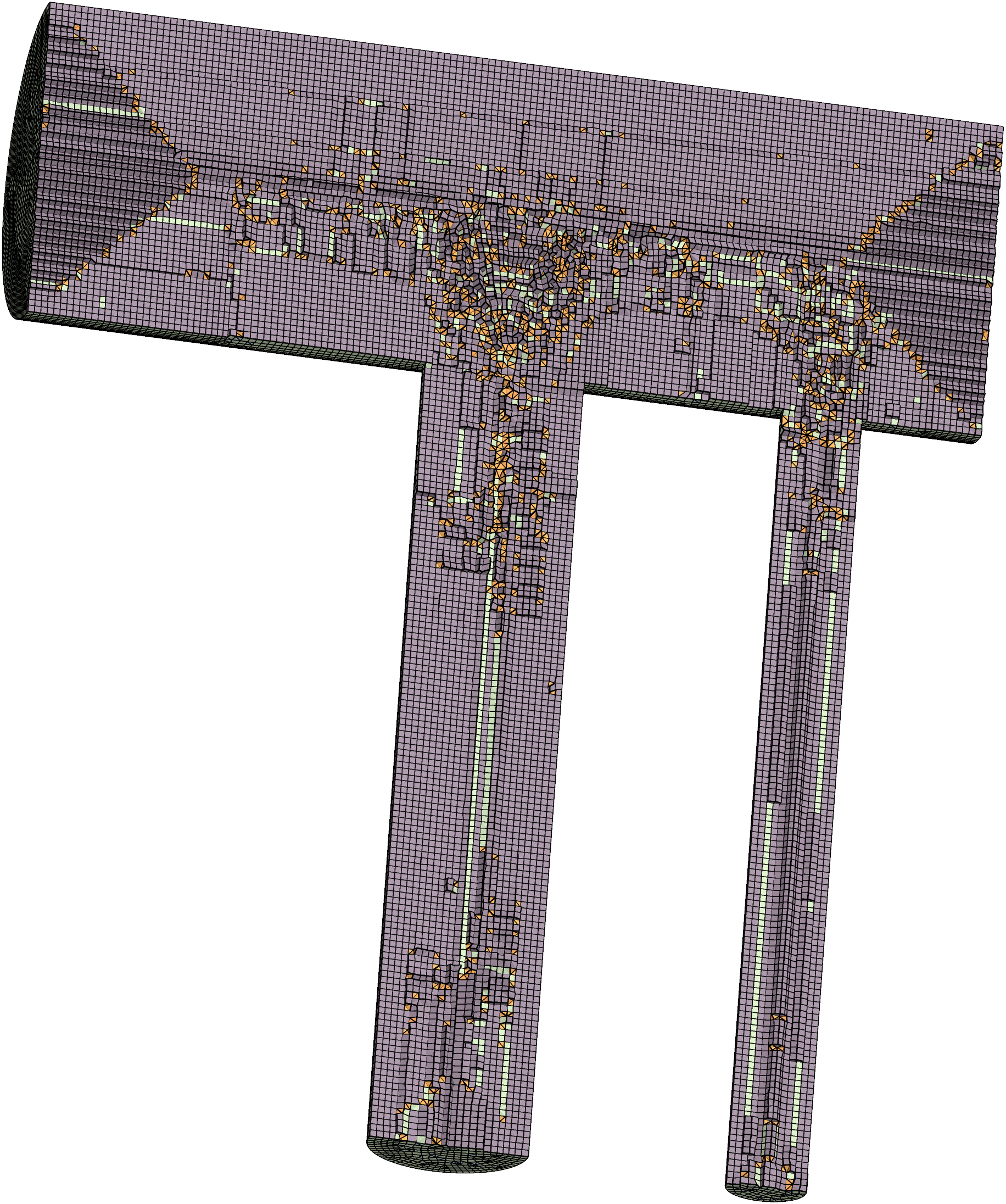}}\par
      {\small Pipe junction\par}
      {\footnotesize $399\,702$ hexes ($94.25\%$)\par $h=0.002$, $q_{\min}=0.0809$\par}} &
    \parbox[b]{.316\linewidth}{\centering
      \parbox[c][.56\linewidth][c]{\linewidth}{\centering
        \includegraphics[width=\linewidth,height=.56\linewidth,keepaspectratio]%
          {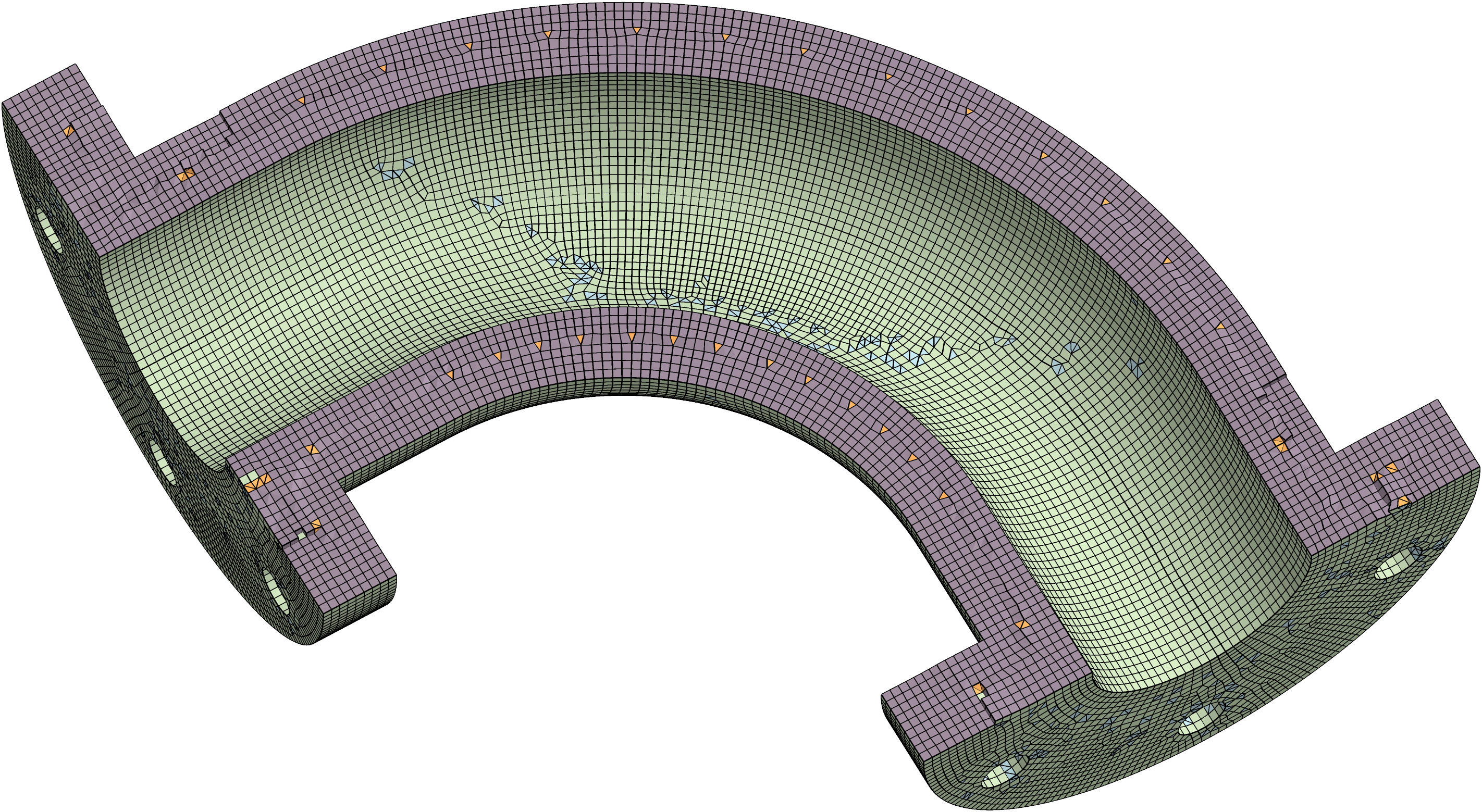}}\par
      {\small Flanged elbow\par}
      {\footnotesize $155\,689$ hexes ($93.62\%$)\par $h=0.55$, $q_{\min}=0.128$\par}} &
    \parbox[b]{.316\linewidth}{\centering
      \parbox[c][.56\linewidth][c]{\linewidth}{\centering
        \includegraphics[width=\linewidth,height=.56\linewidth,keepaspectratio]%
          {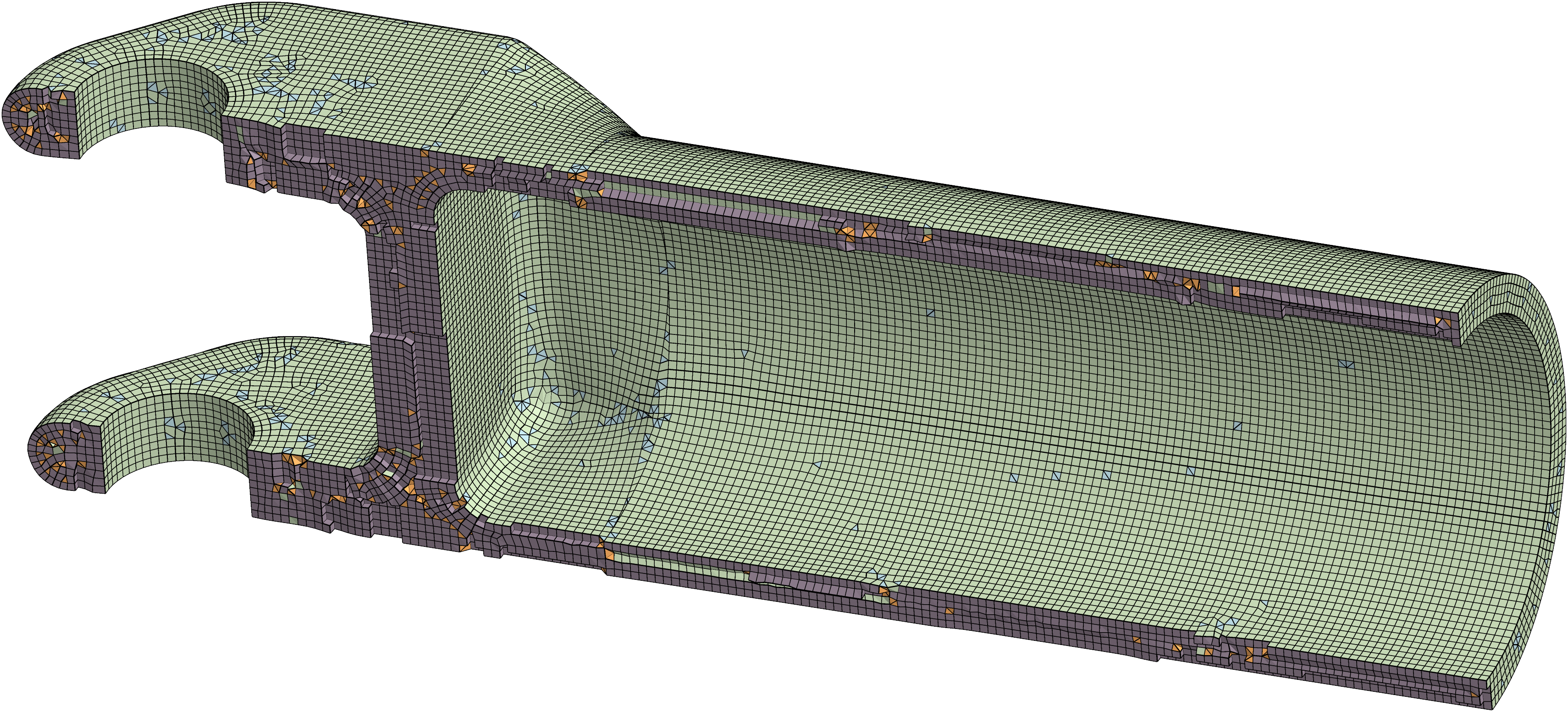}}\par
      {\small Universal-joint yoke\par}
      {\footnotesize $145\,715$ hexes ($92.49\%$)\par $h=0.7$, $q_{\min}=0.0045$\par}} \\[.8ex]
    \parbox[b]{.316\linewidth}{\centering
      \parbox[c][.56\linewidth][c]{\linewidth}{\centering
        \includegraphics[width=\linewidth,height=.56\linewidth,keepaspectratio]%
          {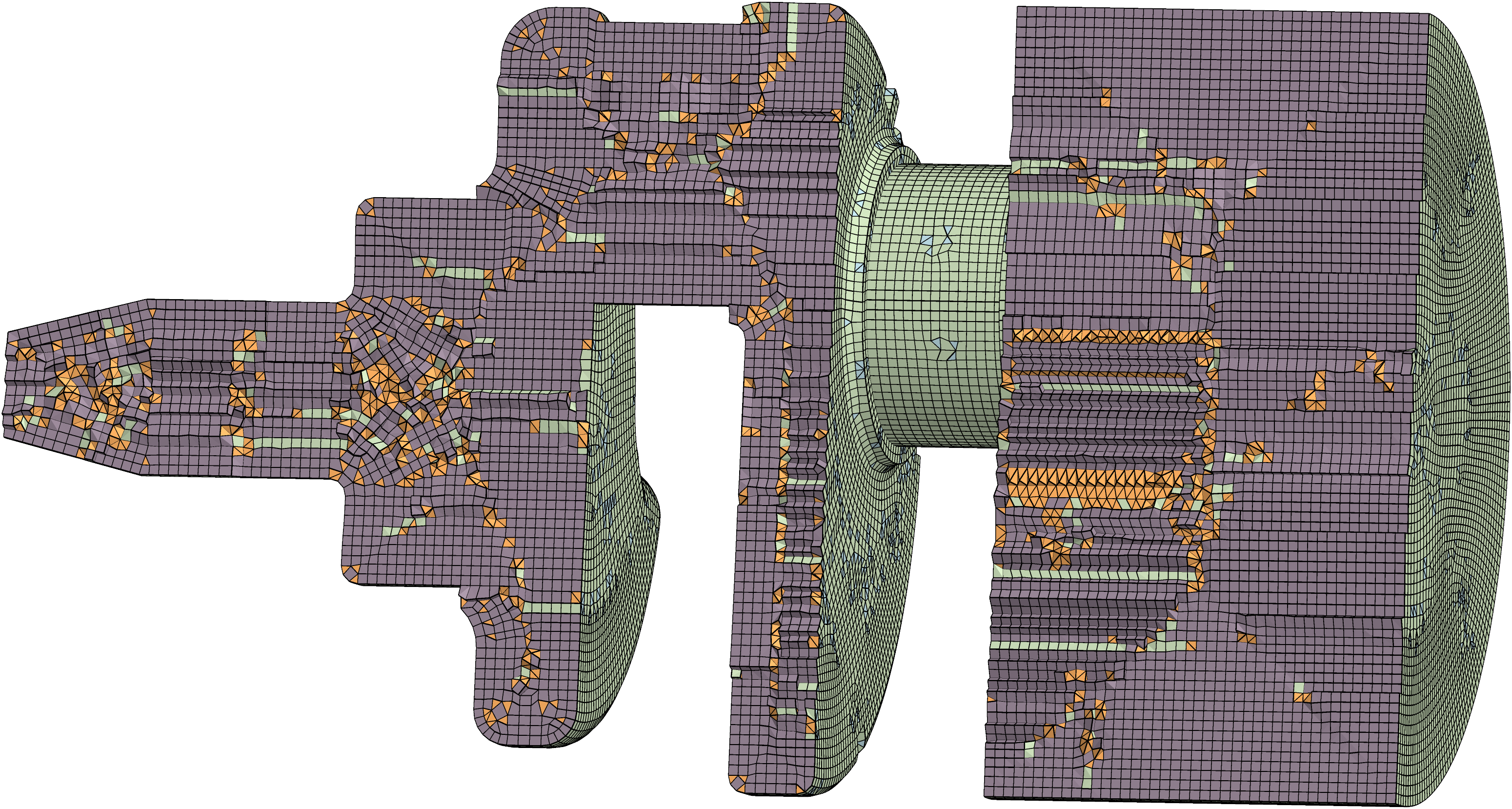}}\par
      {\small Crankshaft\par}
      {\footnotesize $338\,467$ hexes ($91.60\%$)\par $h=1.8$, $q_{\min}=0.0112$\par}} &
    \parbox[b]{.316\linewidth}{\centering
      \parbox[c][.56\linewidth][c]{\linewidth}{\centering
        \includegraphics[width=\linewidth,height=.56\linewidth,keepaspectratio]%
          {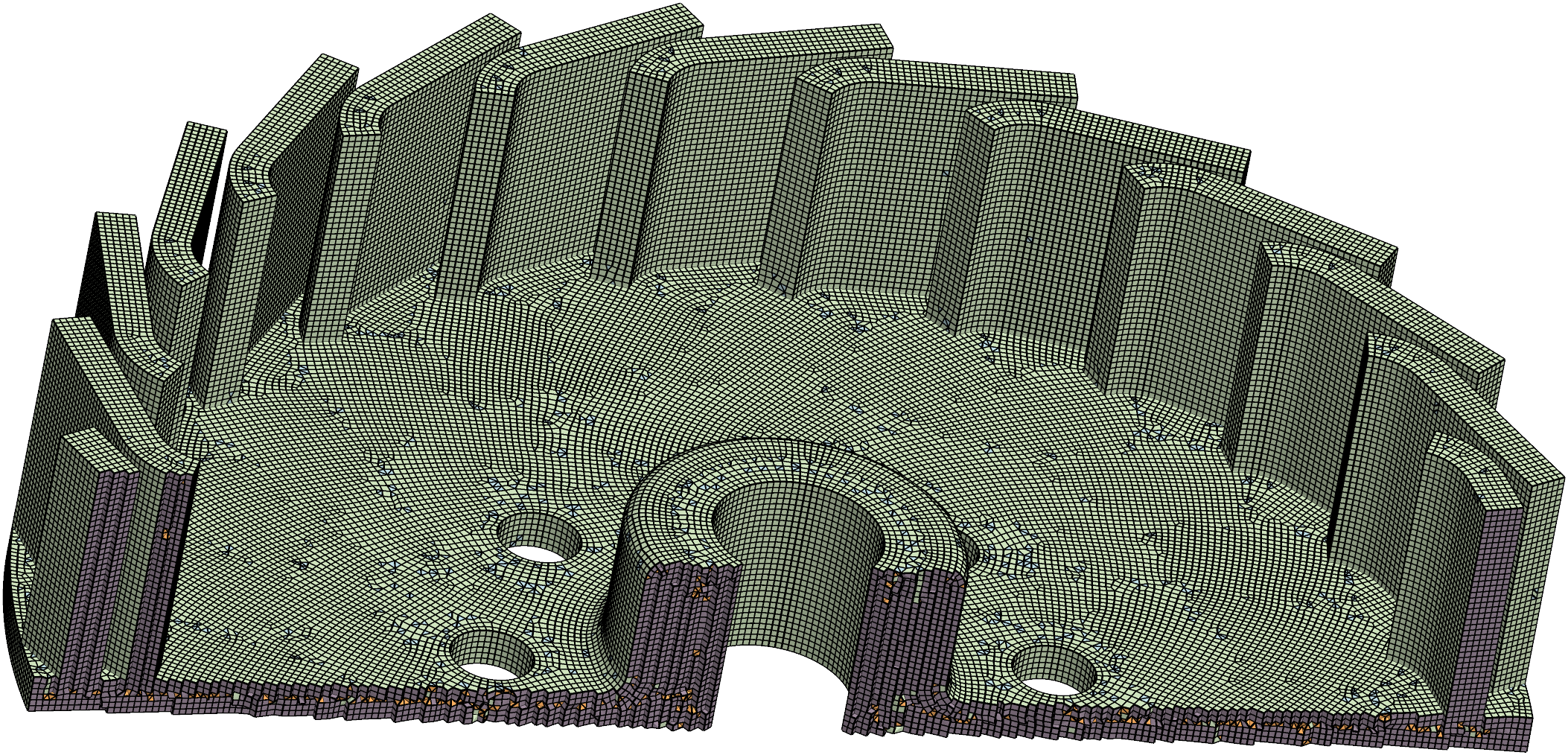}}\par
      {\small 24-vane impeller\par}
      {\footnotesize $484\,581$ hexes ($93.58\%$)\par $h=0.005$, $q_{\min}=0.127$\par}} &
    \parbox[b]{.316\linewidth}{\centering
      \parbox[c][.56\linewidth][c]{\linewidth}{\centering
        \includegraphics[width=\linewidth,height=.56\linewidth,keepaspectratio]%
          {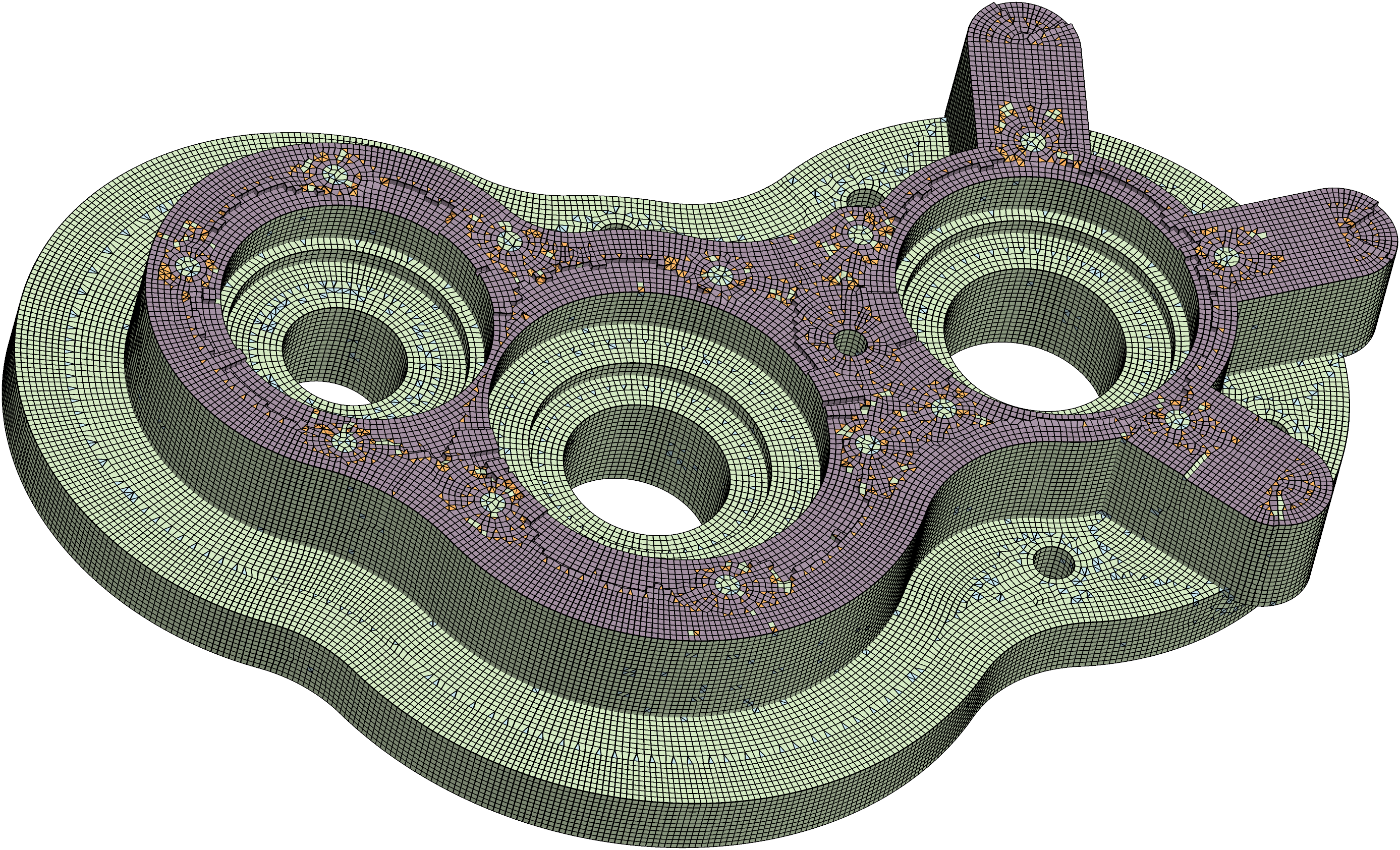}}\par
      {\small Pump casing\par}
      {\footnotesize $494\,717$ hexes ($93.14\%$)\par $h=1.65$, $q_{\min}=0.103$\par}}
  \end{tabular}
  \caption{Cuts through six hex-dominant meshes with a uniform target edge
    length $h$ in each model's units. On the boundary, triangles are pale
    blue and quadrilaterals sage green. The cuts expose hexahedral faces in
    muted mauve, triangular faces in ochre and other quadrilateral faces in
    sage green.
    Each panel gives the number of hexahedra in the complete mesh, their
    share of total cell volume and the lowest signed inverse condition
    number ($q_{\min}$) among all positive-volume cells.}
  \label{fig:hexdom}
\end{figure}

\begin{table}
  \centering
  \begin{tabular}{lrrr}
    \toprule
    & Pipe junction & Refined junction & Crankshaft \\
    Target edge length & 0.003 & 0.0015 & 2.75 \\
    \midrule
    Hexahedra & 115\,198 (92.36\%) & 967\,074 (95.33\%) & 93\,107 (90.90\%) \\
    Prisms & 12\,201 (3.96\%) & 62\,412 (2.44\%) & 8\,503 (3.52\%) \\
    Pyramids & 10\,005 (2.39\%) & 49\,853 (1.47\%) & 12\,974 (3.69\%) \\
    Tetrahedra & 10\,931 (1.29\%) & 53\,312 (0.76\%) & 13\,540 (1.88\%) \\
    Trihedra & 11\,433 & 58\,743 & 13\,898 \\
    Mean hex quality & 0.939 & 0.950 & 0.937 \\
    Wall time (s) & 3.94 & 23.88 & 2.64 \\
    \bottomrule
  \end{tabular}
  \caption{Uniform target edge lengths, cell counts and wall times for the
    pipe junction and crankshaft.
    Parentheses give each type's share of the integrated mesh volume.
    Trihedra contribute zero. Hex quality is the minimum signed inverse
    condition number of each element, averaged over hexahedra.
    Wall times cover one mesh generation per case on an Apple M2~Max
    with eight threads (OpenCASCADE~8.0.1); for the crankshaft, the run of
    median time among five.
    \label{tab:hexdom}}
\end{table}

Figure~\ref{fig:hexdom} uses the same target edge length on the surface
and in the interior of each solid. Halving the target edge length on the
pipe junction in the benchmark runs increases the
hexahedral volume fraction from 92.36\% to 95.33\%
(Table~\ref{tab:hexdom}). In the coarser run, the surface cross field
takes 0.78~s, tetrahedrization 0.51~s and cell combination, including
pyramid formation, 1.36~s; in the refined one they take 5.17~s, 3.21~s
and 7.18~s.

Changing the thread count can change the mesh supplied to the cell
selection stage. All the cells of positive volume of the three meshes in
Table~\ref{tab:hexdom} have a positive signed inverse condition number
(see Section~\ref{sec:limits} for the general case).

On an exclusive compute node with two AMD EPYC~9655 (OpenCASCADE~8.0.1),
threads spread over the cores, three runs of the coarser junction gave
median wall times of the volume phase of 10.11~s with one thread and
2.58~s with 16. The one-thread runs produced 115\,242 hexahedra each time,
the 16-thread runs between 115\,235 and 115\,260. One 16-thread run at
$h=0.0015$ produced 968\,008 hexahedra, occupying 95.55\% of the final
mesh volume, in 15.85~s. All the cells of these meshes are valid.

\subsection{Partitioned meshes}
\label{sec:partition}

A partitioned mesh in Gmsh is more than a colouring of the elements. The
partitioner (METIS~\cite{metis}, or its multi-threaded variant~\cite{lasalle2013}) is followed by
the construction of the \emph{topology} of the partition: the interfaces
between subdomains are created as model entities of their own, of dimension
two, one and zero, with their boundaries and their parents in the unpartitioned
model. A domain decomposition solver obtains from the mesh file the
interfaces, the cross-points and their adjacencies. Ghost cells and, in
Gmsh~5, overlaps are created on request.

The option \code{Mesh.PartitionSplitMeshFiles} saves the partitioned
mesh in one MSH4 file per subdomain. With the option
\code{Mesh.PartitionSplitLocalBrep}, each file contains only the entities
of its subdomain and their parents, instead of the boundary representation
of the whole partitioned model. The number of entities grows with the number
of subdomains, and writing them all in every file makes the reading time of
each process of a parallel solver grow with it too; with the local
representation, each process reads a file whose size depends mostly on its
own subdomain and its neighbours.

\subsection{Homology and cohomology computation}
\label{sec:homology}

A finite element mesh is a cell complex, and thus carries the topology of the
domain it covers. Gmsh has computed bases of the homology and
cohomology spaces of a domain, absolute or relative to a part of its
boundary, with integer coefficients since 2009, and with the reduction
method of~\cite{pellikka2013} since 2012. The elements of
these bases are chains: sets of oriented edges or faces of the mesh with
integer weights, which are stored as physical groups and can thus be used
like any other region of the model. Their main use is in electromagnetism.
In a magnetic scalar potential formulation the potential is multi-valued
around each conductor, and the generators of the first cohomology space of
the non-conducting region are exactly the discontinuities (the ``cuts'') that
must be added to the function space, one per independent
current~\cite{gross2004}. Before,
such cuts were drawn by hand in the CAD model, which is impractical for a
transformer and impossible for a knotted conductor.

Homology bases follow from the Smith normal form of the incidence matrices
between the cells of successive dimensions. On the full mesh these matrices
have as many rows and columns as there are edges, faces and volumes, and
computing integer normal forms on these matrices is expensive.
The key idea in~\cite{pellikka2013} is to reduce the complex first,
by operations that change the cells but not the
homology: pairs of cells are removed from the boundary inwards (reduction)
and from the interior outwards (coreduction~\cite{mrozek2009}), and cells sharing a single
face are merged. These operations are local and their total cost is close to
linear. What is left is a complex of a few cells per topological feature, on
which the normal forms are computed, the generators being then mapped back to
chains of the original mesh.

Gmsh~5 computes Hermite and Smith normal forms in 64-bit integers with
overflow detection. It records elementary row and column operations and
replays only those products or columns needed to recover the generators.
Gmsh~4.15.2 used arbitrary-precision integers instead. On
premeshed insulated racetrack coils of $2\times5$, $2\times10$, $2\times20$
and $2\times40$ turns (0.14 to 2.15 million elements; meshes by Mariusz
Wozniak and Erik Schnaubelt, CERN), the first cohomology
took 0.17, 0.34, 1.7 and 15.2~s on one thread of an Apple M2 Max, against
6.1~s, 98.5~s, 58~min and more than 2~h (stopped) with Gmsh~4.15.2; at
$2\times20$ turns the peak memory went from 5.3 to 1.2~GB
(\code{supplementary/homology}, with the $2\times40$ mesh).
The periodic boundaries of a domain can also be identified, which gives the
homology of the periodic structure rather than that of its unit cell.

\section{Data model, programming interface and file format}
\label{sec:api}

\subsection{A programming interface in six languages}

Gmsh~2 was driven by its graphical interface and by scripts in its own
language. Gmsh~4 (2018) introduced an application programming interface in C++,
C, Python and Julia, to which Fortran and JavaScript have been added. The
interface was designed under three constraints: it should be possible to do
simple things simply; it should give access to all the data of a model at the
speed of the kernel; and it should be maintainable by two people. This led to an
interface that is purely functional and only uses the basic types of each
language (numbers, strings, and arrays of these): there is no object to keep
alive across the language boundary, and the project generates its own
bindings. The bindings of all the languages, their documentation and the
reference manual are generated from a common description of the functions. A
function \code{gmsh/model/mesh/getNodes} is \code{gmsh::model::mesh::getNodes}
in C++, \code{gmsh.model.mesh.getNodes} in Python and Julia and
\code{gmshModelMeshGetNodes} in C. A software development kit with the library
and the bindings is built for each commit of the master branch, and the Python
package is installed with \code{pip install gmsh}.

The interface has made Gmsh a component of other codes. Besides the many solvers
that call it to build their geometries and meshes, it gives access to the basis
functions, the Jacobians and the integration points of the elements, and to the
topology of partitioned meshes. The finite element library
GmshFEM~\cite{gmshfem} and the domain decomposition library
GmshDDM~\cite{gmshddm} built on it rely on Gmsh, through its interface, for
all of these.

The interface reflects the data model. A \emph{model} holds entities, each
identified by its dimension and a tag; an entity holds its mesh, i.e.\ the
elements that discretize it and the nodes that are not on its boundary. A
node thus belongs to exactly one entity, and knows its parameters on it.
\emph{Physical groups} are sets of entities with a meaning for the solver.
\emph{Views} hold post-processing data, on a mesh or as independent lists of
elements. The functions of the interface return, for instance, all the nodes
of an entity with their coordinates and parameters, the Jacobians and the
basis functions of all its elements of a given type at given integration
points, or the keys that identify the degrees of freedom of a hierarchical
$H^1$, $H(\mathrm{curl})$ or $H(\mathrm{div})$ basis, with the orientation of
the edges and faces resolved: what a finite element code needs to assemble,
in a few vectorized calls.

\subsection{The MSH4 file format}
\label{sec:msh}

MSH4 stores nodes and elements in blocks classified on model entities.
Optional sections describe the boundary representation, physical groups,
partition topology, ghost elements and periodic node correspondences.
\code{Mesh.SaveParametric} additionally writes curve or surface coordinates
for mesh nodes. Discrete entities can carry their own parametrizations for
remeshing. Revision 4.2, the default in Gmsh~5, records embedded entities
explicitly and adds a \code{\$Polytopes} section for polygons and polyhedra,
with variable-length connectivity, and \code{\$Edges} and \code{\$Faces}
sections giving edges and faces their own numbers; ghost elements and
post-processing values are grouped in blocks for bulk input and output.
All earlier versions (1, 2.2, 3, 4.0 and 4.1) are still read and written
(\code{Mesh.MshFileVersion}).

MSH is one of about thirty mesh formats. Gmsh reads or writes, among
others, CGNS (including high-order, structured and partitioned meshes),
MED, VTK in its legacy and XML forms, UNV, the Abaqus, Nastran, LS-DYNA
and SU2 input formats, and the surface formats STL, PLY, OBJ and OFF. The
entities, physical groups and partitions are mapped to the corresponding
notions of each format when it has them.

\subsection{The graphical interface, ONELAB and the web}
\label{sec:gui}

The graphical interface of Gmsh~2 drove the scripting language: an action
in a window appended a command to the \code{.geo} file and reloaded it. This
principle is retained. Gmsh~5 can additionally write the corresponding API
calls to a runnable program in each language the user selects
(\code{General.ScriptingLanguages}: Python, Julia, C++, C, Fortran or
JavaScript), so that a model built interactively can be continued in any of
them. The interface itself has been redesigned. The tools
(options, visibility, clipping, plugins, ONELAB parameters) are docked beside
the graphics window instead of floating, the option windows can be searched,
shapes are placed with the mouse on the model or on a work plane, and a
query mode and a measurement mode give the entity, element, node or field
value under a click and the distance between two points. The interface
uses the system colour scheme.

The same interface runs in a web browser. To make this possible without
writing it twice, everything that does not depend on the toolkit has been
moved out of the FLTK~\cite{fltk} code: the handling of the mouse and the
keyboard in the scene (rotation, zoom, selection, hover, picking), and a
registry of all the actions of the interface, from which both the desktop
menus and the web page build their menus and buttons. The web page calls
the JavaScript binding of the programming interface, and the drawing goes
through the shader pipeline of Section~\ref{sec:post}, which runs on WebGL.
The library, with OpenCASCADE and, optionally, the finite element solver
GetDP~\cite{getdp}, is compiled to WebAssembly, and the meshing, the
solution and the rendering take place on the user's device.

\label{sec:onelab}
ONELAB is the interface between Gmsh and solvers. A solver, of which the
server knows nothing in advance, declares its parameters (a number with its
range, a list of choices, a file) and reads back the values the user sets;
Gmsh displays them, re-runs the geometry, the mesh and the solver when they
change, and displays the results. The exchange takes place in memory, through
the programming interface, or over a socket; in the browser, GetDP runs
in the same WebAssembly module as Gmsh.

\section{Post-processing and graphics}
\label{sec:post}

The post-processing module displays scalar, vector and tensor fields, the
\emph{views}, given on the mesh of a model or on elements of their own. In
2009 its distinctive feature was the visualization of high-order
fields~\cite{hovisu}, and a view of $10^6$ elements was a large one. The
fields that the solvers built on Gmsh now produce are of higher order and
two orders of magnitude larger, and they are computed on machines without
a screen. The module has been rewritten for these three situations.

What is computed from a view, as opposed to drawn, is the work of
\emph{plugins}: cuts by planes, spheres and iso-surfaces, streamlines and
particle trajectories, integration, gradients, curls and divergences,
arithmetic on one or several views, eigenvalues, probes, mesh quality and
others, some sixty in all. A plugin takes views or the mesh as input and
produces new views or modifies the mesh (the \code{Crack} plugin, for
instance, opens a mesh along a physical group by duplicating its nodes). All are
called in the same way from scripts, the graphical interface and the
programming interface, and others can be loaded at run time from shared
libraries.

\subsection{High-order fields}

\begin{figure}[htbp]
  \centering
  \includegraphics[width=.46\linewidth]{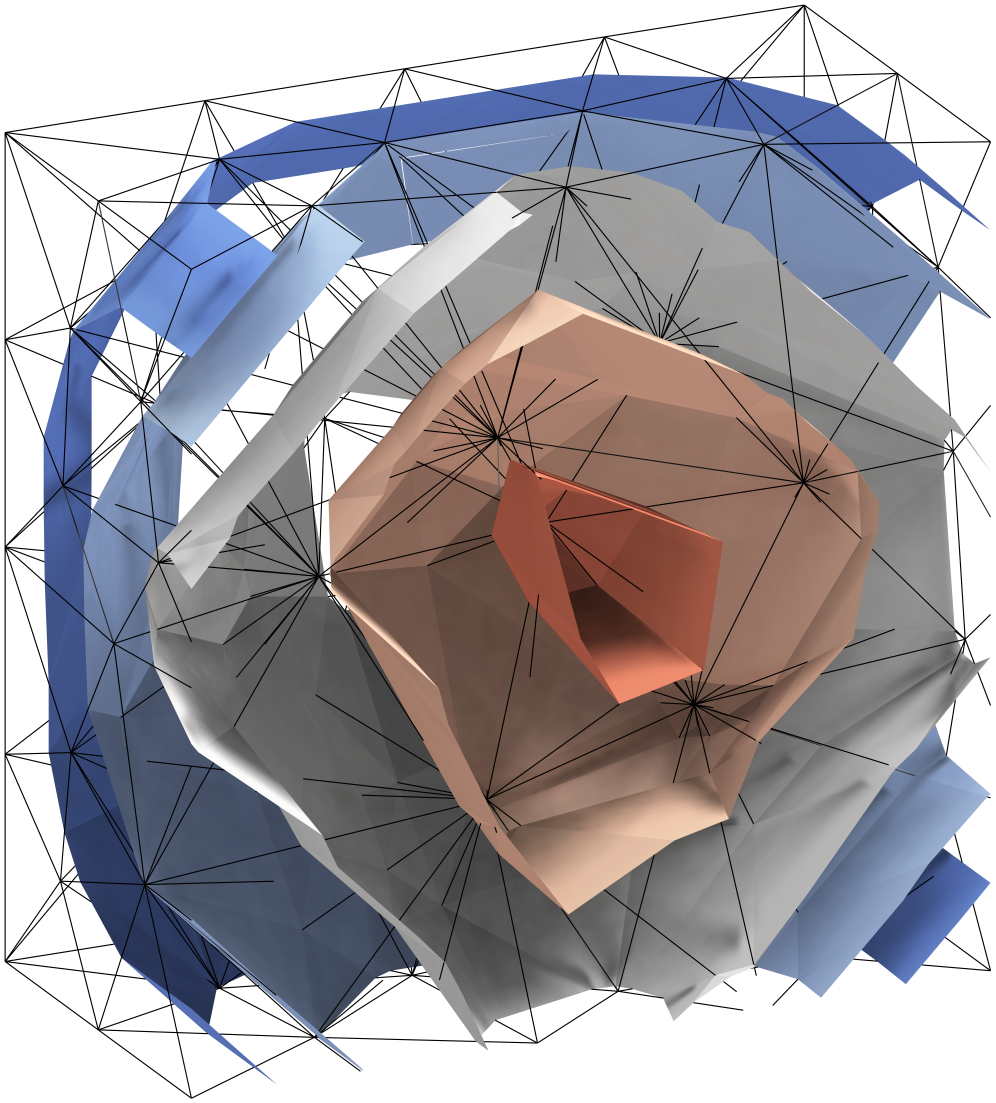}
  \hfill
  \includegraphics[width=.46\linewidth]{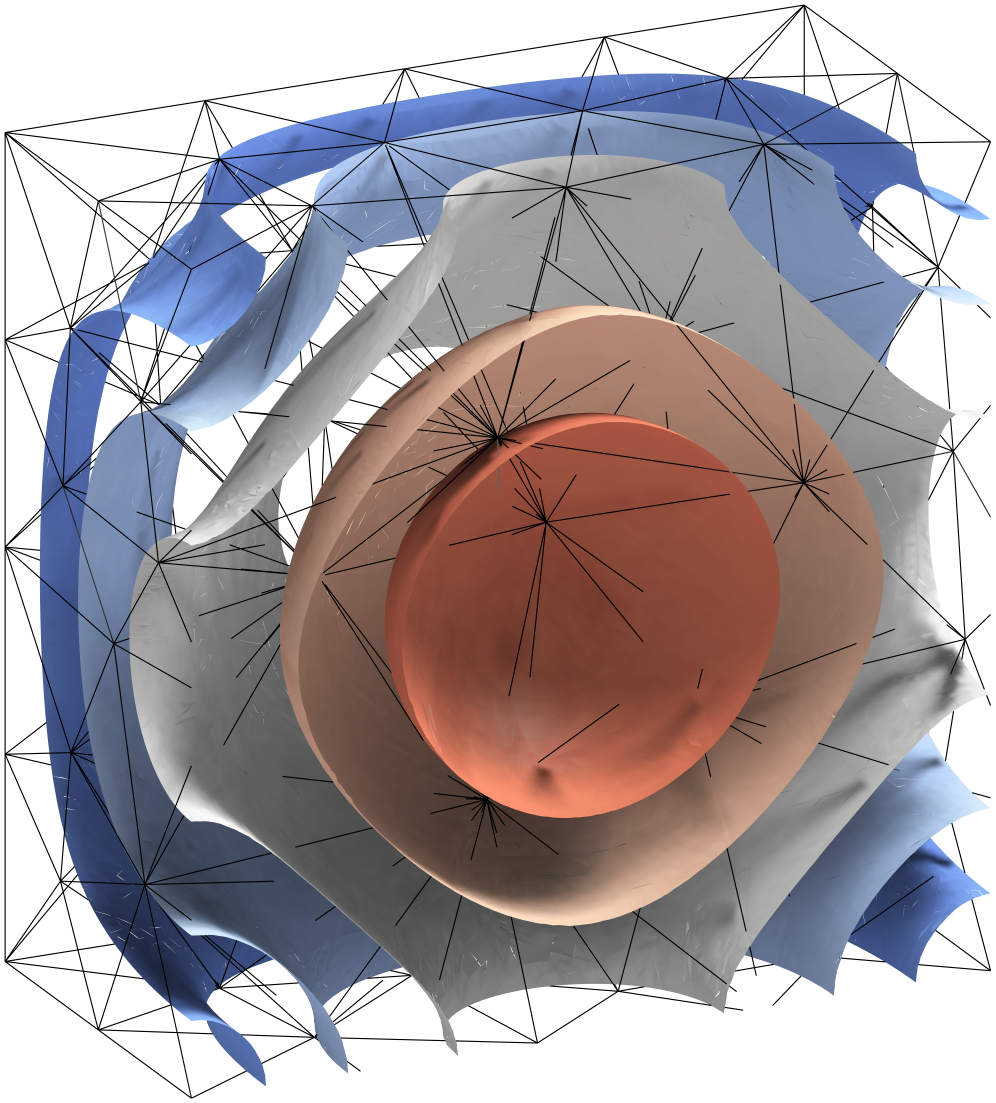}
  \caption{Seven iso-surfaces of the norm of a magnetic vector potential
    computed with GetDP~\cite{getdp} at order four on the 405 tetrahedra
    shown, in half of a cube. Left, from the values at the vertices. Right,
    with the adaptive visualization of the same data.}
  \label{fig:post-ho}
\end{figure}

A field of order $p$ is not well represented by its values at the vertices
of the mesh, nor by a uniform subdivision of the elements. Following
\cite{hovisu}, each element is subdivided recursively in its reference
space until the error of the piecewise linear representation on its
sub-elements falls below a tolerance; iso-surfaces, cuts and colour maps are
then computed on the sub-elements. Figure~\ref{fig:post-ho} shows what this
changes for a field of order six on 405 tetrahedra: the iso-surfaces
obtained from the vertex values follow the mesh, the adaptive ones the
field. The solvers write such fields as nodal values on Lagrange elements of
the required order, whatever the basis in which they were computed (here
hierarchical curl-conforming functions of order four). In Gmsh~5 the
subdivision is by default applied only to the elements on the skin of the
view and to those cut by the clipping planes; the whole view is subdivided
only for what reads it as a whole, such as a plugin or a probe.

\subsection{Large data sets}

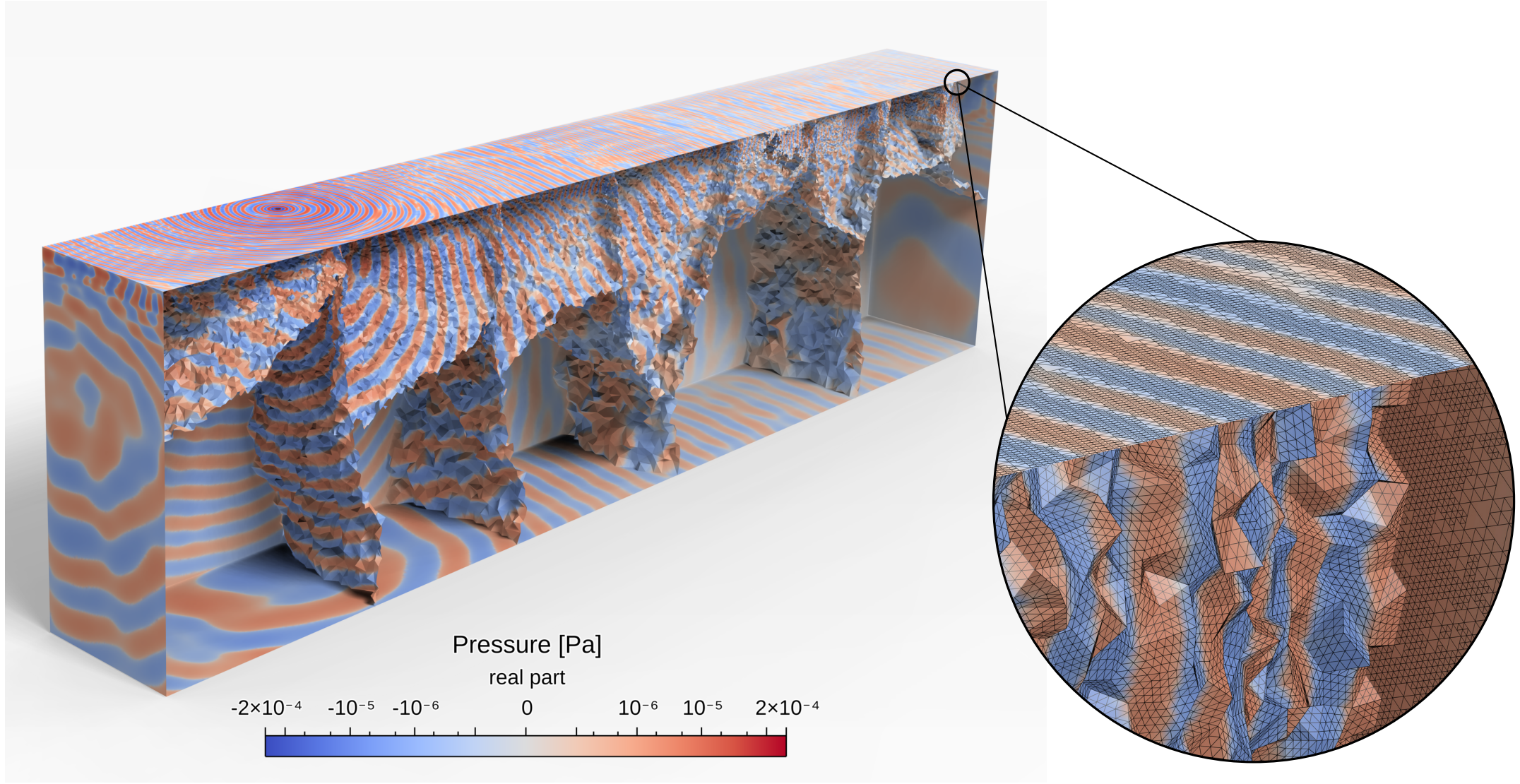
\begin{figure}[htbp]
  \centering
  \begin{tikzpicture}[x=.68\linewidth, y=.51\linewidth]
    \node[anchor=south west, inner sep=0] at (0,0)
      {\includegraphics[width=.68\linewidth]{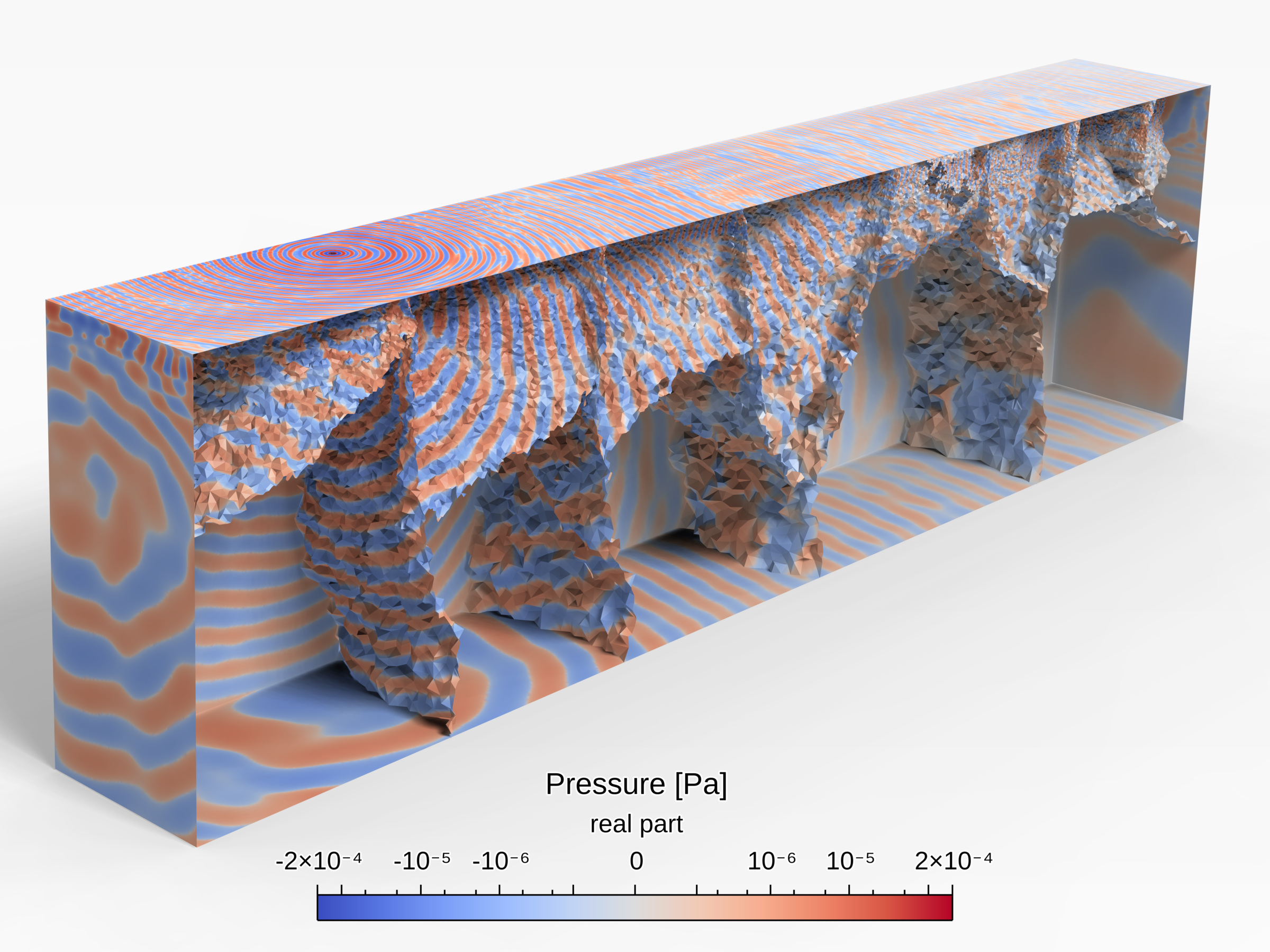}};
    \coordinate (m) at (0.915,0.897);
    \coordinate (c) at (1.2,0.36);
    \draw[black, line width=.4pt] (m) -- ($(c)!.17\linewidth!90:(m)$)
      (m) -- ($(c)!.17\linewidth!-90:(m)$);
    \begin{scope}
      \clip (c) circle[radius=.17\linewidth];
      \node[inner sep=0] at (c)
        {\includegraphics[height=.34\linewidth]{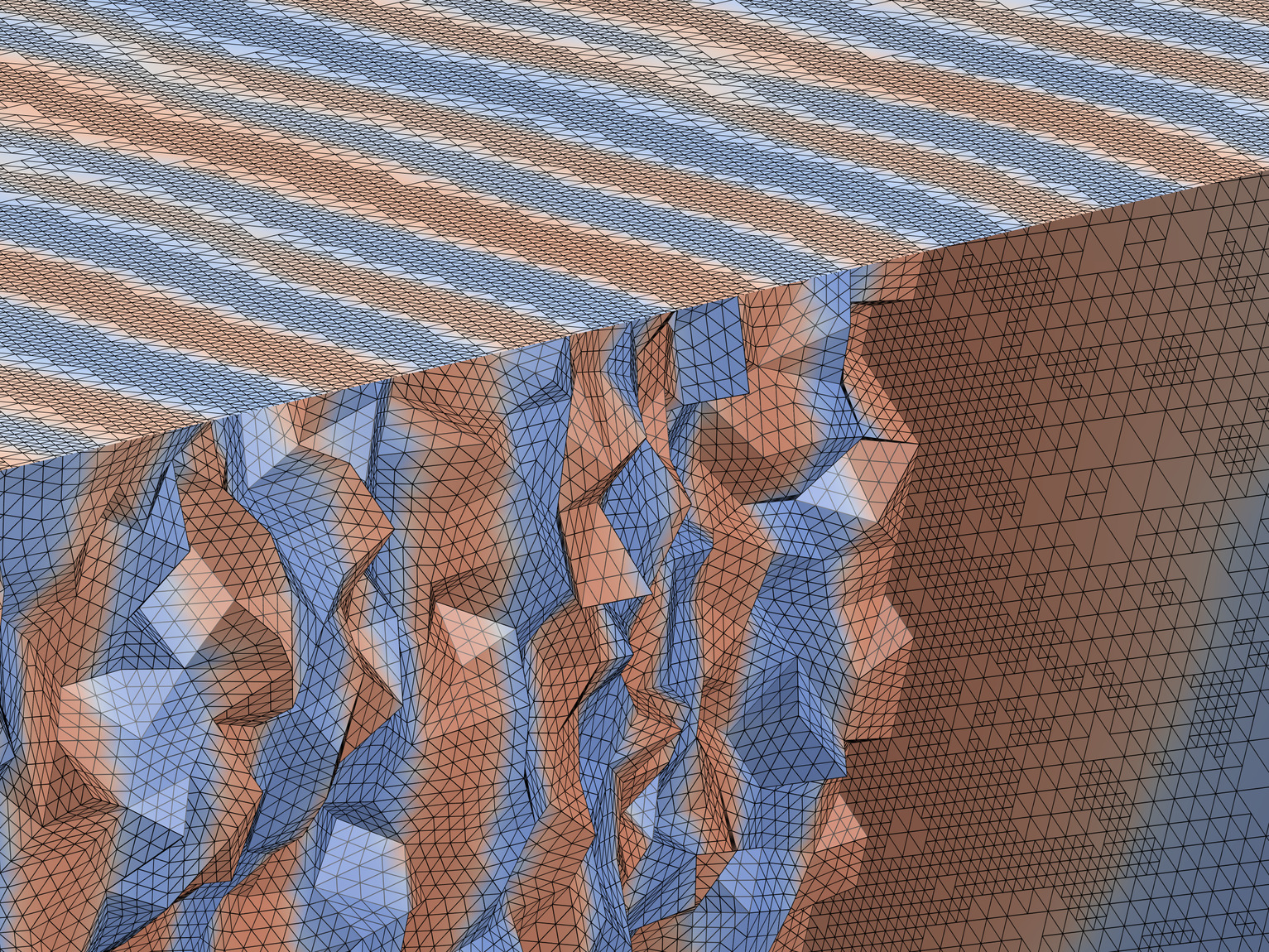}};
    \end{scope}
    \draw[black, line width=.6pt] (c) circle[radius=.17\linewidth];
    \draw[black, line width=.6pt, fill=white, fill opacity=.3]
      (m) circle[radius=.008\linewidth];
  \end{tikzpicture}
  \caption{Real part of a time-harmonic pressure field of order three
    computed on 16 subdomains (18.1 million tetrahedra, 82.4 million nodes),
    on a symmetric logarithmic scale. A clipping plane opens
    the domain and shows the interfaces between the subdomains. The inset
    shows an enlarged view of the upper-right corner from the same viewpoint,
    with the outlines of the visualization mesh: each element is subdivided
    adaptively, up to two levels, where the field of order three requires
    it. Both pictures were
    rendered without a window, with soft shadows and ambient occlusion. Crustal
    benchmark model GO\_3D\_OBS~\cite{gorszczyk2021}; solution computed
    with GmshFEM and GmshDDM~\cite{martin2026} by Boris Martin and Roland
    Greffe.}
  \label{fig:post-crustal}
\end{figure}

Figure~\ref{fig:post-crustal} is a typical output of a domain decomposition
solver, here GmshFEM and GmshDDM~\cite{martin2026} on the target of the
GO\_3D\_OBS crustal model, a public benchmark geomodel for seismic imaging and
wave simulation~\cite{gorszczyk2021}: one mesh file and one data file per
subdomain, here 16 of each, 10~GB in all, for 18.1 million tetrahedra of order
three and 82.4 million nodes. On eight threads of a laptop (Apple M2 Max, 64~GB)
Gmsh~5 reads the meshes in 11.0~s and the data in 8.3~s, and produces the first
picture 95~s later; a picture with the clipping plane moved takes 9.5~s
more. The peak memory is 36~GB. Three changes make this possible.
\begin{enumerate}
\item \emph{Reading.} The element blocks of binary MSH4 files are parsed by
  several threads, and merging partition files keeps the node lookup
  tables of the model from one file to the next.
\item \emph{Skin.} Only the faces on the boundary of a view need to be sent
  to the graphics card. They are found from the node numbers alone, in
  parallel: the faces are matched in hash tables and a face met twice is
  removed. On a view of 5.9 million tetrahedra the skin is extracted in
  1.2~s on one thread and 0.35~s on eight; the former code took 6.5~s on
  a view of the same size.
\item \emph{Clipping.} The planes are applied by the graphics card. What a
  plane adds to the picture, the section it cuts or the elements it
  crosses, drawn whole, is kept in arrays of its own, and a bounding sphere
  per element restricts their computation to the elements close to the
  plane. On the same view, moving a plane costs 0.045~s on one thread
  and 0.010~s on eight, instead of 1~s.
\end{enumerate}
Probing a field, computing a streamline or interpolating a view on another
mesh rests on point location, now a bounding volume hierarchy that
replaces the former octree. On 38 million adapted tetrahedra, sorting
along a space-filling curve and computing element boxes in parallel
reduced its construction time from 14.1 to 2.5~s, and to 1.8~s on eight
threads.
Views are also exported to, and imported from, the XML formats of
VTK (\code{.vtu}, \code{.pvtu} and \code{.pvd}), natively and in parallel
pieces, for the tools that read them.

\subsection{Rendering}

The drawing code of 2009 used the fixed-function pipeline of OpenGL~1. It has
been replaced by default (\code{General.Shaders = 1}; the fixed-function
pipeline remains as an option) by a shader pipeline that runs on desktop OpenGL,
on OpenGL~ES and, in a browser, on WebGL (Section~\ref{sec:gui}). Glyphs
(spheres, arrows, cylinders, ellipsoids) are instanced: what is stored for each
is its placement, about a hundred bytes, in place of its triangles.  Transparent
views are composited with a weighted blended order-independent
transparency~\cite{mcguire2013}, which removes the back-to-front sort of the
triangles at each change of the point of view. A ``studio'' shading averages
over successive frames a key light moved at random in a cone and the occlusion
of a sky dome, which gives soft shadows and ambient occlusion without ray
tracing (Figure~\ref{fig:post-crustal}). Colour scales are labelled at round
values, with a symmetric logarithmic scale for fields that change sign. Finally,
images and movies of any size are produced without a window, on a cluster node,
through the programming interface or the command line. All the pictures of
meshes and fields in this paper were rendered in this way by Gmsh itself, with
the Python scripts provided in the supplementary material.

\section{Verification and distribution}
\label{sec:verification}

Gmsh is tested at three levels. First, the tutorials, most examples and
small benchmarks are tests: about 480 are run for each commit on Linux and
Windows, and the full set of about 670 for each commit of the master
branch, also on macOS. Second, since a test that passes does not detect a
mesh that has changed, outputs are compared with references: node for node
when a change must not alter the mesh (Section~\ref{sec:serial}), and
through reference suites of 75 plugin cases and 259 graphics states
compared between two builds; the graphical interface is exercised by
scripted actions and by a fuzzer. Third, these comparisons require
reproducible runs: most variations between identical runs, due to
containers ordered by memory address, were removed, and curve and surface
meshing is reproducible across thread counts
(Section~\ref{sec:acceleration}), the parallel tetrahedral mesher on one
thread only. These checks are what allowed the kernels described above to be
made faster without making them less robust.

Gmsh is distributed under the GNU General Public License, version 2 or
later, with an exception that permits combining it with some of the
libraries it interfaces; some optional modules (the \code{DualMesh},
\code{NonConformalRefinement} and \code{BoundaryLayer} plugins, the discrete
CAD modeler and the web application) are under the GNU Affero General Public
License, version 3, which then applies to the whole build. Binaries for
Linux, Windows and macOS, a software development kit and the Python
package are built for each commit of the master branch and each
release. The source code and the issue tracker are public at
\url{https://gitlab.onelab.info/gmsh/gmsh}; more than seventy people have
contributed commits since 2019. Since 2001 the binaries and sources have
been downloaded about 2.2 million times from \url{https://gmsh.info},
between 150\,000 and 280\,000 times a year since 2020, and the Python
package more than 8 million times from PyPI and 3.4 million times from
conda-forge; the issue tracker has handled more than 3\,400 issues since
2017.

\section{The 2009 and current algorithms on the same computer}
\label{sec:2009}

How much faster is Gmsh~5 than the Gmsh of the original article? Comparing
published timings would mostly measure hardware. We compiled instead
Gmsh~2.4.2, released in September 2009 with the article, on a 2023 laptop,
and ran both versions on the same input files: a unit square and a unit
cube with a uniform mesh size. The 2009 source needed three small build
fixes for a current compiler. The square compares the default surface
algorithms of the two versions, and the cube the serial Delaunay algorithm
of each with the parallel one of Gmsh~5.

\begin{table}
  \begin{center}
    \begin{tabular}{llrrrr}
      \toprule
      & & Elements & Time & Elements/s & Memory\\
      \midrule
      Square, 2D & Gmsh 2.4.2 & $0.094\times 10^6$ & 3.38 s & 27\,900 & 0.07 GB\\
      & Gmsh 5 & $0.093\times 10^6$ & 0.13 s & 730\,000 & 0.06 GB\\
      \addlinespace
      & Gmsh 2.4.2 & $1.06\times 10^6$ & 52.0 s & 20\,300 & 0.67 GB\\
      & Gmsh 5 & $1.03\times 10^6$ & 1.68 s & 612\,000 & 0.36 GB\\
      \addlinespace
      & Gmsh 2.4.2 & \multicolumn{4}{l}{crashes (see text)}\\
      & Gmsh 5 & $9.24\times 10^6$ & 20.2 s & 458\,000 & 3.6 GB\\
      \midrule
      Cube, 3D & Gmsh 2.4.2 & $0.86\times 10^6$ & 6.15 s & 140\,000 & 0.25 GB\\
      & Gmsh 5, del3d & $0.56\times 10^6$ & 0.65 s & 857\,000 & 0.33 GB\\
      & Gmsh 5, pdel3d & $0.50\times 10^6$ & 0.15 s & $3.2\times 10^6$ & 0.14 GB\\
      \addlinespace
      & Gmsh 2.4.2 & $10.8\times 10^6$ & 111 s & 97\,000 & 2.6 GB\\
      & Gmsh 5, del3d & $7.1\times 10^6$ & 9.49 s & 746\,000 & 3.6 GB\\
      & Gmsh 5, pdel3d & $6.2\times 10^6$ & 1.19 s & $5.2\times 10^6$ & 1.2 GB\\
    \bottomrule
    \end{tabular}
  \end{center}
  \caption{Gmsh 2.4.2 (September 2009) and Gmsh 5 on the same computer
    (Apple M2 Max), with the same input files. Each row is one run.
    The serial runs use one thread and the \code{pdel3d} runs use eight.
    Time is that of the meshing phase of the indicated dimension, as
    reported by each version. Memory is the peak for the whole run,
    including mesh output. Gmsh~5 is the tag \code{gmsh\_5\_0\_0\_rc1} with
    OpenCASCADE~8.0.1; the inputs, build script and commands are in
    \code{supplementary/legacy\_comparison}.
    \label{tab:2009}}
\end{table}

Table~\ref{tab:2009} gives the result. On one thread, Gmsh~5 generates
triangles 26 to 30 times faster than the Gmsh of the original article, and
tetrahedra 6 to 8 times faster; with the parallel mesher on the eight cores of
a laptop the factor is 23 to 54 for tetrahedra. On the largest square the 2009
version crashes, by a memory error in its Delaunay edge swaps that depends on
the memory layout: the same run completes under a debugger, with
9.34~million triangles in 467~s, about 20\,000 per second. Memory per
element has not decreased for the serial three-dimensional algorithm, which
stores more per tetrahedron than in 2009 in order to compute less; it has for
the parallel one. For the same input file, the versions produce different
numbers of elements, as the way the size field is realized has changed; the
throughputs are therefore computed with the number of elements each one
actually produced.

\section{Conclusions}
\label{sec:conclusions}

Seventeen years after our 2009 paper, Gmsh~5 keeps its principles, a boundary
representation shared by CAD and discrete geometry, a small scripting
language and a light graphical interface, and rewrites most of what lies
underneath. Its default tetrahedral mesher, Parallel Delaunay, generates
a billion tetrahedra in a few minutes on one machine. Compared with
Gmsh~4.15.2, the serial mesher speeds up the meshing phases by factors of
7 to 14 on the large volume benchmarks in Table~\ref{tab:serial}.
On the cube with 102 million tetrahedra, the speed-up is 14.4 before final
optimization and 11.9 when final optimization is included for both versions.
Quadrilateral meshes are generated by
packing parallelograms along a cross field and recombining them with full
quadrilateral matchings; swept volumes are recognized in CAD files and
meshed in layers without user input; hexahedron-dominant meshes, polygons
and polyhedra, partitioned meshes with their topology and homology and
cohomology bases are computed on the same data model. The programming
interface in six languages and the MSH~4.2 format give solvers access to all
of it, and the same library runs in a web browser. Post-processing reads
and draws data sets of tens of gigabytes, with adaptive visualization of
high-order fields and a shader pipeline that also renders without a
window.

\paragraph{Limits.} \label{sec:limits}
Mesh generation is in shared memory only, so a mesh must fit on one
machine. Each surface is meshed by a single thread, so a model dominated by
one large surface gains little. Parallel tetrahedral meshes depend on the
thread count, and a few test cases still vary from run to run. Automatic
extrusion only handles sweeps, and the hexahedron-dominant mesher leaves
other elements where hexahedra do not fit; neither is an all-hexahedral
mesher, and hexahedron-dominant meshes should be checked for validity even
when their hexahedral fraction is high. Polygons and polyhedra require
MSH~4.2 and cannot yet be partitioned. The discrete CAD modeler and the
boundary-layer plugin are experimental.

\paragraph{Supplementary material.} The supplementary material is available at
\url{https://gmsh.info/doc/preprints/gmsh5_paper_supplementary.zip}. Each test
case has its own directory under \code{supplementary}, with a Python script, the input geometry, the
parameters and the instructions to reproduce it: the mixed discrete model,
the pump casing remeshed by the grazer, the automatic size field, the
quadrilateral, swept and hexahedron-dominant meshes, the boundary layers, the
high-order and polytopal meshes, and the multi-volume test. The case index
separates these from the historical benchmarks.

\section*{Acknowledgements}

The authors thank all the contributors to Gmsh, listed in the file
\code{CREDITS.txt} of the distribution. They also thank the many users who, over
the years, reported bugs, sent test cases and answered questions on the mailing
list and the issue tracker: Gmsh would not be what it is without them.

The development of Gmsh was funded in part by the Walloon Region under WIST~3
grants 1017074 (DOMHEX) and 1017086 (ONELAB) and Win2Wal grant 2010161
(EXPANSION); by the Wallonia-Brussels Federation of Belgium through the ARC
grants for Concerted Research Actions (ARC WAVES 15/19-03 and ARC Discrete-IGA
23/27-08); by the European Union's Seventh Framework Programme under grant
agreement 265780 (IDIHOM); by the European Research Council (ERC) under the
European Union's Horizon 2020 research and innovation programme (grant
agreement ERC-2015-AdG-694020, HEXTREME); by the PRACE project, funded in part
by the European Union's Horizon 2020 research and innovation programme
(2014--2020) under grant agreement 823767; and by the European Regional
Development Fund (ERDF) and the Walloon Region through project 1149
VirtualLab\_ULiege (program 2021--2027). Computational resources have been
provided by the Consortium des \'Equipements de Calcul Intensif (C\'ECI),
funded by the Fonds de la Recherche Scientifique de Belgique (F.R.S.-FNRS)
under Grant No. 2.5020.11 and by the Walloon Region. The present research
benefited from computational resources made available on Lucia, the Tier-1
supercomputer of the Walloon Region, infrastructure funded by the Walloon
Region under the grant agreement n\textsuperscript{o}~1910247.

\section*{Use of generative artificial intelligence}

Claude Code (Anthropic) was used in parts of the software development and
in manuscript preparation. Codex (OpenAI) was used to compare the text with the
public source tree, run examples, prepare Gmsh rendering scripts and draft
revisions. The authors reviewed and edited all output of these tools and take
full responsibility for the content of this publication.

\bibliographystyle{plain}
\bibliography{gmsh5}
\label{paper:last}

\end{document}